\documentclass[11pt]{article}
\pdfoutput=1
\usepackage[T1]{fontenc}
\usepackage{lmodern}
\usepackage{amsmath,amssymb,amsthm,bm}
\usepackage{natbib}
\usepackage{graphicx}
\usepackage{booktabs}
\usepackage{fullpage}
\usepackage[protrusion=true,expansion=true]{microtype}
\usepackage[dvipsnames]{xcolor}
\usepackage{titletoc}
\usepackage[colorlinks,linkcolor=blue!50!black,citecolor=NavyBlue,urlcolor=NavyBlue]{hyperref}
\usepackage{tabularx}
\usepackage{enumitem}
\usepackage{setspace}
\usepackage{caption}
\usepackage{tikz}
\usepackage{placeins}
\usepackage{algorithm}
\usepackage{algpseudocode}
\algrenewcommand\algorithmicrequire{\textbf{Input:}}
\setlist{nosep,leftmargin=*}
\graphicspath{{./}}
\setcitestyle{authoryear,round}
\setkeys{Gin}{height=0.62\textheight,keepaspectratio}
\newcommand{\Nb}{\mathbf{N}}
\newcommand{\Yb}{\mathbf{Y}}
\titlecontents{appsection}
  [15pt]
  {\addvspace{4pt}\normalfont\bfseries}
  {\contentslabel[\thecontentslabel\hfill]{15pt}}
  {\hspace*{-15pt}}
  {\hfill\contentspage}
\titlecontents{appsubsection}
  [39pt]
  {\normalfont}
  {\contentslabel[\thecontentslabel\hfill]{24pt}}
  {\hspace*{-24pt}}
  {\titlerule*[8pt]{.}\contentspage}

\newcommand{\suppname}{Appendix}
\newcommand{\RR}{\mathbb{R}}
\newcommand{\cC}{\mathcal{C}}
\newcommand{\cG}{\mathcal{G}}
\newcommand{\cB}{\mathcal{B}}
\newcommand{\cM}{\mathcal{M}}
\newcommand{\cP}{\mathcal{P}}
\newcommand{\cV}{\mathcal{V}}
\newcommand{\cL}{\mathcal{L}}
\newcommand{\cS}{\mathcal{S}}
\providecommand{\Nb}{\mathbf{N}}
\providecommand{\Yb}{\mathbf{Y}}
\newcommand{\Sb}{\mathbf{S}}
\newcommand{\Fb}{\mathbf{F}}
\newcommand{\Ab}{\mathbf{A}}
\newcommand{\xb}{\mathbf{x}}
\newcommand{\db}{\mathbf{d}}
\newcommand{\qb}{\mathbf{q}}
\newcommand{\wb}{\mathbf{w}}
\newcommand{\Qb}{\mathbf{Q}}
\newcommand{\bgamma}{\bm{\gamma}}

\newcommand{\bvartheta}{\bm{\vartheta}}
\newcommand{\Var}{\operatorname{Var}}
\newcommand{\logit}{\operatorname{logit}}
\newcommand{\Pois}{\operatorname{Poisson}}
\newcommand{\GammaDist}{\operatorname{Gamma}}

\providecommand{\suppname}{supplement}
\newcommand{\SecModel}{\mref{sec:model}}
\newcommand{\SecModelNotation}{\mref{sec:model-notation}}
\newcommand{\SecModelAttributes}{\mref{sec:model-attributes}}
\newcommand{\SecModelLikelihood}{\mref{sec:model-likelihood}}
\newcommand{\EqIntensity}{(\mref{eq:intensity})}
\newcommand{\EqConversion}{(\mref{eq:conversion})}
\newcommand{\EqDeep}{(\mref{eq:deep})}
\newcommand{\TabActivation}{\mref{tab:activation}}

\theoremstyle{plain}
\newtheorem{theorem}{Theorem}
\newtheorem{proposition}[theorem]{Proposition}
\newtheorem{lemma}{Lemma}
\renewcommand{\thelemma}{\Alph{lemma}}

\makeatletter
\newcommand{\sref}[1]{\ref{S:#1}}
\newcommand{\mref}[1]{\arxiv@ref{#1}}
\newcommand{\startsupplement}{%
  \counterwithin{equation}{section}%
  \counterwithin{table}{section}%
  \counterwithin{figure}{section}%
  \counterwithin{lemma}{section}%
  \def\theHequation{app.\theequation}%
  \def\theHtable{app.\thetable}%
  \def\theHfigure{app.\thefigure}%
  \def\theHlemma{app.\thelemma}%
  \def\theHtheorem{app.\arabic{theorem}}%
  \setcounter{equation}{0}%
  \setcounter{table}{0}%
  \setcounter{figure}{0}%
  \setcounter{theorem}{0}%
  \NewCommandCopy\arxiv@ref\ref
  \NewCommandCopy\arxiv@label\label
  \let\arxiv@ltxlabel\ltx@label
  \RenewDocumentCommand\ref{sm}{\IfBooleanTF{##1}{\arxiv@ref*{S:##2}}{\arxiv@ref{S:##2}}}%
  \RenewDocumentCommand\label{m}{\arxiv@label{S:##1}}%
  \def\ltx@label##1{\arxiv@ltxlabel{S:##1}}%
}
\makeatother

\newcommand{\keywordsep}{}
\newcommand{\kwd}[1]{\keywordsep#1\renewcommand{\keywordsep}{\unskip; }}

\title{From Shots to Skills: Rethinking Expected Goals through
a Spatial Deep Cognitive Diagnostic Model}
\author{
  Yue Yu\thanks{Department of Statistics, Indiana University; email: {\tt yyu3@iu.edu}}
  \and
  David Crandall\thanks{Department of Computer Science, Indiana University; email: {\tt djcran@iu.edu}}
  \and
  Guanyu Hu\thanks{Department of Statistics and Probability, Michigan State University; email: {\tt huguanyu@msu.edu}}
}
\date{}

\begin{document}
\maketitle

\begin{abstract}

Understanding individual scoring ability in soccer requires
distinguishing team opportunities, individual shooting choices,
and finishing ability. Conventional expected goals (xG) models
condition on observed shots, overlooking the information contained
in shooting patterns for estimating individual abilities.
We propose a Spatial Deep Cognitive Diagnostic Model (SDCDM)
that jointly characterizes shooting style and finishing ability
under informative shot selection. The proposed framework integrates
a spatial count model with a logistic response model to identify
five shooting style attributes and three spatially defined finishing
attributes, whose dependence is captured through two shared latent
meta-attributes. We establish model identifiability and demonstrate
that ignoring informative shot selection can lead to model
misspecification and inconsistent estimation. An exact likelihood
factorization facilitates efficient posterior computation via
Hamiltonian Monte Carlo. Analyses of professional soccer data
reveal substantially greater temporal persistence in expected
goals per 90 minutes than in goals above expectation, with
correlations of 0.79 and 0.19, respectively. Our model-based
decomposition reveals that differences among leading attackers
are primarily associated with team context and individual chance
creation rather than finishing ability. The proposed SDCDM achieves
competitive shot outcome prediction across men's and women's
competitions while improving team goal prediction in men's leagues,
providing new statistical insights for player evaluation and
recruitment.

\end{abstract}


\makeatletter\def\input@path{{./}}\makeatother
\section{Introduction}\label{sec:introduction}

Advances in sensing technologies and computer vision have enabled
the collection of high-resolution tracking and event data in
professional sports, creating new opportunities for statistical
modeling and data-driven decision making
\citep{pappalardo2019, kovalchik2023player,
grieshop2025continuous}.
In soccer, detailed spatiotemporal records of player movements,
ball trajectories, and individual actions support methodological
work in player evaluation, possession valuation, and tactical
analysis \citep{decroos2019actions, fernandez2021framework}.
Within this literature, evaluating individual scoring ability
remains a central problem for talent identification, player
recruitment, and roster construction
\citep{sarmento2018talent, pantuso2017football,
mchale2018identifying, frost2025use}.
Scoring performance reflects several interconnected factors: the
quality of opportunities created by the team, the player's ability
to generate and select shooting opportunities, and the player's
efficiency in converting those opportunities into goals.
Conventional scoring summaries conflate these components, making
it difficult to separate persistent individual skill from team
context and random variation.
This difficulty is especially pronounced in soccer, where goals
are rare, while shooting attempts occur much more frequently and
provide rich spatial information about individual tendencies.
Modeling both where shots are taken and whether they are converted
is therefore needed to characterize individual scoring attributes.

Expected goals (xG) is a widely used metric for evaluating scoring
performance in soccer
\citep{lucey2015quality, robberechts2020data, scholtes2024bayesxg}.
By estimating the probability of scoring given the location and
context of an observed shot, xG places shooting opportunities of
different difficulty on a common scale.
The difference between observed goals and cumulative xG is often
interpreted as a measure of individual finishing ability.
Empirical studies, however, document high variability in finishing
performance and much stronger year-to-year persistence in shooting
frequency \citep{mchale2014identifying, bajons2026rethinking}.
Conventional xG models condition on realized shots and treat their
locations as fixed, leaving the shot-generation process unmodeled.
From a statistical standpoint, this setting resembles preferential
sampling in geostatistics \citep{diggle2010geostatistical}, where
observation locations depend stochastically on the underlying
process of interest.
As \citet{diggle2010geostatistical} showed, when observation
locations are informative, standard conditional analyses that ignore
the location-generating mechanism lose information and can yield
biased inference.
In soccer, shot locations are not assigned exogenously.
Players actively seek and select shooting locations that reflect
their spatial skills, physical attributes, and tactical roles.
When shooting tendencies and finishing ability share common
underlying player attributes, observed shot locations are
informative about latent scoring skill.
This dependence motivates a joint statistical framework that models
both the generation and conversion of shooting opportunities.

Existing statistical work on scoring performance has focused mainly
on estimating shot conversion probabilities and individual
finishing abilities.
Early xG models established the value of incorporating spatial
coordinates and contextual shot features
\citep{lucey2015quality, robberechts2020data}.
Subsequent studies introduced Bayesian hierarchical modeling,
shrinkage estimation, and counterfactual adjustment to account for
player and contextual heterogeneity
\citep{scholtes2024bayesxg, mahmudlu2026counterfactual}.
Recent work has also examined systematic biases in xG models and
the statistical reliability of goals above expectation
\citep{davis2026biases, bajons2026rethinking}.
In addition, \citet{das2026spatial} proposed a spatial hierarchical
item response framework that decomposes shot success into three
sequential stages: avoiding a defensive block, hitting the target,
and beating the goalkeeper.
Although these methods provide detailed descriptions of conversion
mechanics, they condition on realized shooting attempts.
Because the shot-generation mechanism remains outside the model,
they cannot use the spatial information in shooting patterns to
improve estimation of latent player attributes.

A complementary line of research examines the generation and
spatial distribution of shooting opportunities.
Separating shot volume from conversion efficiency clarifies their
relative contributions to scoring \citep{mchale2014identifying},
and related work on passing evaluation demonstrates the value of
modeling opportunity creation rather than conditioning solely on
execution difficulty \citep{szczepanski2016beyond}.
Recent possession-valuation frameworks combine the probability of
taking a shot with its conditional scoring probability
\citep{pipping2025beyond}.
Outside soccer, spatial point process, latent factor, and
hierarchical models have been used to study shooting tendencies and
offensive styles in basketball and ice hockey
\citep{thomas2013competing, miller2014factorized,
franks2015characterizing, sandholtz2020markov, hu2021bayesian,
jiao2021bayesian, yin2022bayesian, qi2024made}.
These studies highlight the importance of separating individual
skill from team and competitive context
\citep{terner2021modeling, kovalchik2023player}.
Still, little work has jointly characterized interpretable shooting
style and finishing attributes at the individual level, modeled
their dependence, and analyzed the statistical consequences of
ignoring informative shot locations.

From a methodological perspective, existing approaches have three
main limitations.
First, conventional metrics reduce shooting ability to a single
scalar, overlooking multidimensional spatial preferences, shot
characteristics, and region-specific finishing skills.
Second, they do not fully separate individual shooting tendencies
from contextual factors such as playing time, team environment,
position, and game state.
Third, conditional conversion models ignore the information
contained in the shot-generation process, which is a serious
drawback in soccer because goal sparsity makes finishing attributes
hard to estimate reliably.
Cognitive diagnostic models (CDMs) provide a natural framework for
multidimensional latent attributes, and recent deep CDMs capture
structured dependence among them
\citep{gu2019sufficient, gu2020partial, gu2024deepcdm,
lee2024general}.
Standard CDMs, however, treat observed items as given rather than
modeling their selection.
Work on informative item selection and nonignorable missingness
\citep{wang2012item, culpepper2017hierarchical,
liu2017nonignorable, pena2018examinee}, together with the
preferential sampling framework of \citet{diggle2010geostatistical},
shows that ignoring informative observation mechanisms can lead to
bias and inefficiency.
Existing methods do not directly address settings where the
frequency, spatial locations, and characteristics of observed items
are jointly informative about multidimensional latent attributes
governing sparse binary outcomes.
This gap motivates a joint spatial deep cognitive diagnostic
framework that accounts for contextual heterogeneity and links
informative shot selection to finishing outcomes through shared
latent meta-attributes.

To address these challenges, we propose a Spatial Deep Cognitive
Diagnostic Model (SDCDM) that jointly characterizes shooting style
and finishing ability in soccer under informative shot selection.
The SDCDM consists of two linked components.
The first component uses an exposure-adjusted negative multinomial
model with spatial Gaussian process effects to characterize the
frequency and spatial distribution of shooting attempts through
five interpretable shooting style attributes, adjusting for playing
time, team environment, game state, position, and footedness.
The second component uses a logistic response model to characterize
three spatially defined finishing attributes, adjusting for shot
characteristics, opponents, and goalkeepers.
A deeper layer of two shared latent meta-attributes, box threat and
perimeter threat, captures the dependence between shooting style
and finishing ability.
Unlike conditional approaches, the SDCDM models the informative
shot-generation process directly and borrows strength from
frequently observed shooting patterns to improve inference on
finishing attributes when goals are sparse.

Our methodological contributions are threefold.
First, we extend deep cognitive diagnostic models to settings with
informative spatial item selection by integrating spatial count
models with hierarchical discrete latent variable models.
The shared meta-attributes provide an interpretable link between
selection and response attributes, allowing frequent shooting
attempts to inform sparse finishing outcomes.
Although motivated by soccer, this framework applies broadly to
latent attribute problems in which individuals generate or select
their own items.
Second, we establish sufficient conditions for model
identifiability without label switching and study the theoretical
consequences of ignoring informative item selection.
Consistent with the preferential sampling bias identified by
\citet{diggle2010geostatistical}, we prove that a likelihood
conditional on observed items is misspecified when selection and
response attributes share common meta-attributes, which can lead to
inconsistent estimation of latent attribute prevalence and response
parameters even as the number of individuals increases.
Third, we develop an efficient posterior computation procedure that
combines Hilbert space approximations to Gaussian processes
\citep{solin2020hilbert, riutortmayol2023practical} with exact
marginalization over discrete latent attribute configurations.
This factorization enables scalable posterior inference via the
No-U-Turn sampler \citep{hoffman2014nouturn} on large spatial
event datasets.

From an application perspective, we analyze professional soccer
data across men's and women's competitions, multiple seasons, and
three data providers: Wyscout, Impect, and StatsBomb.
Our results show that shooting tendencies are much more persistent
than conventional finishing metrics, with season-to-season
correlations of 0.79 for expected goals per 90 minutes and 0.19 for
goals above expectation.
The estimated latent meta-attributes exhibit strong temporal
persistence and agreement across data providers.
Incorporating these attributes and team context improves
out-of-sample prediction of future scoring relative to predictions
based on historical scoring rates alone.
The SDCDM also achieves competitive shot-level predictive accuracy
and improves team goal prediction in men's competitions.
Furthermore, we introduce a model-based decomposition of expected
scoring contributions into team context, individual chance
creation, and finishing.
In the English Premier League, the average contribution of each
finishing attribute does not exceed approximately 0.013 expected
goals per 90 minutes, which is substantially smaller than the
contributions of aerial threat and central shooting tendencies.
Team context and individual chance creation account for most
differences in expected scoring contributions among leading
attackers.
These findings suggest that player evaluation and recruitment
should emphasize persistent shooting profiles, chance-generation
ability, and fit with team environments rather than relying
primarily on observed goals or goals above expectation.

The remainder of the paper is organized as follows.
Section~\ref{sec:data} introduces the motivating data and practical
questions.
Section~\ref{sec:model} presents the proposed SDCDM and posterior
computation procedure.
Section~\ref{sec:identifiability} establishes model identifiability
and the theoretical consequences of ignoring informative item
selection.
Section~\ref{sec:simulation} evaluates finite-sample performance
through simulation studies.
Section~\ref{sec:application} presents empirical results from
professional soccer event data, including model comparisons,
answers to the practical questions of Section~\ref{sec:data}, and
multi-season shooting profiles of six prominent players.
Section~\ref{sec:discussion} concludes with practical implications,
limitations, and directions for future research.
\section{Motivating data and practical questions}\label{sec:data}

\subsection{Motivating data}\label{sec:data-sources}\label{sec:data-shots}\label{sec:data-exposure}\label{sec:data-covariates}\label{sec:data-calibration}

Our main analysis uses Wyscout's event data for all 380 matches of the 2021/22 English Premier League. The data record
every shot with its location, the part of the body that struck it, how the chance arose, and whether it scored,
together with the lineups, substitutions, and goals from which each player's minutes can be rebuilt. Fits to further
data from StatsBomb \citep{statsbomb_open_data}, Wyscout \citep{pappalardo2019, pappalardo2019playerank}, and Impect
\citep{impect2026open} extend the analysis to other leagues and seasons, to women's soccer, and to other providers
(Table~\ref{tab:data}), and 1{,}329 players are linked across 2015/16 and 2017/18.

\begin{table}[tp]
\caption{Event data sets: matches, open-play shots that enter the model, and outfield players.
$^{a}$Premier League, La~Liga, Serie~A, Ligue~1, and Leverkusen's Bundesliga matches. $^{b}$The same four leagues and
the Bundesliga. $^{c}$Five leagues; players counted by league. $^{d}$2018/19, 2019/20, 2020/21, and 2023/24; players
counted by season.}
\label{tab:data}
\small
\begin{tabular}{@{}llrrrr@{}}
\toprule
Data set & Provider & Matches & Shots & Players & Goals per shot \\
\midrule
Premier League 2021/22 & Wyscout & 380 & 8{,}658 & 495 & 0.108 \\
Men's leagues 2015/16$^{a}$ & StatsBomb & 1{,}551 & 36{,}165 & 2{,}311 & 0.097 \\
Men's leagues 2017/18$^{b}$ & Wyscout & 1{,}826 & 40{,}136 & 2{,}368 & 0.106 \\
Women's leagues 2023/24$^{c}$ & StatsBomb & 771 & 19{,}244 & 1{,}415 & 0.107 \\
FA WSL, four seasons$^{d}$ & StatsBomb & 457 & 11{,}283 & 948 & 0.111 \\
Bundesliga 2023/24 & Impect & 306 & 7{,}686 & 461 & 0.112 \\
Leverkusen 2023/24 & StatsBomb & 34 & 874 & 350 & 0.113 \\
\bottomrule
\end{tabular}
\end{table}

We keep open-play shots, excluding penalties, direct free kicks, direct corners, and kick-off shots, whose locations the
laws of the game fix, and shots struck with other parts of the body or from beyond 40 yards. Each shot is struck in one
of three modes, with the strong (preferred) foot, the weak foot, or the head. Preferred feet, which Wyscout's 2021/22
exports do not record, come from Transfermarkt \citep{dcaribou2026transfermarkt} and Wyscout's 2017/18 records (Section~\sref{sec:s-data-feet} of
the \suppname{}). A player's position (defender, central midfielder, wide player, attacking midfielder, or forward) is
the formation role held longest. Three zones divide the attacking area. The \emph{central} zone is the part of the
penalty area within the width of the goal area, the \emph{wide} zone the rest of the penalty area, and the
\emph{outside} zone everything beyond it, where headers are so rare that we treat them as structural zeros. Shots are
counted on a grid of 2-yard cells covering the 40 yards in front of goal, with cell edges on the lines of the penalty
and goal areas so that each cell lies in one zone (Figure~\ref{fig:fields}(a)). In total, 8{,}658 of the 9{,}140
recorded Premier League shots enter the model.

A player's opportunity to shoot depends on time on the pitch and on the state of the match. We therefore rebuild each
player's minutes for each team in ten game states, which cross five classes of score difference ($\le -2$, $-1$, $0$,
$+1$, and $\ge 2$) with play before or after the 75th minute. The conversion model adjusts for how each chance arose,
through the assist and its delivery, rebounds, how the possession began, and the match context (home, late game, and
score difference). Each provider adds its own covariates, such as the open share of the goal mouth from StatsBomb's
freeze frames \citep{pipping2025beyond} (Section~\sref{sec:s-data-covariates}), and none of the covariates is a function
of location alone.

To check that providers record the same shots in the same way, we pair the shots of matches that two of them recorded:
the 2018 World Cup and Euro~2020 for StatsBomb and Wyscout, and Leverkusen's 2023/24 Bundesliga matches for StatsBomb
and Impect. The providers agree on goals, headers, and the shooting foot in 99.1--100\% of paired shots, although
Wyscout omits a fifth to a quarter of central headers, so fits that pool providers include provider offsets by zone and mode
(Section~\sref{sec:s-data-calibration}). With the inputs checked, the shots themselves show a pattern that shapes the
questions of this paper.

\subsection{Practical questions}\label{sec:data-questions}

\begin{figure}[tp]
\centering
\includegraphics[width=\linewidth]{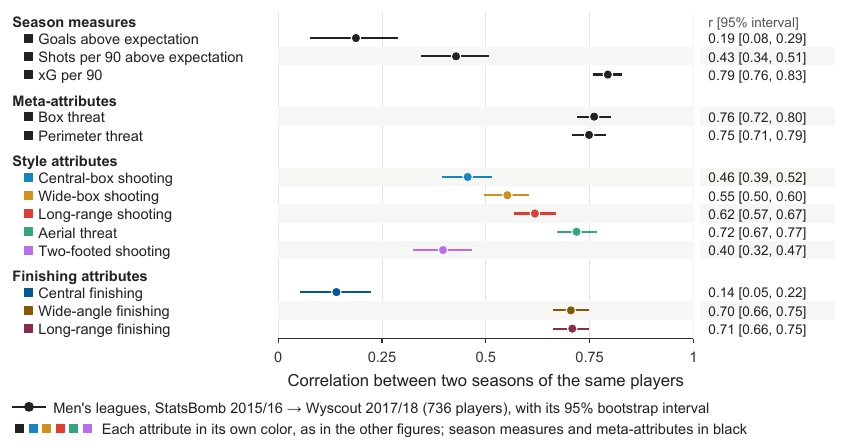}
\caption{Persistence from one season to the next in the men's leagues: the Pearson correlation, with a 95\% bootstrap
interval, between the 2015/16 (StatsBomb) and 2017/18 (Wyscout) values of the 736 players with at least five shots and
ten matches in both seasons, listed on the right. The season measures are goals above expectation, shots per 90
minutes above what position, team, and game state predict, and expected goals (xG) per 90 minutes, drawn in black with
the meta-attributes; the attribute rows are posterior probabilities under the model of Section~\ref{sec:model}, each
fine attribute in the color it carries in the other figures. Expected goals per 90 minutes and shots above expectation
repeat at 0.79 and 0.43, goals above expectation at only 0.19, the style attributes at 0.40 to 0.72, the
meta-attributes at 0.75 and 0.76, and central finishing at 0.14.}
\label{fig:motivation}
\end{figure}

In 2021/22, Heung-Min Son outscored his Tottenham teammate Harry Kane by 22 open-play goals to 13, from 80 open-play
shots against Kane's 116. Was Son the better finisher that season, or the luckier one? Part of the answer lies in how consistently shooting
habits and finishing outcomes repeat from one season to the next (Figure~\ref{fig:motivation}). Among the 736 players
with at least five shots and ten matches in both the 2015/16 StatsBomb data and the 2017/18 Wyscout data, expected goals
per 90 minutes correlate at 0.79 [0.76, 0.83] across the two seasons. Shots per 90 minutes above what position, team,
and game state predict also repeat, with a correlation of 0.43 [0.34, 0.51]. Goals above expectation, in contrast,
correlate at only 0.19 [0.08, 0.29]. The same gap appears in each of three pairs of FA Women's Super League seasons
(Figure~\sref{fig:s-persistence} of the \suppname{}).

Where and how often a player shoots therefore repeats from season to season, whereas finishing, summarized in the usual
way, barely does. These findings imply that, over a single season, goals alone reveal little about a player's
finishing, whereas shot choices reveal much more. Hence, a model of the shot generation process together with the
outcomes can let the steadier information inform the sparser one. The Spatial Deep Cognitive Diagnostic Model (SDCDM) of
Section~\ref{sec:model} is such a model, and Section~\ref{sec:app-questions} uses it to answer three questions.
\begin{enumerate}[label=Q\arabic*.]
\item What do shot choices reveal about a player's type, and does it persist across seasons?
\item How much does finishing change a player's goals under informative shot selection?
\item How do expected goals divide into team context, chance creation, and finishing?
\end{enumerate}

\section{Spatial Deep Cognitive Diagnostic Model (SDCDM)}\label{sec:model}

Section~\ref{sec:data} showed that shot-selection patterns persist across seasons while goal totals exhibit high
sampling variability. Four statistical features of soccer shooting data govern the design of our model. First, a
regular player scores only a handful of goals from a few dozen shots in a season, so conversion data alone provide
weak information about finishing skill. Second, shot volume depends on playing time, team strength, game state, and
position, which are nuisance factors relative to shooting style. Third, scoring probability varies sharply over a few
yards, requiring fine-scale spatial baselines. Fourth, players select their own chances, and those who seek out
particular chance types may also convert them at different rates, making shot selection informative for finishing.
Unlike conventional expected-goals or conversion-only models that condition on observed shots, the Spatial Deep
Cognitive Diagnostic Model (SDCDM) jointly models the shot-generation process and the conditional conversion outcomes.

\begin{figure}[tp]
\centering
\begin{tikzpicture}[x=1cm, y=1cm, >=stealth, line cap=round, font=\scriptsize,
    attr/.style={draw, rounded corners=1.5pt, line width=0.5pt, text width=2.2cm, minimum height=1.12cm,
      align=center, inner sep=2pt},
    meta/.style={draw=black!85, fill=white, rounded corners=1.5pt, line width=0.7pt, text width=2.2cm,
      minimum height=0.78cm, align=center, inner sep=2pt},
    block/.style={draw=black!55, fill=black!4, rounded corners=2pt, line width=0.5pt, align=center,
      text width=13.55cm, inner sep=3pt},
    link/.style={->, line width=0.5pt, draw=black!70},
    note/.style={font=\tiny, text=black!75}]
  \definecolor{xgCentralBox}{HTML}{1486C2}
  \definecolor{xgWideBox}{HTML}{CF901C}
  \definecolor{xgLongRange}{HTML}{DE3D34}
  \definecolor{xgAerial}{HTML}{32A67D}
  \definecolor{xgTwoFooted}{HTML}{B96DEB}
  \definecolor{xgCentralFin}{HTML}{025894}
  \definecolor{xgWideFin}{HTML}{865901}
  \definecolor{xgLongFin}{HTML}{882C50}

  \node[block] (count) at (7.15, 6.45) {%
    \textbf{Count block}: shots $N_{itgcu}$ by 2-yard cell $c$ and mode $u$ (strong foot, weak foot, header),\\
    over $T_{itg}$ minutes for team $t$ in game state $g$\\[1pt]
    $N_{itgcu} \mid \mathbf{S}_i, \omega_i \sim \operatorname{Poisson}\bigl(\omega_i \Lambda_{itgcu}(\mathbf{S}_i)\bigr),
    \quad \omega_i \sim \operatorname{Gamma}(\varrho, \varrho)$\\[1pt]
    $\log \Lambda_{itgcu}(\mathbf{S}) = \log T_{itg} + a_u(c) + {}$team, state, position, and side terms
    ${} + \sum_{k=1}^{5} \tau_k\, q^S_k\bigl(z(c), u\bigr) S_k$};

  \node[attr, draw=xgCentralBox, fill=xgCentralBox!14] (cb) at (1.8, 4.3)
    {Central-box\\shooting $S_{i1}$\\[1pt]{\tiny central box, all modes}};
  \node[attr, draw=xgAerial, fill=xgAerial!14] (ae) at (4.4, 4.3)
    {Aerial\\threat $S_{i4}$\\[1pt]{\tiny headers in the box}};
  \node[attr, draw=xgWideBox, fill=xgWideBox!16] (wb) at (7.3, 4.3)
    {Wide-box\\shooting $S_{i2}$\\[1pt]{\tiny wide box, all modes}};
  \node[attr, draw=xgLongRange, fill=xgLongRange!14] (lr) at (9.9, 4.3)
    {Long-range\\shooting $S_{i3}$\\[1pt]{\tiny outside the box, footed}};
  \node[attr, draw=xgTwoFooted, fill=xgTwoFooted!14] (tf) at (12.5, 4.3)
    {Two-footed\\shooting $S_{i5}$\\[1pt]{\tiny weak foot, every zone}};

  \node[meta] (box) at (3.1, 2.7) {\textbf{Box threat}\\$w_{i1}$};
  \node[meta] (per) at (9.9, 2.7) {\textbf{Perimeter threat}\\$w_{i2}$};
  \node[align=center, font=\tiny] at (6.4, 2.7) {%
    {\scriptsize\textbf{Deep layer}}\\[1.5pt]
    $\mathbf{A}_i = (\mathbf{S}_i, \mathbf{F}_i)$\\[1pt]
    $\Pr(\mathbf{w}_i = \mathbf{w}) = \pi_{\mathbf{w}}$\\[1pt]
    $\Pr(A_{ik} = 1 \mid \mathbf{w}_i = \mathbf{w})$\\
    ${} = \sigma(\eta_{k0} + \eta_{k1} w_{\mathrm{pa}(k)})$};

  \node[attr, draw=xgCentralFin, fill=xgCentralFin!12] (cf) at (3.1, 1.1)
    {Central\\finishing $F_{i1}$\\[1pt]{\tiny central box, footed}};
  \node[attr, draw=xgWideFin, fill=xgWideFin!14] (wf) at (8.6, 1.1)
    {Wide-angle\\finishing $F_{i2}$\\[1pt]{\tiny wide box, footed}};
  \node[attr, draw=xgLongFin, fill=xgLongFin!16] (lf) at (11.2, 1.1)
    {Long-range\\finishing $F_{i3}$\\[1pt]{\tiny outside the box, footed}};

  \node[block] (conv) at (7.15, -0.80) {%
    \textbf{Conversion block}: goals $Y_m \in \{0, 1\}$ on realized shots $m \in \mathcal{M}_i$\\[1pt]
    $Y_m \mid \mathbf{F}_i, \mathcal{M}_i \sim \operatorname{Bernoulli}(\theta_m)$\\[1pt]
    $\operatorname{logit}(\theta_m) = \alpha_0 + \mathbf{d}(s_m)^\top \boldsymbol{\vartheta}_0 + Z_0(s_m)
    + \varepsilon_{u(m), z(m)} + \mathbf{x}_m^\top \boldsymbol{\gamma} - \delta_{o(m)} - \kappa_{h(m)}
    + \beta_{z(m)}\, q^F_{z(m)}\bigl(z(m), u(m)\bigr) F_{z(m)}$};

  \foreach \child in {cb, ae, cf} \draw[link] (box) -- (\child);
  \foreach \child in {wb, lr, tf, wf, lf} \draw[link] (per) -- (\child);

  \foreach \a in {cb, ae, wb, lr} \draw[link] (\a.north) -- (\a.north |- count.south);
  \draw[link] (tf.north) -- (tf.north |- count.south) node[midway, right] {$\tau_k$};
  \foreach \a in {cf, wf} \draw[link] (\a.south) -- (\a.south |- conv.north);
  \draw[link] (lf.south) -- (lf.south |- conv.north) node[midway, right] {$\beta_z$};

  \coordinate (taken) at (0.42, 0);
  \draw[->, line width=0.5pt, draw=black!55, dash pattern=on 2pt off 1.5pt]
    (taken |- count.south) -- (taken |- conv.north)
    node[midway, rotate=90, above=0pt, note] {shots taken};
\end{tikzpicture}
\caption{The Spatial Deep Cognitive Diagnostic Model (SDCDM). The count block (top) models a player's shots by 2-yard
cell and mode, with minutes as exposure, and the conversion block (bottom) models the goals on the shots the player
takes (dashed arrow). Arrows run from the two meta-attributes of the deep layer to their children, and from each style
and finishing attribute, through its lift $\tau_k$ or $\beta_z$, to the block whose data measure it. Under each
attribute are the zones and modes in which it acts, and its color is the one it keeps in every figure. Because every
finishing attribute shares its parent with style attributes, a player's shots inform the player's finishing.}
\label{fig:model}
\end{figure}
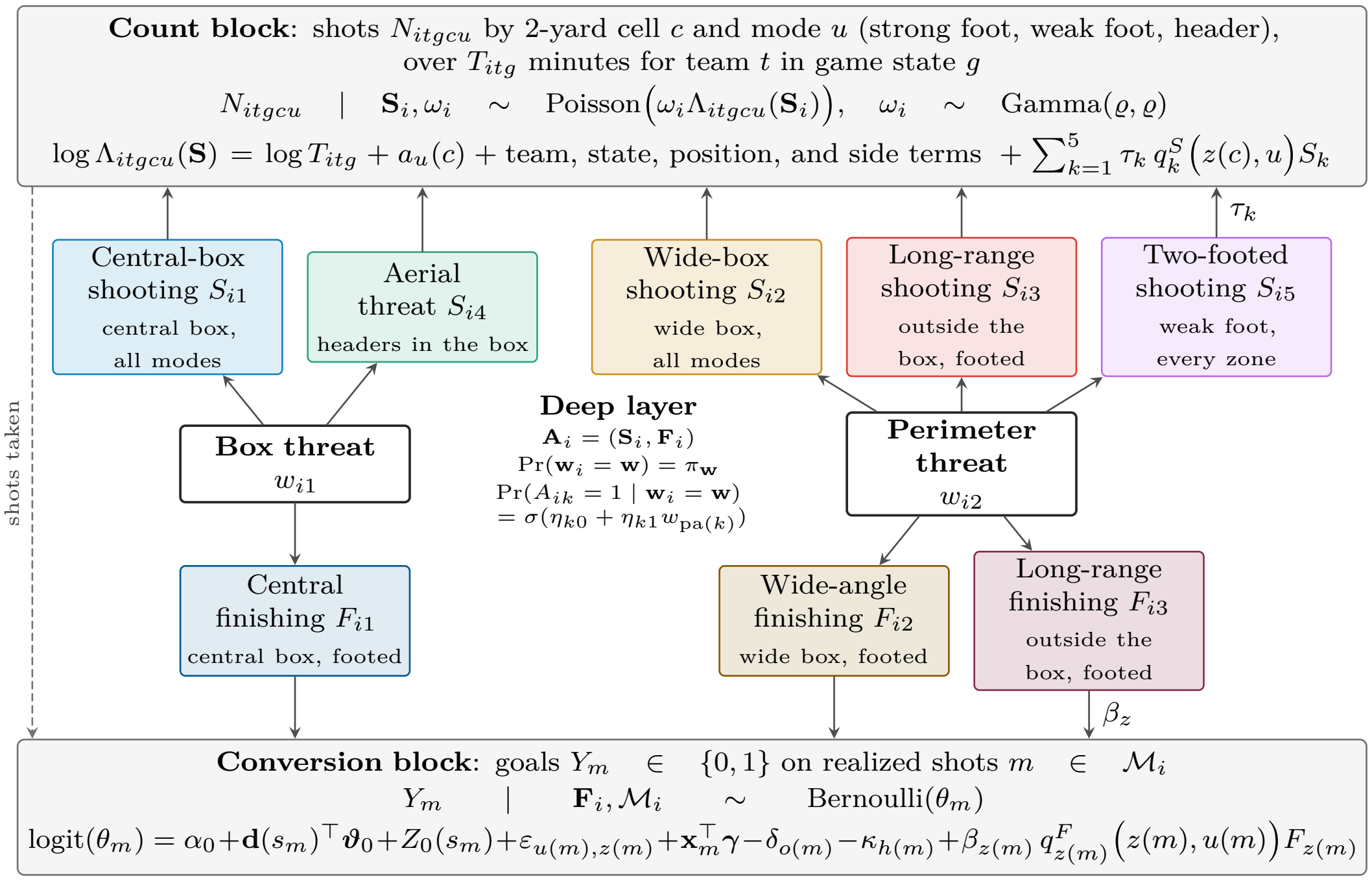

The SDCDM is a hierarchical deep cognitive diagnostic model \citep{gu2024deepcdm} with three linked layers
(Figure~\ref{fig:model}): a spatial count layer governed by five shooting-style attributes on top of smooth
league-wide spatial fields, a conditional conversion layer governed by three finishing attributes, and a deep layer of
two meta-attributes linking the two blocks so that plentiful shot counts borrow strength for sparse goals. Whereas a
conventional diagnostic model assumes an examinee responds to a fixed set of items, here each player's count process
generates the items on which conversion is observed.

\subsection{Data structure, latent attributes, and joint likelihood}\label{sec:model-data}\label{sec:model-notation}\label{sec:model-attributes}\label{sec:model-counts}\label{sec:model-goals}

\paragraph{Data and latent attributes.} We index players by $i = 1, \dots, I$. Player $i$ has position
$P(i) \in \cP = \{\mathrm{DEF}, \mathrm{MID}, \allowbreak\mathrm{WIDE}, \mathrm{AM}, \mathrm{FWD}\}$, preferred foot
$f_i \in \{-1, 0, 1\}$ (left, two-footed or unknown, and right), and exposure $T_{itg} \ge 0$ (in minutes) for team $t$
in game state $g \in \cG$, one of the ten states of Section~\ref{sec:data-sources}. The 40 yards in front of goal are
partitioned into a 2-yard grid $\cC$. Each cell $c \in \cC$ belongs to one zone $z(c) \in \{1, 2, 3\}$ (central box,
wide box, or outside the box) and lies on one side of the goal's center line, $\varsigma(c) \in \{-1, 1\}$. Each shot
is taken in one of three modes $u \in \{1, 2, 3\}$ (strong foot, weak foot, or head). Let $\cB$ denote the set of
admissible cell--mode bins $(c, u)$, excluding the structural zeros with $z(c) = 3$ and $u = 3$ (headers outside the
box). Let $N_{itgcu}$ be player $i$'s shot count for team $t$ in game state $g$ from bin $(c, u)$, let $\Nb_i$ collect
all counts for player $i$, and let $N_i = \sum_{t,g,c,u} N_{itgcu}$.

For each realized shot $m \in \cM_i$ taken by player $i$ (with $|\cM_i| = N_i$), we observe its continuous location
$s_m \in \RR^2$, cell $c(m)$, zone $z(m)$, mode $u(m)$, standardized shot-level covariates $\xb_m$, opposing team
$o(m)$, opposing goalkeeper $h(m)$, and binary goal indicator $Y_m \in \{0, 1\}$, collected in $\Yb_i$. For any
location $s$, let $\db(s) \in \RR^3$ denote the standardized distance from the center of the goal, its logarithm, and
the angle subtended by the goal mouth.

Each player is characterized by a latent binary attribute vector $\Ab_i = (\Sb_i, \Fb_i) \in \{0, 1\}^8$, partitioned
into five shooting-style attributes $\Sb_i = (S_{i1}, \dots, S_{i5})^\top \in \{0, 1\}^5$ (\emph{central-box shooting},
\emph{wide-box shooting}, \emph{long-range shooting}, \emph{aerial threat}, and \emph{two-footed shooting}) and three
finishing attributes $\Fb_i = (F_{i1}, F_{i2}, F_{i3})^\top \in \{0, 1\}^3$ (\emph{central}, \emph{wide-angle}, and
\emph{long-range finishing}). Binary attributes map directly to discrete scouting profiles while pooling shots across
zones that require distinct motor skills. In cognitive diagnostic terminology, the known binary loading vectors
$\qb^S(z, u) \in \{0, 1\}^5$ and $\qb^F(z, u) \in \{0, 1\}^3$ define the $Q$-matrix mapping each zone--mode pair
$(z, u)$ to the attributes it activates (Table~\ref{tab:activation}). Headers activate no finishing attribute
($q^F_z(z, 3) = 0$ for all $z$), because their outcomes depend heavily on the delivery and aerial duel. At the top of
the hierarchy, two binary meta-attributes $\wb_i = (w_{i1}, w_{i2})^\top \in \{0, 1\}^2$ (\emph{box threat} and
\emph{perimeter threat}) serve as parents of the eight fine attributes: $w_{i1}$ is the parent of central-box shooting,
aerial threat, and central finishing, while $w_{i2}$ is the parent of the remaining five. We write
$\mathrm{pa}(k) \in \{1, 2\}$ for the parent of fine attribute $k \in \{1, \dots, 8\}$ and
$\Qb^{(2)} \in \{0, 1\}^{8 \times 2}$ for the corresponding incidence matrix.

\begin{table}[tp]
\caption{Attributes that a shot activates, by zone and mode, defining $\qb^S(z,u)$ and $\qb^F(z,u)$. Headers from
outside the box are structural zeros.}
\label{tab:activation}
\begin{tabular}{@{}llll@{}}
\toprule
Zone & Strong foot ($u=1$) & Weak foot ($u=2$) & Header ($u=3$) \\
\midrule
Central ($z=1$) & central-box shooting; & central-box and two-footed & central-box shooting \\
 & central finishing & shooting; central finishing & and aerial threat \\
Wide ($z=2$) & wide-box shooting; & wide-box and two-footed & wide-box shooting \\
 & wide-angle finishing & shooting; wide-angle finishing & and aerial threat \\
Outside ($z=3$) & long-range shooting; & long-range and two-footed & --- \\
 & long-range finishing & shooting; long-range finishing & \\
\bottomrule
\end{tabular}
\end{table}

\paragraph{Joint likelihood.} Given a player's latent profile $\Ab_i = (\Sb_i, \Fb_i)$, the joint distribution of shot
counts and goal outcomes factorizes as
\begin{equation}\label{eq:joint-factor}
p(\Nb_i, \Yb_i \mid \Ab_i) = p(\Nb_i \mid \Sb_i)\, p(\Yb_i \mid \cM_i, \Fb_i),
\end{equation}
where the count block depends only on $\Sb_i$ and the conversion block depends only on $\Fb_i$ and the realized shot
characteristics $\cM_i$. Both blocks adopt an additive (main-effects) cognitive diagnostic specification on their
respective link scales.

\paragraph{Count block.} Given $\Sb_i$ and a player-specific multiplicative frailty $\omega_i > 0$, player $i$'s shot
counts are conditionally independent Poisson variables,
\begin{equation}\label{eq:counts}
N_{itgcu} \mid \Sb_i, \omega_i \sim \Pois\bigl(\omega_i \Lambda_{itgcu}(\Sb_i)\bigr), \qquad
\omega_i \sim \GammaDist(\varrho, \varrho),
\end{equation}
with log-intensity
\begin{equation}\label{eq:intensity}
\begin{split}
\log \Lambda_{itgcu}(\Sb) = {} & \log T_{itg} + \psi_t + \xi_{g, z(c)} + a_u(c) + \rho_{P(i), z(c)} \\
& + \nu_{P(i)} f_i \varsigma(c) + \sum_{k=1}^{5} \tau_k\, q^S_k\bigl(z(c), u\bigr) S_k .
\end{split}
\end{equation}
Here $\log T_{itg}$ is an exposure offset placing intensities on a per-minute scale; $\psi_t$ is a team effect;
$\xi_{g, z}$ shifts zone-specific shot rates by game state; $a_u(c)$ is a smooth spatial baseline for mode $u$
(Section~\ref{sec:model-structure}); $\rho_{P, z}$ is a position-by-zone offset; and $\nu_P f_i \varsigma(c)$ captures
footedness-by-side preference. For identifiability, we impose $\sum_t \psi_t = 0$, $\xi_{g_0, z} = 0$ for the
reference state $g_0$ (level score before the 75th minute), and $\rho_{\mathrm{MID}, z} = 0$ for all $z$. Because
$\rho_{P, z}$ adjusts for position in each zone, the three zone-shooting attributes measure how a player's spatial mix
departs from peers in the same position, whereas aerial threat and two-footed shooting (which have no mode-specific
position offsets) measure absolute striking tendencies. Holding style attribute $k$ multiplies the intensity of every
activated bin by $e^{\tau_k}$, where $\tau_k > 0$ is its \emph{lift}.

The gamma frailty $\omega_i$, with $\mathbb{E}(\omega_i) = 1$ and $\operatorname{Var}(\omega_i) = \varrho^{-1}$,
absorbs unmodeled player-level shot volume (such as tactical license to shoot) so that $\Sb_i$ reflects the spatial
and modal composition of shots rather than raw volume. Omitting $\omega_i$ forces volume into $\Sb_i$, altering the
posterior profiles of 51\% of regular players and degrading leave-one-player-out (LOO) predictive fit
\citep{vehtari2017practical} by $78 \pm 23$ (Section~\sref{sec:s-sensitivity} of the \suppname{}). Integrating out
$\omega_i$ analytically yields a negative multinomial likelihood for player $i$'s counts:
\begin{equation}\label{eq:count-likelihood}
\cL^{\mathrm{count}}_i(\Sb) = \frac{\Gamma(\varrho + N_i)}{\Gamma(\varrho)}
\frac{\varrho^{\varrho}}{\{\varrho + \Lambda_i(\Sb)\}^{\varrho + N_i}}
\prod_{t,g,c,u} \frac{\Lambda_{itgcu}(\Sb)^{N_{itgcu}}}{N_{itgcu}!},
\end{equation}
where $\Lambda_i(\Sb) = \sum_{t,g,c,u} \Lambda_{itgcu}(\Sb)$.

\paragraph{Conversion block.} Conditional on $\Fb_i$ and the realized shots $\cM_i$, the goal indicators $Y_m$ are
independent Bernoulli variables with
\begin{equation}\label{eq:conversion}
\begin{split}
\logit \Pr(Y_m = 1 \mid \Fb_i = \Fb, \cM_i) = {} & \alpha_0 + \db(s_m)^\top \bvartheta_0 + Z_0(s_m) + \varepsilon_{u(m), z(m)}
+ \xb_m^\top \bgamma \\
& - \delta_{o(m)} - \kappa_{h(m)} + \beta_{z(m)}\, q^F_{z(m)}\bigl(z(m), u(m)\bigr) F_{z(m)} ,
\end{split}
\end{equation}
with identifiability constraints $\varepsilon_{1, z} = 0$ for all $z$ (strong foot as reference), $\sum_o \delta_o = 0$, and
$\sum_h \kappa_h = 0$. The first seven terms specify baseline chance difficulty: an intercept, geometric features,
the smooth population conversion field $Z_0$ (Section~\ref{sec:model-structure}), weak-foot and header offsets,
shot-level covariates, and opponent and goalkeeper effects. Holding the finishing attribute for zone $z$ adds its lift
$\beta_z > 0$ to the log-odds of every footed shot from that zone, serving as a zone-specific, model-based counterpart
to goals above expectation. Let $\cL^{\mathrm{conv}}_i(\Fb) = \prod_{m \in \cM_i} \Pr(Y_m \mid \Fb_i = \Fb, \cM_i)$
denote the resulting conversion likelihood. Conditional independence across shots rules out hot-hand dynamics. Given a
shot's recorded location, mode, and covariates, its outcome depends on the player only through $\Fb_i$, an assumption
that Simulation~3 violates on purpose with a chance quality that the covariates do not record
(Section~\ref{sec:simulation}).

\subsection{Deep latent layer and spatial Gaussian-process fields}\label{sec:model-structure}\label{sec:model-deep}

Given $\Ab_i$, the count and conversion blocks treat style and finishing attributes separately and leave the spatial
baselines $a_u(c)$ and $Z_0$ unspecified. We now introduce the deep layer that links the two sets of attributes and
specify smooth Gaussian-process fields for the spatial baselines.

\paragraph{Deep layer.} Collapsing style and finishing into a single attribute per zone would allow the far more
numerous shot counts to dominate estimation, turning each attribute into a shot-location indicator
(Section~\ref{sec:app-comparison}). Keeping $\Sb_i$ and $\Fb_i$ distinct while linking them through
$\wb_i \in \{0, 1\}^2$ allows the data to determine how strongly shot selection informs finishing. Conditional on
$\wb_i$, the eight fine attributes are independent:
\begin{equation}\label{eq:deep}
\Pr(\wb_i = \wb) = \pi_{\wb}, \qquad
\Pr(A_{ik} = 1 \mid \wb_i = \wb) = \sigma\bigl(\eta_{k0} + \eta_{k1} w_{\mathrm{pa}(k)}\bigr), \qquad \eta_{k1} > 0,
\end{equation}
where $\sigma(x) = (1 + e^{-x})^{-1}$ and $\sum_{\wb \in \{0,1\}^2} \pi_{\wb} = 1$. Equation~\eqref{eq:deep} defines a
reparameterized deep layer \citep{gu2024deepcdm} over $2^8 = 256$ attribute profiles using only 19 parameters (3 free
probabilities in $\pi_{\wb}$, plus $\eta_{k0}$ and $\eta_{k1}$ for $k = 1, \dots, 8$), compared with 255 for an
unrestricted distribution. Each meta-attribute has at least three children, satisfying the structural condition for
identifiability of the deep layer (Section~\ref{sec:identifiability}). The positivity constraints $\eta_{k1} > 0$,
$\tau_k > 0$, and $\beta_z > 0$ also eliminate label switching. When $\eta_{k1} = 0$ for the three finishing attributes,
$\Fb_i$ is independent of $\Sb_i$ and the conversion block reduces to the conversion-only model of
Section~\ref{sec:ident-selection}.

Empirically, the two meta-attributes recover player types that persist across seasons (Section~\ref{sec:app-questions}),
whereas a single meta-attribute worsens LOO fit by $37 \pm 8$ and alters 78\% of profiles
(Section~\sref{sec:s-sensitivity}); an unrestricted 255-parameter profile distribution yields similar lifts
(Section~\ref{sec:app-comparison}). Position enters only through $\rho_{P, z}$ because allowing $\pi_{\wb}$ to vary by
position destroys identifiability (Section~\sref{sec:s-position}).

\begin{figure}[tp]
\centering
\includegraphics[width=\linewidth]{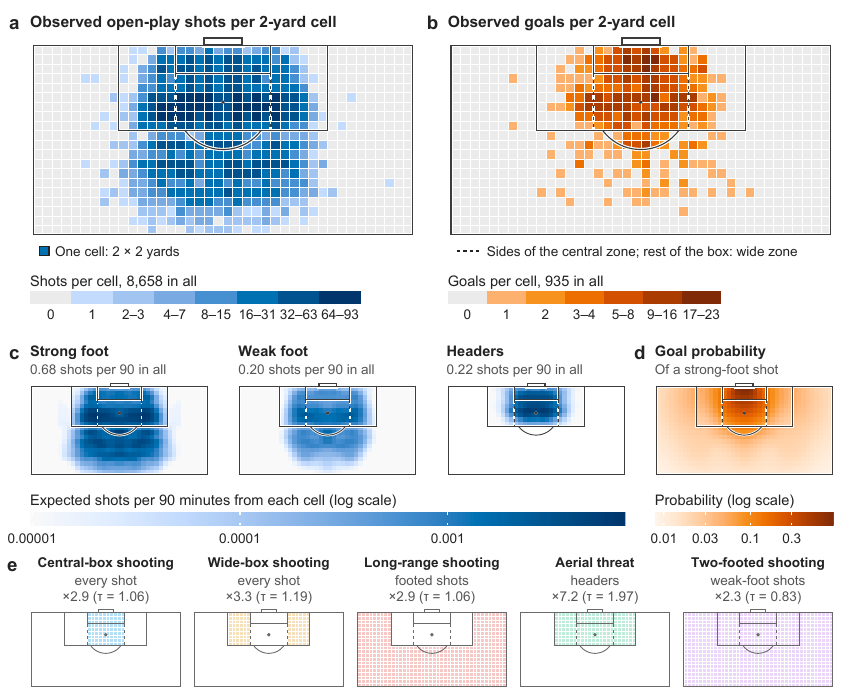}
\caption{How the SDCDM uses space in the 2021/22 Premier League. (a, b) The 8{,}658 open-play shots that enter the
model and their 935 goals, per cell of the model's 2-yard grid up to 40 yards from goal (gray cells have none).
(c) Expected shots per 90 minutes from each cell for the league's outfield players, with attributes held at the
population's distribution under the deep layer, by mode (0.68 strong-foot shots,
0.20 weak-foot shots, and 0.22 headers per 90 minutes in all; headers from outside the penalty area are structural
zeros), and (d) the probability that a strong-foot shot with average covariates is scored against an average opponent
and goalkeeper: posterior means of the smooth Hilbert-space Gaussian-process fields on the same cells, on log scales.
(e) Holding a style attribute multiplies the shot rate in its tinted zone, for the modes named, by $e^{\tau}$, from
2.3 for two-footed shooting to 7.2 for aerial threat, and a finishing attribute adds $\beta = 0.32$, 0.20, or 0.53 to
the log-odds of footed shots from its zone. Dashed lines mark the sides of the central zone; the rest of the penalty
area is the wide zone, and the area beyond it the outside zone.}
\label{fig:fields}
\end{figure}

\paragraph{Hilbert-space Gaussian-process spatial fields.} Scoring probability changes steeply over short distances: in
the 2021/22 English Premier League, open-play shots yielded 0.19 goals per shot in the central zone versus 0.065 in the
wide zone and 0.042 outside the box, and within the central zone alone, 0.33 inside the goal area versus 0.12 from 12 to
18 yards (Figure~\ref{fig:fields}(a)--(b)). Because players differ in where they shoot within a zone, coarse zone-level
baselines would confound intra-zone location with style and finishing. We therefore model the mode baselines in
\eqref{eq:intensity} as $a_u(c) = \alpha_u + \db(c)^\top \bvartheta_u + Z_u(c)$, combining a mode intercept, the geometry of
cell $c$'s center, and a smooth spatial field $Z_u$, and include an analogous smooth conversion field $Z_0(s)$ in
\eqref{eq:conversion}.

Each field ($Z_u$ for $u = 1, 2, 3$ and $Z_0$) is a zero-mean Mat\'ern-$3/2$ Gaussian process approximated via a
Hilbert-space basis expansion \citep{solin2020hilbert, riutortmayol2023practical} on a padded rectangular domain
$[-L_1, L_1] \times [-L_2, L_2]$, with depth $s_1$ centered on the middle of the area and lateral coordinate $s_2$ on
the goal's center line:
\begin{equation}\label{eq:hsgp}
Z_u(s) = \sum_{j_1=1}^{J_1} \sum_{j_2=1}^{J_2}
\sqrt{\cS_u\!\bigl(\sqrt{\lambda_{j_1} + \tilde{\lambda}_{j_2}}\bigr)}\,
\phi_{j_1}(s_1)\,\tilde{\phi}_{j_2}(s_2)\,\zeta_{u, j_1, j_2},
\qquad \zeta_{u, j_1, j_2} \stackrel{\mathrm{i.i.d.}}{\sim} \mathcal{N}(0, 1),
\end{equation}
where $\cS_u(\cdot)$ is the spectral density of the Mat\'ern-$3/2$ kernel with field-specific marginal variance and
length-scale, and $(\lambda_{j_1}, \phi_{j_1})$ are the Dirichlet Laplacian eigenpairs in depth. To enforce left--right
symmetry about the goal's center line so that lateral preference enters solely through footedness and position, we
retain only the even (cosine) Laplacian eigenpairs $(\tilde{\lambda}_{j_2}, \tilde{\phi}_{j_2})$ in the lateral
coordinate. We use
$(J_1, J_2) = (30, 16)$ for each $Z_u$ and $(32, 18)$ for $Z_0$, selected by LOO cross-validation. Because only 404 of
the 800 grid cells contain any shot, the Gaussian process borrows strength across adjacent cells while remaining linear
in $\zeta$, enabling efficient Hamiltonian Monte Carlo sampling. Replacing the smooth fields with zone--mode intercepts
(retaining $\db$) worsens LOO fit by $2{,}468 \pm 135$ and changes 39\% of player profiles; using 3-yard cells whose
boundaries misalign with the goal area changes 54\% of profiles (Section~\sref{sec:s-sensitivity}).

\subsection{Marginal likelihood, priors, and posterior computation}\label{sec:model-likelihood}\label{sec:model-priors}\label{sec:model-computation}

\paragraph{Factorized marginal likelihood and priors.} Combining \eqref{eq:joint-factor}, \eqref{eq:count-likelihood},
\eqref{eq:conversion}, and \eqref{eq:deep} and summing out the discrete latent variables $(\wb_i, \Sb_i, \Fb_i)$ gives
player $i$'s marginal likelihood:
\begin{equation}\label{eq:marginal}
\cL_i(\Theta) = \sum_{\wb \in \{0,1\}^2} \pi_{\wb}
\Bigl\{ \sum_{\Sb \in \{0,1\}^5} \Pr(\Sb \mid \wb)\, \cL^{\mathrm{count}}_i(\Sb) \Bigr\}
\Bigl\{ \sum_{\Fb \in \{0,1\}^3} \Pr(\Fb \mid \wb)\, \cL^{\mathrm{conv}}_i(\Fb) \Bigr\},
\end{equation}
where $\Theta$ collects all continuous parameters, and the full marginal likelihood is
$\cL(\Theta) = \prod_{i=1}^{I} \cL_i(\Theta)$. Because $\Sb_i$ and $\Fb_i$ are conditionally independent given $\wb_i$ and
govern disjoint data blocks, summing over the $2^8 = 256$ attribute profiles factorizes into $2^5 = 32$ count
evaluations and $2^3 = 8$ conversion evaluations per player (Section~\sref{sec:s-factorised} of the \suppname{}).

We assign weakly informative priors to all continuous parameters (full specification in Table~\sref{tab:model}).
Half-normal priors enforce $\tau_k > 0$, $\beta_z > 0$, and $\eta_{k1} > 0$. Team, opponent, and goalkeeper effects
($\psi_t, \delta_o, \kappa_h$) receive hierarchical zero-sum normal priors with half-normal scale hyperparameters. The
deep-layer intercepts $\eta_{k0}$ receive $\mathcal{N}(0, 1)$ priors to prevent boundary degeneracy in which a rare
finishing attribute with a large lift and a common attribute with a small lift produce nearly identical goal
likelihoods. Because the frailties $\omega_i$ are integrated out in \eqref{eq:count-likelihood} and the latent profiles
are summed out in \eqref{eq:marginal}, the resulting posterior is defined solely over $\Theta$:
\begin{equation}\label{eq:posterior}
\begin{split}
p(\Theta \mid \Nb, \Yb) \propto {} & \prod_{i=1}^{I} \cL_i(\Theta) \times p(\pi) \prod_{k=1}^{8} p(\eta_{k0})\, p(\eta_{k1})
\prod_{k=1}^{5} p(\tau_k) \prod_{z=1}^{3} p(\beta_z) \\
& \times p(\varrho)\, p(Z_0) \prod_{u=1}^{3} p(Z_u) \times p(\psi)\, p(\delta)\, p(\kappa)\, p(\Theta_0),
\end{split}
\end{equation}
where $p(Z_0)$ and $p(Z_u)$ are the Hilbert-space Gaussian-process priors (including amplitudes and length-scales),
$p(\psi)$, $p(\delta)$, and $p(\kappa)$ are the hierarchical priors above, and $\Theta_0$ collects the remaining
coefficients ($\alpha_u$, $\bvartheta_u$, $\xi_{g,z}$, $\rho_{P,z}$, $\nu_P$, $\alpha_0$, $\bvartheta_0$, $\varepsilon_{u,z}$, and
$\bgamma$) with independent normal priors. Algorithm~\ref{alg:sampler} summarizes the computation.

\begin{algorithm}[tp]
\caption{Marginalized No-U-Turn sampling for the SDCDM}\label{alg:sampler}
\begin{algorithmic}[1]
\Require counts $N_{itgcu}$ and exposures $T_{itg}$; shots $(s_m, u(m), \xb_m, Y_m)$; the basis functions of
\eqref{eq:hsgp} at the cell centers and the shot locations
\State Store each player's total $N_i$ and the counts $K_{ik}$ of shots that activate style attribute $k$
\Function{LogPosterior}{$\Theta$}
\State Evaluate the fields $Z_u$ at the cell centers and $Z_0$ at the shot locations by \eqref{eq:hsgp}
\For{each shot $m$}
\State Compute the attribute-free log intensity of the shot's bin
\State Compute the log-odds $\chi_m$ with no finishing attribute and the gain from the lift $\beta_{z(m)}$
\EndFor
\For{each player $i$}
\State Sum the log intensities, $\log \cL^{\mathrm{conv}}_i(\mathbf{0})$, and the gains $D_{iz}$ over the player's shots
\State Sum the attribute-free intensities of the player's bins into eight zone--mode totals
\For{each style profile $\Sb \in \{0,1\}^5$}
\State Compute $\log \cL^{\mathrm{count}}_i(\Sb)$ by \eqref{eq:count-likelihood} from these sums, $N_i$, and $K_{ik}$
\EndFor
\For{each pattern $\wb \in \{0,1\}^2$}
\State Form $\log \sum_{\Sb} \Pr(\Sb \mid \wb)\, \cL^{\mathrm{count}}_i(\Sb)$ and the logarithm of
\eqref{eq:finishing-closed}
\EndFor
\State $\log \cL_i(\Theta) \gets$ the log-sum-exp over $\wb$ of $\log \pi_{\wb}$ plus both terms
\Comment{\eqref{eq:marginal}}
\EndFor
\State \Return $\sum_{i} \log \cL_i(\Theta) + \log p(\Theta)$ \Comment{\eqref{eq:posterior}}
\EndFunction
\State Start each of four chains at the median of 15 draws from the prior
\State Warm up for 1{,}000 iterations, adapting the step size and the two-block mass matrix
\For{each sampling iteration $d = 1, 2, \dots$}
\State Draw $\Theta^{(d)}$ by a NUTS transition, with the gradient of \textsc{LogPosterior} by automatic
differentiation
\EndFor
\For{each of the evenly spaced draws used in the summaries}
\State Compute every player's conditional profile probabilities, as in \eqref{eq:finishing-posterior}
\EndFor
\State Average the conditional probabilities, and the quantities derived from them, over these draws
\end{algorithmic}
\end{algorithm}

\paragraph{Marginalized NUTS sampling.} We sample $\Theta$ from \eqref{eq:posterior} in double precision using the
No-U-Turn sampler \citep[NUTS;][]{hoffman2014nouturn} in NumPyro \citep{phan2019composable}. Because NUTS requires a
differentiable target, exact marginalization in \eqref{eq:marginal} avoids alternating Gibbs updates of discrete
profiles with gradient steps and simplifies gradient evaluation. In particular, because each footed shot activates only
its zone's finishing attribute, the sum over finishing profiles has a closed form:
\begin{equation}\label{eq:finishing-closed}
\begin{gathered}
\sum_{\Fb} \Pr(\Fb \mid \wb)\, \cL^{\mathrm{conv}}_i(\Fb) = \cL^{\mathrm{conv}}_i(\mathbf{0})
\prod_{z=1}^{3} \bigl\{1 - \varpi_{5+z}(\wb) + \varpi_{5+z}(\wb)\, e^{D_{iz}}\bigr\}, \\
D_{iz} = \sum_{\substack{m \in \cM_i:\\ z(m) = z,\, u(m) \ne 3}} \bigl[ Y_m \beta_z
- \log\{1 + e^{\chi_m + \beta_z}\} + \log\{1 + e^{\chi_m}\} \bigr],
\end{gathered}
\end{equation}
where $\varpi_{5+z}(\wb) = \Pr(F_z = 1 \mid \wb)$ is the probability \eqref{eq:deep} of fine attribute $5 + z$,
$\chi_m$ is the log-odds of shot $m$ in
\eqref{eq:conversion} with all finishing attributes off, and $D_{iz}$ is the log-likelihood gain on player $i$'s
footed shots from zone $z$ when $F_z = 1$. Once attribute-free terms are summed over a player's shots and bins,
$\cL^{\mathrm{count}}_i(\Sb)$ for each of the 32 style profiles requires only $N_i$, the counts $K_{ik}$ of shots
activating style attribute $k$, and the eight zone--mode totals of attribute-free intensities
(Section~\sref{sec:s-factorised}). Each log-posterior evaluation therefore needs one pass over the shots and
$32 \times 4$ terms per player, yielding gradients up to 7.8 times faster than full 256-profile enumeration
(Simulation~4, Section~\sref{sec:s-scaling}).

Four chains are initialized at the median of 15 prior draws and run for 1{,}000 warm-up iterations, adapting the step
size to a target acceptance probability of 0.85 and estimating the mass matrix, with trajectories capped at a tree depth
of 8. The mass matrix is
dense in two blocks and diagonal elsewhere: one block couples the conversion intercept, geometry coefficients, mode
offsets, and finishing lifts with the deep-layer parameters (capturing the lift--prevalence trade-off), while the
second couples the count intercepts, geometry coefficients, position and side effects, style lifts, and frailty shape.
A single dense matrix over all parameters cannot be estimated reliably during warm-up and fails to mix on simulated
data (largest $\widehat{R}$ of 2.03). Team, opponent, and goalkeeper effects and field weights are parameterized in
non-centered form, and positivity constraints prevent label switching. On the 2021/22 data, the slowest SDCDM parameter
achieves 0.36 effective draws per draw, compared with 0.21 to 0.25 for a continuous joint model sampling 3{,}960
player effects (Figure~\sref{fig:s-convergence}). Full sampler settings appear in Section~\sref{sec:s-sampler}.

\paragraph{Rao--Blackwellized posterior summaries and convergence.} Given a posterior draw $\Theta$, the
marginalization terms directly yield each player's exact conditional distribution over the four meta-attribute patterns
and 32 style profiles, with each finishing-attribute probability in closed form:
\begin{equation}\label{eq:finishing-posterior}
\Pr(F_{iz} = 1 \mid \Nb_i, \Yb_i, \Theta) = \sum_{\wb} \Pr(\wb_i = \wb \mid \Nb_i, \Yb_i, \Theta)\,
\frac{\varpi_{5+z}(\wb)\, e^{D_{iz}}}{1 - \varpi_{5+z}(\wb) + \varpi_{5+z}(\wb)\, e^{D_{iz}}},
\end{equation}
where the pattern probabilities are the normalized terms of \eqref{eq:marginal}. A player's shot counts enter through
these pattern probabilities, shifting posterior weight toward patterns under which the corresponding finishing
attribute is more common. By the law of total variance, averaging these conditional probabilities over retained draws
$\Theta^{(d)}$ reduces Monte Carlo error relative to averaging sampled profiles: across the 326 regular players in the
2021/22 English Premier League (at least 900 minutes), averaging over 200 evenly spaced draws lowers the median Monte
Carlo standard error from 0.035 to 0.015 for finishing attributes and from 0.020 to 0.004 for style attributes
(Section~\sref{sec:s-profiles}). We apply the same Rao--Blackwellized averaging across 1{,}000 evenly spaced draws for
expected goals, their decompositions, contrasts, and shot swaps, reporting equal-tailed 95\% posterior intervals. For
posterior predictive checks, we draw each player's style profile from its conditional distribution and the frailty from
$\GammaDist\{\varrho + N_i, \varrho + \Lambda_i(\Sb)\}$.

Every fit of an identified model to the real data achieves rank-normalized $\widehat{R} \le 1.01$, bulk and tail
effective sample sizes of at least 400 \citep{vehtari2021rank}, and zero divergent transitions
(Section~\sref{sec:s-sampler} and Figure~\sref{fig:s-convergence}). In Simulation~1, nominal 95\% intervals cover true
structural parameters in 93\% to 100\% of replicates, except for the conversion intercept at the smallest finishing lift
(86\%, Section~\sref{sec:s-sim-results}). These diagnostics show that the sampler explores the posterior reliably.
Whether the law of the data identifies the attributes is a separate question, which we answer next in
Section~\ref{sec:identifiability}.

\section{Identifiability}\label{sec:identifiability}

The posterior summaries of Section~\ref{sec:model-computation} can be read as player profiles only if the data pin down the attributes and parameters of the Spatial Deep Cognitive Diagnostic Model (SDCDM), with no label switching.
Section~\ref{sec:ident-joint} shows that they do, except for two quantities that none of our results use.
Section~\ref{sec:ident-selection} then shows what a model loses when it ignores informative shot selection.

\subsection{Identifiability of the SDCDM}\label{sec:ident-joint}\label{sec:ident-assumptions}

For a single player of a given position and preferred foot, each combination $r = (t, g, o, h)$ of team, game state,
opponent, and opposing goalkeeper is a \emph{row}, observed over $T_r > 0$ minutes. Every shot in row $r$ falls into
a bin $b \in \cB$ and has a \emph{mark} $\upsilon = (s, \xb)$, its exact location and covariates, drawn from a
distribution $M_{rb}$. Given the attributes $(\Sb, \Fb)$ and a frailty $\omega$, the counts $N_{rb}$ are independent
Poisson variables with means $\omega \Lambda_{rb}(\Sb)$, the marks are independent draws from $M_{rb}$, and the
outcomes are Bernoulli with goal probabilities \eqref{eq:conversion}, a generative form of the likelihood of
Section~\ref{sec:model-likelihood} (Section~\sref{sec:s-generative}).

\begin{enumerate}[label=(A\arabic*)]
\item\label{cond:positivity} \emph{Positivity.} $\beta_z > 0$, $\tau_k > 0$, and $\eta_{k1} > 0$ for every zone, style
attribute, and fine attribute, so that holding any attribute or meta-attribute raises what it governs.
\item\label{cond:support} \emph{Design support.} $\cB$ includes strong-foot bins in every zone, header bins in the
central zone, and weak-foot bins in at least one zone, so that shots measure each style attribute.
\item\label{cond:deep} \emph{Deep layer.} Up to a permutation of its rows, $\Qb^{(2)}$ contains three copies of the
$2 \times 2$ identity matrix \citep{gu2024deepcdm}: each meta-attribute has at least three children of its own.
\item\label{cond:covariates} \emph{Conversion design.} (a) In some row and bin, no linear combination of the
covariates other than late game and score difference is a function of the location; that is, their conditional
covariance given $s$, averaged over $s$, is positive definite. Late game and score difference are fixed within a row by
its game state, and their differences between rows that differ only in the game state span their space. (b) Within
each zone, the location distributions of shots in different modes, and of shots in rows that differ only in the
opponent and goalkeeper or only in the game state, are not mutually singular. (c) Team, opponent, and goalkeeper
effects each sum to zero. In play, chances from one spot differ in their creation, and a match can pass the 75th
minute or change score against the same goalkeeper.
\item\label{cond:exposure} \emph{Exposure and frailty.} The minutes $T_r$ are observed, every pattern probability
$\pi_{\wb}$ is positive, and $0 < \varrho < \infty$, so that every combination of the two meta-attributes occurs.
\item\label{cond:marks} \emph{Marks.} The mark distributions $M_{rb}$ do not depend on the attributes or the frailty,
so that a shot's exact spot and creation say nothing about the player's type beyond its bin and row.
\end{enumerate}

Of these, \ref{cond:marks} and the positive deep-layer loadings in \ref{cond:positivity} are substantive, and the
others hold by construction or can be checked in the data (Section~\sref{sec:s-generative}). Under them,
Theorem~\ref{thm:identifiability}, proved in Section~\sref{sec:s-theorem}, establishes identifiability without label
switching.

\begin{theorem}[Identifiability of the SDCDM]\label{thm:identifiability}
Assume \ref{cond:positivity}--\ref{cond:marks}. Suppose the law of the shots, marks, and outcomes is observed for
players of every position and foot, every position includes players with a known preferred foot, every two teams field
players of a common position and foot, every game state is observed for a player who also plays the reference state
for the same team, and chains of rows that differ only in the opponent and goalkeeper connect any two
opponent--goalkeeper pairs that face shots. Given each player's position, foot, and rows, this law determines the
following, with no attribute or pattern relabeled:
\begin{enumerate}[label=(\roman*)]
\item the frailty shape $\varrho$, the pattern probabilities $\pi_{\wb}$, and the deep-layer parameters $\eta_{k0}$ and
$\eta_{k1}$;
\item the style lifts $\tau_k$ and the attribute-free count intensities, with the team, game-state, position, and side
effects and the mode baselines;
\item the finishing lifts $\beta_z$, the covariate coefficients $\bgamma$, the mode offsets $\varepsilon_{u,z}$, and the
conversion log-odds of every shot;
\item the location function $B(s) = \alpha_0 + \db(s)^\top \bvartheta_0 + Z_0(s)$ on the support of the shot
locations, and the sums $\delta_o + \kappa_h$ for the opponent--goalkeeper pairs that face shots, up to one common
constant. When the graph that links each opponent to the goalkeepers facing shots for it is connected, the
sum-to-zero constraints fix the constant and separate $\delta$ from $\kappa$.
\end{enumerate}
\end{theorem}

With enough players, Theorem~\ref{thm:identifiability} rules out hidden trade-offs, separating shooting volume from
the profile and each finishing attribute's prevalence from its lift, while the positive lifts and loadings fix every
label. Only the split between team defense and goalkeeping, left to the prior as most teams field one goalkeeper, and
the location function $B$ away from the shots remain open, without affecting any quantity reported in
Section~\ref{sec:application} (Section~\sref{sec:s-design}).

\subsection{Ignoring informative shot selection}\label{sec:ident-selection}

Unlike the SDCDM, conventional analyses condition on the shots a player took. A conversion-only model keeps only the
conversion layer and treats the shots as fixed, so a player with $n$ shots and outcomes $\mathbf{Y}$ has likelihood
\begin{equation}\label{eq:conversion-only}
\tilde\cL(\mathbf{Y}) = \sum_{\Fb \in \{0, 1\}^3} \tilde p(\Fb) \prod_{m=1}^{n} \tilde\theta_m(\Fb)^{Y_m}
\bigl\{1 - \tilde\theta_m(\Fb)\bigr\}^{1 - Y_m},
\end{equation}
where $\tilde\theta_m$ has the form \eqref{eq:conversion} and the weights $\tilde p(\Fb)$ are shared by all players,
whatever their shots. Under the SDCDM and \ref{cond:marks}, the outcomes given the shots follow the same form with
weights $\Pr(\Fb \mid \mathbf{N})$ that depend on the shot counts $\mathbf{N}$. For a footed shot from zone $z$ with goal
probabilities $\theta^{(0)} < \theta^{(1)}$ without and with $F_z$, and $W_z(\mathbf{N}) = \Pr(F_z = 1 \mid
\mathbf{N})$,
\begin{equation}\label{eq:conv-identity}
\Pr(Y = 1 \mid \upsilon, \mathbf{N}) = \theta^{(0)} + W_z(\mathbf{N})\, \bigl(\theta^{(1)} - \theta^{(0)}\bigr).
\end{equation}
The finishing gap has the weight $W_z(\mathbf{N})$, which a conversion-only model fixes across players.
Proposition~\ref{prop:selection}, proved in Section~\sref{sec:s-selection}, shows that a likelihood conditional on
observed shots can be misspecified when selection and response attributes (style and finishing) share
meta-attributes, which can lead to inconsistent estimates of the prevalence and response parameters.

\begin{proposition}[Ignoring informative shot selection]\label{prop:selection}
Assume \ref{cond:positivity}, \ref{cond:support}, \ref{cond:exposure}, and \ref{cond:marks}, and let the finishing
attribute $F_z$ share its parent with a style attribute $S_k$.
\begin{enumerate}[label=(\roman*)]
\item The conversion-only likelihood, which conditions on the observed shots, is misspecified: for every row and every
footed bin of zone $z$, $W_z(\mathbf{N})$ is not constant over the shot counts $\mathbf{N}$ with at least one shot in
that row and bin, so no law of the form \eqref{eq:conversion-only} is the law of the outcomes given the shots.
\item Its estimates can be inconsistent: in a two-class version of the model with one row and one strong-foot bin, the
conversion-only estimator of the finishing prevalence, baseline, and lift, on a compact parameter set with the truth in
its interior, converges to values other than the truth, and so does its posterior when that limit is unique and the
model is locally asymptotically normal there.
\end{enumerate}
\end{proposition}

Part~(i) applies to every zone, since each finishing attribute shares its parent with its zone's shooting attribute.
Under positive loadings, frequent shooters from a zone more often hold its finishing attribute and take a
disproportionate share of the shots, so a conversion-only fit reflects the share of finishers among them rather than in
the population. In the two-class model of Section~\sref{sec:s-selection}, with parameters close to the fitted ones,
its limit overstates the prevalence (Figure~\sref{fig:s-selection}), a bias that more players do not remove, whereas modeling the shot generation process removes it under
\ref{cond:marks}. Identity~\eqref{eq:conv-identity} also shows why one season says little about the prevalence under
any model, since for shots of given difficulty the goal rate depends on the prevalence and the lift almost entirely
through their product. Section~\ref{sec:simulation} examines these results over one season, in which shot counts
sharpen the classification of finishers while every model's prevalence estimate stays near its prior.

\section{Simulation studies}\label{sec:simulation}

Theorem~\ref{thm:identifiability} and Proposition~\ref{prop:selection} hold as the number of players grows, whereas a
league season gives most players a few dozen shots. In this section, we provide an overview of simulation studies of
the Spatial Deep Cognitive Diagnostic Model (SDCDM) at this scale, with all five studies in full in
Section~\sref{sec:s-simulation} and Figure~\sref{fig:s-simulation-full} of the \suppname{}.

The studies reuse the match schedules, minutes, positions, and game-state exposures of 2015/16, so that shots are as
sparse as in real play. \label{sec:sim-recovery}Simulation~1 fits 50 replicates of the four-league design at each of
three finishing lifts, $\beta = 0.15$, $0.27$, and $0.50$, against a Bayes ceiling, the posterior at the true
parameters. \label{sec:sim-selection}Simulation~2, on the Premier League design at $\beta = 0.27$, crosses the deep
loading of finishing on its parent (0, 1, or 2, where 0 makes finishing unrelated to style) with the style-lift scale
$\tau \in \{0.35, 0.7\}$. Each comparator drops one part of the SDCDM. The conversion-only model
\eqref{eq:conversion-only} drops the shot counts, the shared-attribute model gives each zone's finishing lift to its
style attribute, and logistic expected goals (logistic xG) score players by their standardized goals above
expectation.

Based on these results, we draw three conclusions. (1) The SDCDM recovers what one season can reveal, classifying every
attribute almost as well as the Bayes ceiling, although for finishing that ceiling is itself only about 0.62, because a
few dozen shots per player leave finishers and non-finishers overlapping. (2) Shot choices improve the classification
of finishers once style and finishing are linked. When finishing is unrelated to style, the SDCDM identifies finishers
slightly less well than the conversion-only model, because it estimates deep-layer parameters that carry no
information there. Once finishing shares a parent with style, the SDCDM pulls ahead, and its lead grows steadily with
the strength of that link and with how distinct shooting styles are, reaching an AUC of 0.607 against 0.532 at the
strongest link and $\tau = 0.7$. The conversion-only model and logistic xG stay flat across the settings, since
neither uses shot choices, whereas the shared-attribute model improves with the link but stays below the SDCDM,
because it forces style and finishing to coincide (Section~\sref{sec:s-sim-results}). This demonstrates that, when
shooting style and finishing ability share common underlying attributes, jointly modeling shooting attempts and their
outcomes improves the estimation of finishing. \label{sec:sim-prevalence}(3) No model learns the prevalence of
finishing from one season. Each estimate stays near the value its own prior implies, about 0.6 for the SDCDM whatever
the truth, so its error reflects where its prior sits, near the real-data estimates, rather than what the data reveal.

\label{sec:sim-misspecified}Across four scenarios that depart from the model's assumptions but keep shooting style and
finishing positively linked, the SDCDM still classifies finishers best (Simulation~3,
Section~\sref{sec:s-sim-misspecified}). Under a negative association between style and finishing, however, the SDCDM
classifies finishers worse than chance because its positive loadings rule out that relationship. For this reason, we
check the sign of the association on the real data in Section~\ref{sec:app-comparison}. \label{sec:sim-seasons}Even
when the same players are followed over three seasons, the estimated prevalence of finishing remains near 0.6
(Simulation~5, Section~\sref{sec:s-sim-seasons}). The analysis that follows in Section~\ref{sec:application} therefore
evaluates finishing through player-level contrasts and shot swaps.

\section{Real Data Analysis}\label{sec:application}

We fit the Spatial Deep Cognitive Diagnostic Model (SDCDM) to the 8{,}658 open-play shots of the 2021/22 English Premier
League. Player-level attribute probabilities are computed from 200 thinned posterior draws, and expected-goals
contrasts, decompositions, shot swaps, and case studies from 1{,}000, for the 326 regular players with at least 900
minutes played.

\subsection{Model fit, ablations, and predictive performance}\label{sec:app-fit}\label{sec:app-comparison}

All four NUTS chains (4{,}000 draws each after warm-up) satisfy the convergence diagnostics of
Section~\ref{sec:model-computation}, and posterior predictive checks confirm that the fitted model reproduces both the
spatial shot distribution and goal totals. Across all zone--mode combinations, posterior predictive expected goals
remain within 6.6 goals of observed counts, with the largest discrepancy being a modest over-prediction on wide
strong-foot shots (102.6 expected vs.\ 96 observed). The player-level shot-count distribution is likewise well
calibrated, predicting 52.7 players with zero shots against 55 observed, and all 31 summary statistics of league-wide
shot geometry fall within their 90\% posterior predictive intervals (Section~\sref{sec:s-checks}).

Posterior estimates sharply separate shooting style from finishing skill (Figure~\ref{fig:fields} and
Figure~\sref{fig:s-parameters}; intervals below are 95\% credible intervals). Style lifts are substantial and precisely
estimated, ranging from $\tau = 0.83$ for two-footed shooting to $\tau = 1.97$ $[1.80, 2.15]$ for aerial threat. By
contrast, finishing lifts are smaller and carry considerably greater uncertainty: $\beta = 0.32$ $[0.02, 0.74]$ for
central finishing, $0.20$ for wide-angle finishing, and $0.53$ for long-range finishing. In the deep layer, box threat
loads most strongly on aerial threat ($4.43$) and perimeter threat on wide-box shooting ($4.28$), whereas the loadings
on the finishing attributes are weakly identified. Consistent with Sections~\ref{sec:ident-selection}
and~\ref{sec:simulation}, a single season provides limited information about the population prevalence of finishing
skill: although posterior mean finishing prevalences range from $0.57$ to $0.73$, the corresponding deep-layer
intercepts retain posterior standard deviations of $0.95$ to $1.08$, essentially matching their $\mathcal{N}(0, 1)$
prior scale.

The additional data sets in Table~\ref{tab:data} exhibit the same structural separation, with style lifts spanning
$0.85$ to $1.70$ compared with finishing lifts of $0.16$ to $0.49$ across the women's leagues and Impect's Bundesliga
(Section~\sref{sec:s-other}). In prior sensitivity checks, varying the priors on the lifts, the Gaussian-process
length-scales, and the gamma frailty changes the posterior profiles of 7\% to 15\% of regular players, mainly through
wide-angle finishing. These alternatives shift leave-one-player-out (LOO) predictive fit by no more than roughly one
standard error. The prior on the deep-layer intercepts matters more, and widening it to $\mathcal{N}(0, 2^2)$ changes 26\% of the
profiles, mostly through wide-angle finishing, as expected when a single season provides little information about
finishing prevalence (Section~\sref{sec:s-sensitivity}).

We compare the SDCDM against restricted and unrestricted alternatives fitted to the 2015/16 men's leagues
(Section~\sref{sec:s-comparison}). First, the conversion-only model of Proposition~\ref{prop:selection} recovers
finishing lifts of comparable magnitude ($0.22$, $0.23$, and $0.35$) but leaves finishing prevalences anchored at their
prior. Second, collapsing each zone's style and finishing attributes into a single shared attribute reduces the central
finishing lift from $0.22$ to $0.07$, as the far more abundant shot counts dominate estimation and reduce the shared
attribute to a shot-location indicator. Third, replacing the 19-parameter deep layer with a saturated 255-parameter
distribution over all 256 profiles yields similar lifts; moreover, all 15 pairwise log odds ratios between style and
finishing attributes have 95\% credible intervals covering zero across the 2015/16 men's leagues, the women's leagues,
and the Bundesliga, indicating no empirical evidence of the negative style--finishing association explored in
Simulation~3.

\begin{table}[tp]
\caption{Out-of-sample predictive comparisons, reported as SDCDM minus comparator (negative differences favor the SDCDM
for log loss and MSE; positive differences favor the SDCDM for log predictive density). \emph{Shot-level log loss}:
match-grouped five-fold cross-validation against the best logistic expected-goals baseline (95\% match-resampled
intervals). \emph{Held-out shot counts}: log predictive density by cell and mode against the count model without
attributes ($\pm 1$ standard error). \emph{Team-match goals}: mean squared error per team-match against summed logistic
expected goals, with the SDCDM's expected goals also summed over the shots, and with matchday-resampled 95\% intervals
or the range across ten fixed hold-out splits (in parentheses).}
\label{tab:predictive}
\small
\begin{tabular}{@{}lrrl@{}}
\toprule
 & SDCDM & Comparator & Difference \\
\midrule
\multicolumn{4}{@{}l}{\emph{Shot-level log loss}} \\
Premier League 2021/22 & 0.2911 & 0.2916 & $-0.0006$ $[-0.0016, +0.0006]$ \\
Men's leagues 2015/16 & 0.2504 & 0.2504 & $+0.0000$ $[-0.0007, +0.0007]$ \\
Premier League 2015/16 & 0.2611 & 0.2588 & $+0.0022$ $[+0.0001, +0.0044]$ \\
Women's leagues 2023/24 & 0.2770 & 0.2765 & $+0.0005$ $[-0.0008, +0.0019]$ \\
Bundesliga 2023/24 & 0.2948 & 0.2941 & $+0.0007$ $[-0.0005, +0.0020]$ \\
\addlinespace
\multicolumn{4}{@{}l}{\emph{Held-out shot counts, Premier League 2021/22}} \\
Log predictive density & $-46{,}196.5$ & $-46{,}985.3$ & $+788.9 \pm 82.8$ \\
\addlinespace
\multicolumn{4}{@{}l}{\emph{Team-match goals, mean squared error}} \\
2015/16, leave one matchday out & 1.2938 & 1.3010 & $-0.0072$ $[-0.0194, +0.0047]$ \\
2015/16, fixed hold-out & 1.4216 & 1.4380 & $-0.0164$ $(-0.0271, -0.0103)$ \\
2021/22, leave one matchday out & 1.3628 & 1.3660 & $-0.0032$ \\
2021/22, fixed hold-out & 1.3588 & 1.3737 & $-0.0149$ $(-0.0180, -0.0091)$ \\
\bottomrule
\end{tabular}
\end{table}

Table~\ref{tab:predictive} evaluates out-of-sample predictive accuracy. At the shot level, the SDCDM matches the
held-out log loss of the best logistic expected-goals model in four of five data sets, trailing only on the 2015/16
Premier League fitted in isolation (by 0.9\%). Proprietary provider models, which incorporate additional
features and training data, achieve the lowest log loss where available and tie the SDCDM on the 2021/22
Premier League. Figure~\sref{fig:benchmarks} further compares the SDCDM with two Bayesian conversion-only models,
including a spatial item-response analogue of \citet{das2026spatial}. Unlike conversion-only benchmarks, the SDCDM
jointly predicts shot locations and rates, where the style attributes improve held-out log predictive density by
$789 \pm 83$ (Section~\sref{sec:s-benchmarks}). For team-match goal totals in Table~\ref{tab:predictive}, the SDCDM's player-adjusted expected goals are summed over the shots in both seasons, as logistic expected goals are. Evaluated on this common basis, the SDCDM yields lower mean squared error than summed logistic expected goals under every validation scheme in 2015/16 and in all ten fixed hold-out splits in 2021/22. When one matchday is left out at a time, however, the matchday-resampled 95\% interval for the difference includes zero in 2015/16, and the difference in the smaller single 2021/22 season stays within sampling variability.
Overall, the SDCDM achieves competitive shot-level calibration and modest gains in team-level goal prediction while
jointly estimating interpretable latent profiles of shot selection.
\subsection{Substantive findings: what shot choices reveal}\label{sec:app-questions}

We now address the three substantive questions posed in Section~\ref{sec:data-questions}.

\begin{figure}[tp]
\centering
\includegraphics[width=\linewidth]{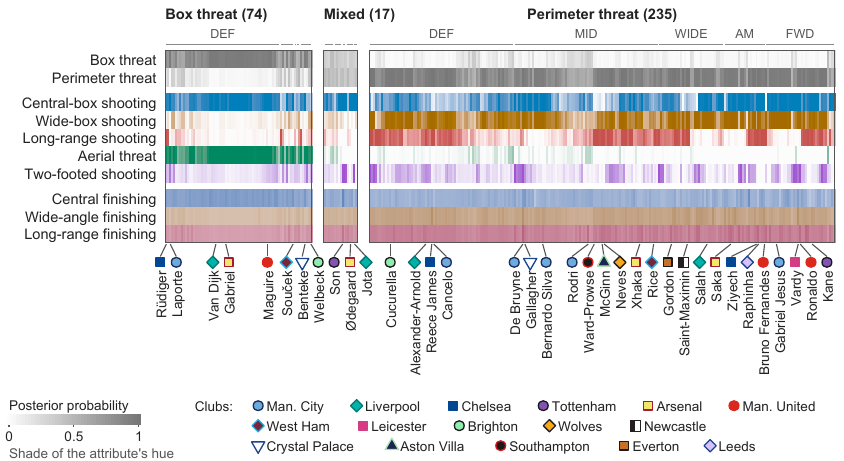}
\caption{Latent player profiles in the 2021/22 Premier League. Each column corresponds to one of the 326 regular
players ($\ge 900$ minutes), and each row to an attribute, shaded in the attribute's hue by its posterior inclusion
probability (gray for the meta-attributes). Players are grouped by their modal meta-attribute (74 box threats, 17
mixed players with both meta-attribute probabilities at most $0.5$, and 235 perimeter threats) and then by position;
named players are indicated below their columns with club-coded markers. Of the 74 box threats, 58 are defenders and 70
hold aerial threat. Style attributes separate players sharply, whereas all finishing probabilities lie between $0.38$
and $0.94$, reflecting weak single-season separation of finishing skill.}
\label{fig:types}
\end{figure}

\paragraph{Q1. Player types and temporal persistence.}\label{sec:app-q1} Among the 326 regular players in
Figure~\ref{fig:types}, a majority have posterior probability exceeding $0.5$ of holding central-box shooting ($262$) or
wide-box shooting ($210$), whereas fewer hold long-range shooting ($131$), aerial threat ($71$), or two-footed shooting
($65$). The 74 box threats consist predominantly of center-backs who attack set pieces aerially (e.g., Van Dijk,
R\"udiger, Maguire), alongside a small number of target forwards (e.g., Benteke). The 235 perimeter threats span
shooting full-backs (Alexander-Arnold, Cancelo), central midfielders (Ward-Prowse), and high-volume forwards (Kane,
Ronaldo, Vardy). Son exhibits a distinct mixed profile, holding central-box and two-footed shooting with posterior
probability $1.00$ but neither meta-attribute.

These latent style profiles persist across seasons (Figure~\ref{fig:motivation}). Across the 736 male players with at
least five shots and ten matches in both 2015/16 and 2017/18, posterior probabilities for box threat and perimeter threat exhibit inter-season
correlations of $0.76$ and $0.75$, approaching the persistence of expected goals per 90 minutes ($0.79$). By contrast,
central finishing correlates at only $0.14$---comparable to raw goals above expectation ($0.19$)---while the higher
correlations for wide-angle ($0.70$) and long-range ($0.71$) finishing arise primarily through their shared parent,
perimeter threat. The persistence gap between shot generation and conversion documented by
\citet{mchale2014identifying} thus extends to spatial and modal shot selection even after adjusting for position and
team strength. Profiles also replicate across data providers: for the 15 Bayer Leverkusen players with at least 900
minutes in separate fits to StatsBomb and Impect event data, meta-attribute and style posterior probabilities correlate
at $0.73$ to $0.97$ (Section~\sref{sec:s-data-calibration}). Furthermore, the profiles carry forward-looking predictive
value: fitted to 2015/16, the SDCDM improves 2017/18 out-of-sample log predictive density over a population baseline by
$0.38$ nats per player across 1{,}329 linked players, and with club effects carried forward it ranks the 699 regular
players' next-season goals per 90 minutes more accurately than carrying forward 2015/16 scoring rates (Spearman correlation $0.717$ vs.\ $0.646$;
Table~\sref{tab:forward}). Taken together, these results indicate that a player's spatial shot profile is a stable,
reproducible trait.

\paragraph{Q2. Marginal contribution of finishing skill.}\label{sec:app-q2} We next quantify the marginal effect of the
finishing attributes on expected goals per 90 minutes. Switching on a finishing attribute produces a small expected
gain: $+0.013$ $[0.001, 0.032]$ goals per 90 minutes for central finishing, $+0.007$ for long-range finishing, and
$+0.003$ for wide-angle finishing, compared with $+0.062$ for central-box shooting and $+0.074$ for aerial threat
(Figure~\sref{fig:contrasts}). Nevertheless, the finishing terms appropriately rank the season's largest over-performers
at the top: Son (22 goals from 13.9 Wyscout expected goals) ranks first at $+0.015$ $[+0.000, +0.059]$ per 90 minutes,
ahead of De Bruyne (15 from 4.9 expected) and Vardy (15 from 8.7), whereas Kane (13 goals from 16.0 expected) ranks
319th.

\begin{table}[tp]
\caption{Counterfactual conditional shot swaps in the 2021/22 Premier League: posterior mean model goals on player A's
realized shots under player A's versus player B's finishing posterior, with the difference (B $-$ A) and its 95\%
credible interval from 1{,}000 posterior draws.}
\label{tab:shot-swap}
\small
\setlength{\tabcolsep}{4pt}
\begin{tabular}{@{}llrrrrc@{}}
\toprule
 & & & & \multicolumn{2}{c}{Model goals} & \\
\cmidrule(lr){5-6}
A's shots & B's finishing & Shots & A's goals & A's finishing & B's finishing & B $-$ A \\
\midrule
Son & Kane & 80 & 22 & 12.96 & 11.77 & $-1.19$ $[-4.37, +0.01]$ \\
Kane & Son & 116 & 13 & 13.87 & 14.78 & $+0.91$ $[-0.06, +3.45]$ \\
Son & Salah & 80 & 22 & 12.96 & 12.22 & $-0.74$ $[-3.47, +0.01]$ \\
Salah & Son & 122 & 18 & 18.22 & 19.03 & $+0.81$ $[-0.15, +4.01]$ \\
Kane & Ronaldo & 116 & 13 & 13.87 & 14.14 & $+0.27$ $[-0.08, +0.92]$ \\
De Bruyne & Salah & 65 & 15 & 5.91 & 5.62 & $-0.29$ $[-1.09, -0.02]$ \\
\bottomrule
\end{tabular}
\end{table}

To isolate finishing from shot selection on realized chances, Table~\ref{tab:shot-swap} reports counterfactual
conditional shot swaps, evaluating player A's observed shots (holding location, mode, covariates, opponent, and
goalkeeper fixed) under player B's posterior finishing distribution. Applying Kane's finishing to Son's 80 shots lowers
expected goals from $12.96$ to $11.77$, a difference of $-1.19$ $[-4.37, +0.01]$ goals over the season. Every other pair
in Table~\ref{tab:shot-swap}---as well as analogous swaps among Messi, Ronaldo, Su\'arez, and Vardy in 2015/16
(Section~\sref{sec:s-swaps})---shifts season totals by less than one goal. Thus, Son's estimated finishing advantage
over Kane accounts for roughly one goal over a full season, with most of the discrepancy between his 22 observed goals
and $12.96$ model goals attributable to single-season binomial variation.

This strong shrinkage is driven by the inherent sampling noise of a few dozen Bernoulli trials rather than by the
binary discretization of $\Fb_i$. Among the 23 Women's Super League players in 2023/24 with at least 30 footed shots,
the empirical spread of raw conversion above expectation is $0.55$ on the log-odds scale, compared with $0.015$ for the
SDCDM finishing estimates and $0.039$ for a continuous-ability counterpart. A residualized goals-above-expectation
test \citep{bajons2026rethinking} corroborates this conclusion: no player in the 2021/22 Premier League achieves
statistical significance after Benjamini--Hochberg false discovery rate control \citep{benjamini1995controlling}.
Consequently, a single season of goals above expectation provides weak evidence of true finishing skill.

\paragraph{Q3. Decomposition into team context, creation, and finishing.}\label{sec:app-q3}
To disentangle club strength from individual shot selection and conversion, we decompose each player's model-implied
expected goals per 90 minutes against two counterfactual reference players. Both references match the player's
position, game-state exposure, and minutes while holding the population attribute distribution, but one plays for a
league-average team and the other for the player's actual club. The difference between these two references defines
\emph{team context}; the remaining gap between the player and the same-club reference is partitioned via symmetric
Kitagawa--Oaxaca weights \citep{kitagawa1955components, oaxaca1973male} into \emph{creation} (attributable to shot
selection $\Sb_i$) and \emph{finishing} (attributable to conversion $\Fb_i$).

Across the six leading attackers in Figure~\ref{fig:trajectories}, 2021/22 output differences are governed almost
entirely by team context and creation. Although Son outscored Kane by 22 open-play goals to 13, Kane ranks higher in expected
goals per 90 minutes ($0.336$, 8th) than Son ($0.307$, 15th). Sharing nearly identical team context as teammates,
Kane's advantage stems from creation (including the higher positional baseline of a central forward), only partially
offset by Son's finishing (Table~\sref{tab:pairs}). Salah leads Son by $+0.111$ $[+0.043, +0.147]$ expected goals per
90 minutes, nearly all attributable to Liverpool's stronger team context, whereas Ronaldo's $0.426$ (2nd in the league)
combines a near-zero team context at Manchester United with the league's highest creation term. Game state has a
comparatively modest effect: trailing by one goal late in a match adds $+0.011$ $[-0.012, +0.034]$ expected goals per
90 minutes through elevated shot volume (Figure~\sref{fig:contrasts}). Separating team context from individual shot
creation is therefore central to player evaluation and recruitment.

\subsection{Longitudinal case studies}\label{sec:app-stars}\label{sec:cases}

\begin{figure}[tp]
\centering
\includegraphics[width=\linewidth]{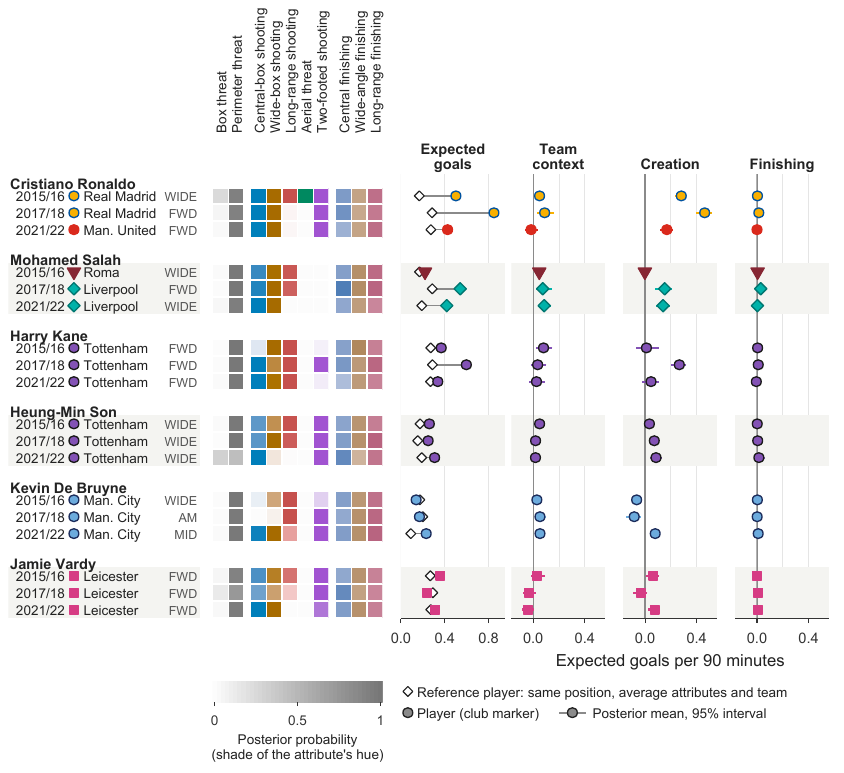}
\caption{Longitudinal profiles for six players across three independent model fits: StatsBomb 2015/16 men's leagues,
Wyscout 2017/18 men's leagues, and Wyscout 2021/22 Premier League. Each row corresponds to a player-season, annotated
with club and provider-recorded position. Left: posterior inclusion probabilities for each attribute. Right: posterior
mean expected goals per 90 minutes (filled club marker with 95\% credible interval) relative to a league-average-team
reference player (open diamond) matched on position, game state, and minutes, together with the Kitagawa--Oaxaca
decomposition into team context, creation, and finishing. Because fits differ in provider, league population, and
position definitions, totals and binary profiles compare more directly across seasons than individual decomposition
terms. Across all trajectories, creation and team context dominate finishing.}
\label{fig:trajectories}
\end{figure}

To illustrate these mechanisms at the individual level, Figure~\ref{fig:trajectories} tracks six prominent attackers---%
Cristiano Ronaldo, Mohamed Salah, Harry Kane, Heung-Min Son, Kevin De Bruyne, and Jamie Vardy---across all three fits
(each with at least 900 minutes per season).

Ronaldo takes the most shots of the six in 2015/16 and 2017/18, at $5.26$ and $5.70$ per 90 minutes, shifting his
shooting closer to goal between those two seasons as attempts from outside the box fall from $1.58$ to $0.79$ per 90
minutes while central-box attempts rise. In 2021/22, he shoots less overall, at $3.27$ shots per 90 minutes, with $0.48$
from outside the box. In 2017/18, he reaches $0.849$ $[0.809, 0.893]$ expected goals per 90 minutes---the highest among
regular players across the five leagues---driven predominantly by creation. Salah's transition from a wide role at Roma
to the focal point of Liverpool's attack reflects gains in both team context and creation: he rises from 170th among
regular players at Roma ($0.220$) to 6th across the five leagues in 2017/18 ($0.541$), when he scored 31 open-play
goals. His finishing contribution that season, $+0.029$ $[+0.005, +0.065]$, is the largest across all 18 player-seasons
yet remains small relative to his creation term.

Kane and Son, teammates at Tottenham Hotspur across all three seasons, follow distinct trajectories. Kane retains long-range
shooting throughout and peaks in 2017/18 through creation (2nd across the five leagues at $0.597$). Son progresses from
a rotational wide player ($1{,}258$ minutes in 2015/16) to Tottenham's primary scorer, retaining two-footed shooting
across all three fits as his creation climbs. For De Bruyne and Vardy, positional classification and club strength
strongly influence the decomposition: De Bruyne's creation term is negative when recorded as a wide player and later as
an attacking midfielder, partly reflecting shifts in the positional baseline, while Vardy concentrates his attempts
inside the penalty area as Leicester's team context turns negative.

Across all 18 player-seasons, finishing contributions span a narrow range from $-0.005$ to $+0.029$ expected goals per
90 minutes, whereas creation spans $-0.084$ to $+0.462$. Career output therefore varies primarily through changes in
shot creation and team context rather than conversion. Meanwhile, core style attributes persist across all three
independent fits, such as long-range shooting for Kane and two-footed shooting for Ronaldo and Son, which reinforces the
conclusions of Q1.

These trajectories point to four concrete lessons for scouting, coaching, and contract valuation:
\begin{enumerate}
\item \emph{Discount single-season finishing surges when projecting future goals.} Even in historically prolific
conversion seasons, such as Salah's 2017/18 (31 open-play goals, $+0.029$ finishing) or Son's 2021/22 (22 goals,
$+0.015$), estimated finishing skill accounts for only a small fraction of total expected output. Paying a transfer
or wage premium for one season of high goals above expectation risks overpaying for binomial noise.
\item \emph{Separate portable creation from club-specific team context.} Comparing Salah's move from Roma to Liverpool
with Ronaldo's 2021/22 season at Manchester United illustrates why raw expected goals can mislead recruitment. A player
whose output is buoyed by a dominant club's team context may regress upon moving to a weaker side, whereas a player
generating a large creation term in a neutral or negative team context (such as Ronaldo at Manchester United or Vardy
as Leicester declined) demonstrates individual chance-getting that is more likely to translate across environments.
\item \emph{Match persistent style profiles to tactical roles.} Because style attributes such as two-footedness (Son,
Ronaldo) and long-range shooting (Kane) remain stable across seasons and data providers, they
offer a reliable basis for evaluating tactical fit---for example, identifying forwards who can threaten from both
sides of the box versus midfielders who stretch compact defenses from distance.
\item \emph{Account for role and age-related spatial adaptation.} Ronaldo's steady reduction in long-range volume
($1.58$ to $0.48$ per 90 minutes) and Vardy's concentration inside the penalty area show that aging attackers can
sustain high-value output by moving their shots away from long range and into the penalty area. Conversely, De Bruyne's negative creation
term highlights a practical caveat for analysts: because creation is measured relative to a positional baseline,
evaluating hybrid or playmaking players requires reading their spatial profile alongside their recorded tactical role.
\end{enumerate}

\section{Discussion}\label{sec:discussion}

In this paper, we have developed a Spatial Deep Cognitive
Diagnostic Model (SDCDM) for jointly characterizing shooting style
and finishing ability in soccer. Unlike conventional expected goals
models that condition on observed shooting attempts, the SDCDM
explicitly accounts for informative shot selection and captures
dependence between shooting style and finishing attributes through
shared latent meta-attributes. We have established theoretical
results concerning model identifiability and the consequences of
ignoring informative item selection, and developed an efficient
posterior computation procedure through exact likelihood
factorization. Our analyses of professional soccer data across
multiple competitions, seasons, and data providers demonstrate
that the proposed framework identifies interpretable and
reproducible player attributes while improving the prediction of
future scoring performance. More importantly, our decomposition
of expected scoring contributions reveals that team context and
individual chance creation account for substantially more variation
among leading attackers than finishing ability alone. These
findings provide new insights into individual scoring performance
and suggest that player evaluation and recruitment may benefit
from greater emphasis on persistent shooting characteristics
rather than conventional measures of finishing performance.
From a broader statistical perspective, the SDCDM provides a
framework for latent attribute learning in settings where both
the observation mechanism and response behavior depend on
underlying individual attributes.

Despite these contributions, the proposed framework has several
limitations. First, the SDCDM relies on a prespecified structure
of discrete latent attributes and their relationships with
higher level meta-attributes. Although this formulation facilitates
interpretability and establishes a foundation for identifiability,
it may not fully capture the complexity and heterogeneity of
individual shooting abilities. Second, the current framework
characterizes player attributes within individual seasons without
explicitly modeling their temporal evolution. Changes in player
abilities associated with aging, injuries, tactical adjustments,
and transfers between teams are therefore not directly accommodated.
Third, although the proposed model accounts for important
contextual factors, observed shooting attempts reflect both
individual decisions and the opportunities available to players.
Without detailed information on player movements, defensive
pressure, and alternative actions preceding a shot, it remains
challenging to fully distinguish individual shooting preferences
from opportunity availability. Consequently, the proposed
decomposition should be interpreted as a model-based
characterization of scoring contributions rather than a causal
attribution of individual and team effects.

These limitations motivate several directions for future research.
From a methodological perspective, an important extension is
to develop more flexible deep cognitive diagnostic models that
allow the number and dependence structure of latent attributes
to be learned from the data while preserving interpretability
and identifiability. Incorporating dynamic latent attribute
structures would further enable the characterization of individual
skill development, temporal changes in shooting profiles, and
adaptation to different team environments. Another promising
direction is to integrate informative item selection with causal
inference to better distinguish individual decision making from
contextual influences. From an application perspective, integrating
high-resolution tracking data with event data would allow more
comprehensive characterization of available shooting opportunities,
defensive configurations, and interactions among players.
Such developments could facilitate the evaluation of player
compatibility with different tactical systems, the prediction of
performance following transfers, and the identification of
individual development needs. Beyond soccer, extending the
SDCDM to other sports and scientific applications in which
individuals selectively generate observations according to
their underlying attributes represents another promising
direction for statistical research.
\makeatletter\let\input@path\@undefined\makeatother

\FloatBarrier   
\section*{Data and code availability}
The event data of the 2021/22 Premier League and of Euro~2020 were provided by Hudl Wyscout under an agreement that
allows their analysis and the publication of results but not their redistribution. The other event data are public
releases by StatsBomb \citep{statsbomb_open_data}, by Wyscout for the 2017/18 season and the 2018 World Cup
\citep{pappalardo2019} and by Impect \citep{impect2026open}. The code for data processing, model fitting and analysis
is released with the paper, together with the derived results.

\bibliographystyle{plainnat}
\bibliography{references}

\clearpage
\appendix
\startcontents[appendix]
\begingroup
  \setlength{\parindent}{0pt}
  \setlength{\parskip}{0pt}
  \pdfbookmark[0]{Contents of the Appendix}{appendix.contents}
  {\Large\bfseries Contents of the Appendix\par}
  \medskip
  \normalsize
  \let\AppendixContentsRef\ref
  \renewcommand{\ref}[1]{\AppendixContentsRef*{#1}}
  \printcontents[appendix]{app}{1}[2]{%
    \contentsmargin{20pt}%
  }
  \clearpage
\endgroup
\let\appendixsection\section
\renewcommand{\section}{\FloatBarrier\appendixsection}   
\startsupplement

\section{Data processing}\label{sec:s-data}

This section documents the data processing behind Section~\mref{sec:data}. We describe the event data sets, explain how
preferred feet were assigned, and define the pitch coordinates, player positions, and exposure. We also detail each
provider's shot covariates and compare providers on matches that two of them recorded.

\subsection{Data sets}\label{sec:s-data-sets}

Event data from professional matches record every shot with its location, striking body part, chance context, and
outcome, together with the lineups, substitutions, and goals used to rebuild each player's minutes. Our main analysis
uses Wyscout event data covering all 380 matches of the 2021/22 English Premier League, from which 8{,}658 of the
9{,}140 recorded shots enter the Spatial Deep Cognitive Diagnostic Model (SDCDM). We use Wyscout's records of the 51
matches of Euro~2020 to check these data against a second provider. The remaining data sets come from StatsBomb, Wyscout
(for 2017/18 and the 2018 World Cup), or Impect. Together, these data sets allow us to assess the Premier League
findings across other leagues and seasons, in women's soccer, and under alternative providers.

StatsBomb's 2015/16 release \citep{statsbomb_open_data} covers the Premier League, La~Liga, Serie~A, and Ligue~1,
together with Bayer Leverkusen's 34 Bundesliga matches. Wyscout's 2017/18 release \citep{pappalardo2019,
pappalardo2019playerank} covers those four leagues and the Bundesliga. For women's soccer, StatsBomb provides five
leagues in 2023/24 and four seasons of the FA Women's Super League (WSL; 2018/19, 2019/20, 2020/21, and 2023/24), in
which players are followed across seasons through consistent identifiers. In addition, Impect provides the 2023/24
German Bundesliga \citep{impect2026open}, and StatsBomb's 2023/24 Leverkusen data cover 34 of the same matches.
Table~\ref{tab:s-data} lists every data set.

\begin{table}[tp]
\caption{Event data sets. Shots and players are those that enter each fit: the open-play shots of outfield players with
a known position. The provider checks give the shots paired between the two providers. $^{a}$Premier League, La~Liga,
Serie~A, Ligue~1, and Leverkusen's Bundesliga matches. $^{b}$The same four leagues and the Bundesliga. $^{c}$Five
leagues; players are player--league units. $^{d}$The four seasons above together; players are player-seasons.}
\label{tab:s-data}
\small
\setlength{\tabcolsep}{3pt}
\begin{tabular}{@{}llrrrrr@{}}
\toprule
Data set & Provider & Matches & Shots & Players & Goals & Goals per shot \\
\midrule
\multicolumn{7}{@{}l}{\emph{Fitted}} \\
Premier League 2021/22 & Wyscout & 380 & 8{,}658 & 495 & 935 & 0.108 \\
Men's leagues 2015/16$^{a}$ & StatsBomb & 1{,}551 & 36{,}165 & 2{,}311 & 3{,}501 & 0.097 \\
Men's leagues 2017/18$^{b}$ & Wyscout & 1{,}826 & 40{,}136 & 2{,}368 & 4{,}259 & 0.106 \\
Women's leagues 2023/24$^{c}$ & StatsBomb & 771 & 19{,}244 & 1{,}415 & 2{,}062 & 0.107 \\
FA WSL 2018/19 & StatsBomb & 107 & 2{,}670 & 216 & 284 & 0.106 \\
FA WSL 2019/20 & StatsBomb & 87 & 2{,}115 & 215 & 226 & 0.107 \\
FA WSL 2020/21 & StatsBomb & 131 & 3{,}087 & 249 & 355 & 0.115 \\
FA WSL 2023/24 & StatsBomb & 132 & 3{,}411 & 268 & 393 & 0.115 \\
FA WSL, four seasons$^{d}$ & StatsBomb & 457 & 11{,}283 & 948 & 1{,}258 & 0.111 \\
Bundesliga 2023/24 & Impect & 306 & 7{,}686 & 461 & 861 & 0.112 \\
Leverkusen 2023/24 & StatsBomb & 34 & 874 & 350 & 99 & 0.113 \\
\addlinespace
\multicolumn{7}{@{}l}{\emph{Provider checks}} \\
World Cup 2018 & StatsBomb, Wyscout & 64 & 1{,}505 & & & \\
Euro 2020 & StatsBomb, Wyscout & 51 & 1{,}138 & & & \\
Leverkusen 2023/24 & StatsBomb, Impect & 34 & 823 & & & \\
\bottomrule
\end{tabular}
\end{table}

Wyscout's 2021/22 Premier League exports comprise 8{,}694 open-play shots, 103 penalties, and 343 direct free kicks.
Goals rebuilt from the event records match every official score, and on open-play shots Wyscout's own expected goals
total 1{,}019 against 935 scored. To connect the two men's releases, we linked 1{,}329 of 2{,}311 outfield players in
StatsBomb's 2015/16 data to Wyscout's 2017/18 records by name, nationality, club, and position. We reviewed the 300 most
frequent shooters by hand, and the resulting links cover 69\% of players with at least 900 minutes in 2015/16, because
most unlinked players had left the five leagues. These links allow us to pool players under one profile and to forecast
the second season from the first.

From these event records, we restricted the analysis to open-play shots and excluded penalties, direct free kicks,
direct corners, and kick-off shots because the laws of the game fix their locations. We also excluded shots struck with
parts of the body other than the feet and head (0.2\% in StatsBomb's 2015/16 data) and shots from beyond 40 yards
(0.6\%). We assigned each remaining shot to one of three striking modes, classifying it as a strong-foot shot (using the
player's preferred foot), a weak-foot shot, or a header. We also divided the attacking area into three spatial zones.
The \emph{central} zone covers the part of the penalty area within the width of the goal area, and the \emph{wide} zone
covers the remainder of the penalty area. The \emph{outside} zone consists of everything beyond the penalty area. Of the
36{,}165 shots in StatsBomb's 2015/16 data that enter the SDCDM, 41\% come from the central zone, 20\% from the wide
zone, and 39\% from outside. By mode, 65\% are strong-foot shots, 18\% are weak-foot shots, and 17\% are headers.
Because headers from outside the penalty area are rare (18 in 2015/16), we treat them as structural zeros.

\subsection{Preferred feet}\label{sec:s-data-feet}

Classifying a footed shot by mode requires knowing the player's preferred foot, a field absent from Wyscout's 2021/22
Premier League and Euro~2020 exports. For the Premier League, we obtained preferred feet first from Transfermarkt
\citep{dcaribou2026transfermarkt}, matched by club and name, and used it for this field alone without redistribution.
Transfermarkt matches 499 of the 537 players and supplies a right or left foot for 484 of them. For the rest, Wyscout's
2017/18 records under the same player identifiers supplied 19 more, and the majority foot of players with at least five
footed shots added another 5. We counted the 12 footed shots of the remaining 29 players as strong-foot shots. The
fifteen players that Transfermarkt lists as two-footed, including Son, keep the primary foot from their 2017/18 record
or shots, so strikes with the other foot remain weak-foot shots. Where two sources give a foot, Transfermarkt agrees
with 99.3\% of the 282 feet from 2017/18 and 96.5\% of the 114 inferred from shots. Under this assignment, 22.9\% of the
footed shots entering the SDCDM from Wyscout's 2021/22 Premier League data are weak-foot shots, close to the 21.9\%,
22.7\%, and 20.5\% in StatsBomb's 2015/16 data, Wyscout's 2017/18 data, and StatsBomb's Euro~2020 data. Preferred feet for Euro~2020 were assigned from the same sources.

\subsection{Locations, positions, and exposure}\label{sec:s-data-coordinates}

We mapped Wyscout's coordinates piecewise linearly onto StatsBomb's $120 \times 80$ yard frame between the shared pitch
markings (the penalty and goal areas, their side lines, and the penalty spot). For the shot counts, a grid of 2-yard
cells covers the 40 yards in front of the goal. Its cell edges lie on the lines of the penalty and goal areas so that
every cell falls in a single zone. Shot distances and other lengths are reported in meters, whereas the grid and the
40-yard limit follow the pitch markings set in yards by the laws of the game.

We assigned each player to one of five positions (defender, central midfielder, wide player, attacking midfielder, or
forward), defined as the formation role held longest. Because Wyscout's 2017/18 release records four coarse roles, we
split its midfielders and forwards by the mean location of their on-ball actions. This split reproduces StatsBomb's five
roles for 85.3\% of linked World Cup players.

Because a player's opportunity to shoot depends on playing time and match state, we recorded each player's minutes for
each team across ten game states. These states cross five classes of score difference from the team's point of view
($\le -2$, $-1$, $0$, $+1$, and $\ge 2$) with play before or after the 75th minute, extra time included. Whenever a goal
is scored, the game state changes from the following second. We reconstructed these minutes from lineups, substitutions,
red cards, and goals, and in the 2021/22 Premier League data they agree with Wyscout's recorded minutes to a median
ratio of 0.997. After we repaired missing or overrunning stints, every 2021/22 team-match lies within 0.7\% of eleven
players' time.

\subsection{Shot covariates}\label{sec:s-data-covariates}

The conversion layer adjusts for how each chance arises. Every provider records assist and rebound indicators, delivery
type, possession start (corner, free kick, throw-in, or counter-attack), and match context (home, late game, and score
difference), with Impect recording counter-attacks as attacking transitions. Deliveries include high balls and crosses
for all three providers, through balls for StatsBomb and Wyscout, and cut-backs for StatsBomb and Impect. Because
Wyscout's assist tags mark only a quarter of the passes that StatsBomb links to a shot, we counted a Wyscout shot as
assisted when a teammate made the possession's last delivery. In 2021/22, 84\% of shots classified as assisted by this
rule follow a pass with a shot-assist, assist, or key-pass tag.

Additional covariates depend on what each provider records. StatsBomb adds whether a shot is first-time, under pressure,
a one-on-one, or after a dribble. Its freeze frames give six more features: the open share of the goal mouth
\citep{pipping2025beyond}, the goalkeeper's distances from the goal center and from the ball, a missing goalkeeper, the
distance to the nearest defender, and the number of defenders between the ball and the posts. Impect, with 18 covariates
in all, adds first-time shots, one-on-ones, open goals, pressure on a 0 to 1 scale, distance to the nearest opponent,
and opponents between the ball and the goal. Wyscout records no freeze frames and therefore adds none of these extra
covariates. None of the covariates is a function of location alone.

\subsection{Provider comparison}\label{sec:s-data-calibration}

\begin{figure}[tp]
\centering
\includegraphics[width=\linewidth]{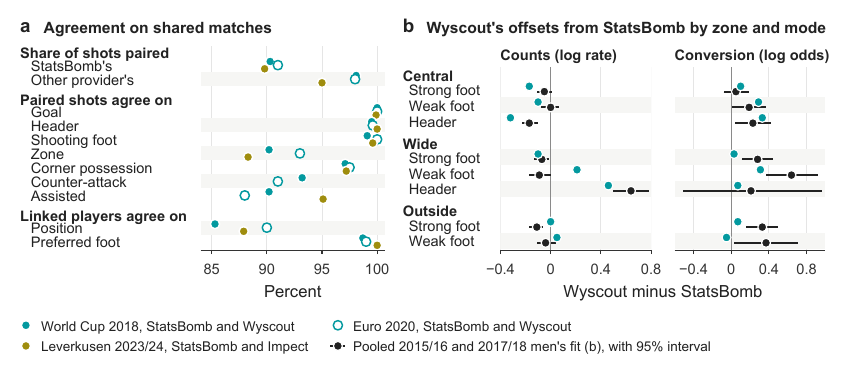}
\caption{Providers on shared matches. (a) StatsBomb's agreement with Wyscout at the 2018 World Cup (1{,}505 paired
shots) and Euro~2020 (1{,}138), and with Impect on Leverkusen's 2023/24 matches (823). (b) Wyscout's offsets from
StatsBomb by zone and mode, in log shot rate and log odds of scoring, on the shared World Cup matches and in the pooled
men's fit, with 95\% intervals (Section~\ref{sec:s-pooled}). The pooled offsets also absorb two seasons of change.}
\label{fig:s-providers}
\end{figure}

Comparing fits from different providers requires checking that they record the same shots in the same way. Three sets of
matches were recorded by two providers each. StatsBomb and Wyscout both recorded the 64 matches of the 2018 World Cup
and the 51 matches of Euro~2020, and StatsBomb and Impect both recorded Bayer Leverkusen's 34 Bundesliga matches of
2023/24. We paired matches, squads, and shots after removing each match set's median clock offset, which lay between
$-1.8$ and 0.8~s. On shots paired by match, player, and time, the providers agree almost completely on the fields that
determine a shot's mode and outcome (Figure~\ref{fig:s-providers}(a)). Goals agree in 99.9--100\% of paired shots,
headers in 99.5--100\%, and the shooting foot in 99.1--100\%.

However, Wyscout omits a fifth to a quarter of central headers, almost all of which are misses. At Euro~2020, for example,
both providers record 27 header goals, whereas Wyscout records 168 central headers against StatsBomb's 210. Wyscout also
places shots slightly farther from goal, raising mean shot distance at the 2018 World Cup by $1.86 \pm 0.31$~meters. On
the paired open-play shots of Euro~2020, the providers' own expected goals sum to 107.5 for StatsBomb and 132.8 for
Wyscout, against 119 goals.

In contrast, Impect aligns more closely with StatsBomb on Leverkusen's 2023/24 Bundesliga matches. Zone shares agree
within 0.021, with disagreements at the edges of the central zone, and conversion differs by $0.008 \pm 0.015$. To
account for these differences, fits that pool more than one provider add offsets $\Delta_{z,u}$ by zone and mode to
both the count log-intensity \EqIntensity{} and the conversion log-odds \EqConversion{}. Every provider after the first
takes its own such offsets, with the prior of Table~\ref{tab:model}. Figure~\ref{fig:s-providers}(b) compares the
offsets estimated on the shared World Cup matches with those of the pooled men's fit (Section~\ref{sec:s-pooled}).

To check whether inferred player attributes depend on the data provider, we compare the SDCDM fitted to StatsBomb's
Leverkusen matches with the fit to Impect's full Bundesliga season. For the 15 players with at least 900 minutes in both
fits, posterior probabilities of the meta-attributes and style attributes correlate at 0.73 to 0.97. Binary
classifications of whether each player holds an attribute likewise agree for 73\% to 100\% of these players
(Table~\ref{tab:s-leverkusen}). The estimated profiles therefore describe the players rather than the conventions of the
provider that recorded their shots. Because one fit covers the 34 matches of one club and the other a full league
season, the counts of holders can still differ, as for box threat (7 against 3).

\begin{table}[tp]
\caption{The same 15 Leverkusen players, with at least 900 minutes in both fits, under a fit to StatsBomb's 34
Leverkusen matches of 2023/24 and a fit to Impect's 2023/24 Bundesliga season: the number of players holding each
attribute (posterior probability above one half) in each fit, the share of players classified alike, and the correlation
of the posterior probabilities.}
\label{tab:s-leverkusen}
\small
\begin{tabular}{@{}lccc@{}}
\toprule
Attribute & Holders, StatsBomb / Impect & Classified alike & Correlation \\
\midrule
Box threat & 7 / 3 & 73\% & 0.75 \\
Perimeter threat & 8 / 9 & 80\% & 0.73 \\
Central-box shooting & 13 / 12 & 80\% & 0.73 \\
Wide-box shooting & 5 / 6 & 93\% & 0.88 \\
Long-range shooting & 13 / 9 & 73\% & 0.93 \\
Aerial threat & 7 / 3 & 73\% & 0.87 \\
Two-footed shooting & 7 / 5 & 87\% & 0.97 \\
Central finishing & 14 / 13 & 93\% & 0.86 \\
Wide-angle finishing & 14 / 13 & 93\% & 0.67 \\
Long-range finishing & 15 / 15 & 100\% & 0.84 \\
\bottomrule
\end{tabular}
\end{table}

\section{Proofs of the identifiability results}\label{sec:s-theory}

We prove Theorem~\ref{thm:identifiability} through five lemmas, which Section~\ref{sec:s-theorem} assembles. First, a
player's goals and misses across the mark space form a mixture of 256 negative multinomial laws
\citep{last2017lectures}, one for each attribute profile (Lemma~\ref{lem:representation}). The identifiability of
finite gamma mixtures \citep{teicher1963identifiability} then recovers the frailty shape and the components of the
mixture (Lemma~\ref{lem:mixture}). Next, contrasts among strong-foot, weak-foot, and header rates, which remain
distinct under \ref{a:positivity} and \ref{a:support}, identify the style attributes of each component, and the share
of goals among footed shots identifies its finishing attributes (Lemma~\ref{lem:labels}). Comparisons across
positions, feet, teams, and rows determine the parameters that all players share (Lemma~\ref{lem:design}), and
Kruskal's theorem \citep{kruskal1977three, allman2009identifiability} identifies the deep layer under \ref{a:deep}
(Lemma~\ref{lem:deep}). Finally, Section~\ref{sec:s-selection} proves Proposition~\ref{prop:selection}: a model of the
goals alone, which ignores how the shots were selected, is misspecified and inconsistent.

\subsection{The model in generative form}\label{sec:s-generative}

Fix a player, condition on the player's position and preferred foot, and drop the player index. A \emph{row} $r$ records
a team, a game state, an opponent, and an opposing goalkeeper; $T_r$ is the time the player spends on the pitch in
that row, and $\mathcal{R}$ is the set of rows with $T_r > 0$. Summing $T_r$ over opponents and goalkeepers gives the
exposure $T_{tg}$ of Section~\SecModelNotation. A bin $b = (c, u) \in \cB$ is a cell and a mode. For a style profile
$\Sb$, $\Lambda_{rb}(\Sb)$ denotes the intensity \EqIntensity{} with $T_r$ in place of $T_{tg}$. Besides its row and
bin, a shot has a \emph{mark} $\upsilon = (s, \xb)$, which records its exact location and its covariates and lies in a
Borel subset $\Upsilon$ of a Euclidean space. For a finishing profile $\Fb$, $\theta_{rb}(\upsilon; \Fb)$ denotes the
goal probability \EqConversion{} of a shot in row $r$ and bin $b$ with mark $\upsilon$; it depends on the row through
the opponent and goalkeeper effects. For an attribute profile $\mathbf{a} = (\Sb, \Fb) \in \{0,1\}^8$ and a frailty
$\omega > 0$, the model of Section~\SecModel{} takes the following form.

\begin{enumerate}[label=(M\arabic*)]
\item\label{m:counts} The numbers $N_{rb}$ of shots in row $r$ and bin $b$ are independent Poisson variables with
means $\omega \Lambda_{rb}(\Sb)$. Given these numbers, the marks of the shots are independent, and a shot in row $r$
and bin $b$ has mark distribution $M_{rb}$.
\item\label{m:outcomes} Given the shots and their marks, the outcomes are independent, and a shot in row $r$ and bin
$b$ with mark $\upsilon$ is a goal with probability $\theta_{rb}(\upsilon; \Fb)$.
\item\label{m:latent} The frailty $\omega$ has the $\GammaDist(\varrho, \varrho)$ law and is independent of the attributes,
whose law is that of the deep layer \EqDeep,
\[
p(\mathbf{a}) = \sum_{\wb \in \{0,1\}^2} \pi_{\wb} \prod_{k=1}^{5} \varpi_k(\wb)^{S_k} \{1 - \varpi_k(\wb)\}^{1 - S_k}
\prod_{z=1}^{3} \varpi_{5+z}(\wb)^{F_z} \{1 - \varpi_{5+z}(\wb)\}^{1 - F_z}
\]
for $\mathbf{a} = (\Sb, \Fb)$, where $\varpi_k(\wb) = \sigma\bigl(\eta_{k0} + \eta_{k1} w_{\mathrm{pa}(k)}\bigr)$ for the
eight fine attributes, of which $F_z$ is attribute $5 + z$.
\end{enumerate}

The identifiability theorem rests on the following assumptions. Lemmas~\ref{lem:representation}
and~\ref{lem:mixture} use only \ref{a:exposure} and \ref{a:marks}.

\begin{enumerate}[label=(A\arabic*)]
\item\label{a:positivity} \emph{Positivity.} $\beta_z > 0$ for every zone, $\tau_k > 0$ for every style attribute, and
$\eta_{k1} > 0$ for every fine attribute.
\item\label{a:support} \emph{Design support.} $\cB$ contains strong-foot bins in every zone, header bins in the
central zone, and weak-foot bins in at least one zone.
\item\label{a:deep} \emph{Deep layer.} $\Qb^{(2)}$ contains three copies of the $2 \times 2$ identity matrix after a
permutation of its rows.
\item\label{a:covariates} \emph{Conversion design.} (a) In some row and bin, no linear combination of the covariates
other than late game and score difference is a function of the location; that is, the conditional covariance of these
covariates given $s$, averaged over $s$, is positive definite. Late game and score difference are fixed within a row by
its game state, and their differences between rows that differ only in the game state span their space. (b) Within
each zone, the laws of the location of shots in the different modes, and of shots in rows that differ only in the
opponent and goalkeeper or only in the game state, are not mutually singular. (c) Team, opponent, and goalkeeper
effects each sum to zero.
\item\label{a:exposure} \emph{Exposure and frailty.} The times $T_r$ are observed, every pattern probability
$\pi_{\wb}$ is positive, and $\varrho \in (0, \infty)$.
\item\label{a:marks} \emph{Marks.} The mark distributions $M_{rb}$ do not depend on the attributes or the frailty.
\end{enumerate}

Conditions~\ref{a:deep} and \ref{a:covariates}(c), the sign restrictions in \ref{a:positivity}, and the ranges of
$\pi_{\wb}$ and $\varrho$ in \ref{a:exposure} hold by construction of the SDCDM. Conditions~\ref{a:support} and
\ref{a:covariates}(a)--(b), the observed minutes in \ref{a:exposure}, and the conditions of
Theorem~\ref{thm:identifiability} on positions, preferred feet, and teams can be checked in the shot and appearance
tables.

Condition~\ref{a:covariates} treats the covariates according to how they vary. Late game and score difference are
functions of the game state, which a row fixes, so no row can meet the requirement of part~(a) for them. Their
coefficients come instead from rows that differ only in the game state, just as the opponent and goalkeeper effects
come from rows that differ only in the opponent and goalkeeper. For example, a match that is level before and after
the 75th minute gives the late-game direction, and a goal before the 75th minute gives the score-difference direction.
Every other covariate varies within rows. Home does so only in a row that pools both meetings with an opponent, which
happens when the same goalkeeper faces the player's team in both, and part~(a) needs only one such row and bin.
Part~(b) concerns locations alone, because the proof removes the contribution of the covariates first. The full mark
distributions of two rows in different game states, or of a row of home matches and a row of away matches, are
mutually singular, whereas part~(b) asks only that their location distributions are not.

Two assumptions are substantive. First, under \ref{a:marks}, a finisher who creates cleaner chances within a cell,
for instance through unrecorded separation from defenders, has that advantage absorbed into $\beta_z$. Simulation~3
examines the estimator when this assumption fails (Section~\ref{sec:s-sim-misspecified}). Second, requiring the
deep-layer loadings to be positive rules out a style attribute and a finishing attribute that move in opposite
directions. We test this restriction with Simulation~3 and with a saturated model fitted to the data
(Sections~\ref{sec:s-sim-misspecified} and~\ref{sec:s-sensitivity}).

The likelihood of Section~\SecModelLikelihood{} differs from the likelihood of this generative model only by
factors that are free of the attributes, the frailty, and the parameters: the mark densities $\prod_m M_{r_m
b_m}(\mathrm{d}\upsilon_m)$, which involve none of them by \ref{a:marks}, and the multinomial split, with probabilities
proportional to $T_r$, of each count $N_{tgb}$ across opponents and goalkeepers. The two likelihoods are therefore
proportional, and the identification results below apply to the model as fitted.

\subsection{Representation}\label{sec:s-representation}

Let $\mathcal{H}$ be a finite partition of $\Upsilon$ into measurable sets. The \emph{items} are the triples $\ell =
(r, b, H)$ with $H \in \mathcal{H}$, and $N_{\ell 1}$ and $N_{\ell 0}$ count the goals and misses among the shots in row
$r$ and bin $b$ whose marks lie in $H$. For an attribute profile $\mathbf{a} = (\Sb, \Fb)$, write
\[
\mu_{\ell 1}(\mathbf{a}) = \Lambda_{rb}(\Sb) \int_{H} \theta_{rb}(\upsilon; \Fb)\, M_{rb}(\mathrm{d}\upsilon), \qquad
\mu_{\ell 0}(\mathbf{a}) = \Lambda_{rb}(\Sb) \int_{H} \{1 - \theta_{rb}(\upsilon; \Fb)\}\, M_{rb}(\mathrm{d}\upsilon),
\]
and $\bm{\mu}(\mathbf{a}) \in [0, \infty)^{\mathcal{J}}$ for the vector of these means, where $\mathcal{J}$ is the set of
the $2 |\mathcal{R}| |\cB| |\mathcal{H}|$ pairs of an item and an outcome. For $\varrho \in (0, \infty)$ and $\bm{\mu}
\in [0, \infty)^{\mathcal{J}}$, $\mathrm{NM}(\varrho, \bm{\mu})$ denotes the negative multinomial law on $\{0, 1, 2,
\dots\}^{\mathcal{J}}$: the law of a vector of counts whose entries, given a frailty $\omega \sim \GammaDist(\varrho,
\varrho)$, are independent Poisson variables with means $\omega \bm{\mu}$.

\begin{lemma}[Representation]\label{lem:representation}
Assume \ref{m:counts}--\ref{m:latent}, \ref{a:exposure}, and \ref{a:marks}, and write $\mathbf{N}$ for the vector of
goal and miss counts $(N_{\ell 1}, N_{\ell 0})_\ell$.
\begin{enumerate}[label=(\roman*)]
\item Given the attributes $\mathbf{a}$ and the frailty $\omega$, the counts $N_{\ell 1}$ and $N_{\ell 0}$ over all items
are independent Poisson variables with means $\omega \mu_{\ell 1}(\mathbf{a})$ and $\omega \mu_{\ell 0}(\mathbf{a})$.
\item Given the attributes $\mathbf{a}$ alone, $\mathbf{N} \sim \mathrm{NM}\{\varrho, \bm{\mu}(\mathbf{a})\}$.
\item The law of $\mathbf{N}$ is the finite mixture $\sum_{\mathbf{a} \in \{0,1\}^8} p(\mathbf{a})\,
\mathrm{NM}\{\varrho, \bm{\mu}(\mathbf{a})\}$. Every weight $p(\mathbf{a})$ is positive and every $\bm{\mu}(\mathbf{a})$
is non-zero.
\end{enumerate}
\end{lemma}

\begin{proof}
(i) Fix $(\mathbf{a}, \omega)$ and a row--bin pair $(r, b)$, and let $\bar\mu = \omega \Lambda_{rb}(\Sb)$. By
\ref{m:counts}--\ref{m:outcomes}, given $N_{rb} = n$, the pairs $(\upsilon_m, Y_m)$ of the $n$ shots are independent and
identically distributed with law $M_{rb}(\mathrm{d}\upsilon)\, \theta_{rb}(\upsilon; \Fb)^{y} \{1 - \theta_{rb}(\upsilon;
\Fb)\}^{1-y}$. The $2 |\mathcal{H}|$ sets $H \times \{y\}$ partition $\Upsilon \times \{0, 1\}$, so given $N_{rb} = n$, the
counts $N_{\ell y}$ of the items $\ell = (r, b, H)$ are multinomial with $n$ trials and cell probabilities $\omega
\mu_{\ell y}(\mathbf{a}) / \bar\mu$, which sum to one. For counts $n_{\ell y}$ summing to $n$,
\begin{align*}
\Pr\bigl( N_{\ell y} = n_{\ell y} \text{ for all } \ell, y \bigr)
&= e^{-\bar\mu} \frac{\bar\mu^{n}}{n!} \cdot \frac{n!}{\prod_{\ell, y} n_{\ell y}!} \prod_{\ell, y} \Bigl\{
\frac{\omega \mu_{\ell y}(\mathbf{a})}{\bar\mu} \Bigr\}^{n_{\ell y}} \\
&= \prod_{\ell, y} e^{-\omega \mu_{\ell y}(\mathbf{a})} \frac{\{\omega \mu_{\ell y}(\mathbf{a})\}^{n_{\ell y}}}{n_{\ell
y}!},
\end{align*}
with $\ell$ running over the items of $(r, b)$, so these $2 |\mathcal{H}|$ counts are independent Poisson variables with
means $\omega \mu_{\ell y}(\mathbf{a})$. Counts of different row--bin pairs are independent because the $N_{rb}$ are
independent and the marks and outcomes of different shots are conditionally independent. In the language of point
processes, these are the restriction and marking theorems \citep[Theorems 5.2 and 5.6]{last2017lectures}.

(ii) By (i), given $\mathbf{a}$ and $\omega$, the entries of $\mathbf{N}$ are independent Poisson variables with means
$\omega \bm{\mu}(\mathbf{a})$, and by \ref{m:latent} the frailty is independent of $\mathbf{a}$ and has the
$\GammaDist(\varrho, \varrho)$ law. This is the definition of $\mathrm{NM}\{\varrho, \bm{\mu}(\mathbf{a})\}$.

(iii) The mixture is the law of total probability over $\mathbf{a}$. Under \ref{a:exposure}, every $\pi_{\wb}$ is
positive, and $\varpi_k(\wb) \in (0, 1)$ because the deep-layer parameters are finite, so every $p(\mathbf{a})$ is
positive. The entries of $\bm{\mu}(\mathbf{a})$ sum to $\sum_{r, b} \Lambda_{rb}(\Sb)$, which is positive because
every $T_r$ is.
\end{proof}

Lemma~\ref{lem:representation} coarsens each shot's mark to the set of $\mathcal{H}$ that contains it; the likelihood
keeps the exact marks, but the identification argument uses only the coarsened counts.

\subsection{Finite mixtures of negative multinomial laws}\label{sec:s-mixture}

\begin{lemma}[Mixtures of negative multinomial laws]\label{lem:mixture}
Let $\varrho, \varrho' > 0$. Let $\cV$ and $\cV'$ be finite sets of vectors in $[0, \infty)^{\mathcal{J}}$, each
containing a non-zero vector, and let $p$ and $p'$ be positive weights on $\cV$ and $\cV'$ that sum to one. If
\begin{equation}\label{eq:mixture-identity}
\sum_{\bm{\mu} \in \cV} p(\bm{\mu})\, \mathrm{NM}(\varrho, \bm{\mu}) = \sum_{\bm{\mu} \in \cV'} p'(\bm{\mu})\,
\mathrm{NM}(\varrho', \bm{\mu})
\end{equation}
as laws on $\{0, 1, 2, \dots\}^{\mathcal{J}}$, then $\varrho = \varrho'$, $\cV = \cV'$, and $p = p'$.
\end{lemma}

\begin{proof}
\emph{A direction that separates the components.} For distinct $\bm{\mu}, \bm{\mu}' \in [0, \infty)^{\mathcal{J}}$, the
set $\{\mathbf{v} : \langle \bm{\mu} - \bm{\mu}', \mathbf{v} \rangle = 0\}$ is a hyperplane and has Lebesgue measure
zero. Finitely many such sets cannot cover the open orthant $(0, \infty)^{\mathcal{J}}$, so there is a $\mathbf{v} \in
(0, \infty)^{\mathcal{J}}$ with $\langle \bm{\mu}, \mathbf{v} \rangle \ne \langle \bm{\mu}', \mathbf{v} \rangle$ for every
pair of distinct vectors $\bm{\mu}, \bm{\mu}'$ in $\cV \cup \cV'$. Fix such a $\mathbf{v}$ and put $\Xi(\bm{\mu}) =
\langle \bm{\mu}, \mathbf{v} \rangle$. These values are non-negative and distinct on $\cV \cup \cV'$, and since
$\mathbf{v}$ has positive entries, $\Xi(\bm{\mu}) = 0$ only for $\bm{\mu} = \mathbf{0}$.

\emph{Generating functions along the direction.} For real $x \le x_0$, where $1/x_0$ is the largest entry of
$\mathbf{v}$, the vector $\mathbf{1} - x\mathbf{v}$ has non-negative entries; for a count vector $\mathbf{N}$, write
$(\mathbf{1} - x\mathbf{v})^{\mathbf{N}}$ for the product of its entries raised to the powers given by the entries of
$\mathbf{N}$. Let $\mathbf{N} \sim \mathrm{NM}(\varrho, \bm{\mu})$. Given the frailty $\omega$ of the definition, the
entries of $\mathbf{N}$ are independent Poisson variables with means $\omega \bm{\mu}$, so $\mathbb{E}\{(\mathbf{1} -
x\mathbf{v})^{\mathbf{N}} \mid \omega\} = \exp\{-x \omega\, \Xi(\bm{\mu})\}$, and averaging over the $\GammaDist(\varrho,
\varrho)$ law of $\omega$ gives
\[
\mathbb{E} (\mathbf{1} - x\mathbf{v})^{\mathbf{N}} = \Psi_{\varrho, \Xi(\bm{\mu})}(x), \qquad
\Psi_{\varrho, \Xi}(x) = \begin{cases} (1 + x\Xi/\varrho)^{-\varrho} & \text{if } 1 + x\Xi/\varrho > 0, \\ +\infty &
\text{otherwise.} \end{cases}
\]
Both computations hold in $[0, \infty]$ because $(\mathbf{1} - x\mathbf{v})^{\mathbf{N}}$ is non-negative. Integrating
this function against the two sides of \eqref{eq:mixture-identity} gives the identity in $[0, \infty]$
\begin{equation}\label{eq:line-identity}
\sum_{\bm{\mu} \in \cV} p(\bm{\mu})\, \Psi_{\varrho, \Xi(\bm{\mu})}(x) = \sum_{\bm{\mu} \in \cV'} p'(\bm{\mu})\,
\Psi_{\varrho', \Xi(\bm{\mu})}(x), \qquad x \le x_0.
\end{equation}

\emph{The largest component.} Let $\bar\Xi$ and $\bar\Xi'$ be the largest values of $\Xi$ on $\cV$ and $\cV'$, attained
at $\bm{\mu}_\ast \in \cV$ and $\bm{\mu}'_\ast \in \cV'$; both are positive because each side has a non-zero mean vector.
The left side of \eqref{eq:line-identity} is finite exactly for $x > -\varrho/\bar\Xi$, and the right side exactly for
$x > -\varrho'/\bar\Xi'$. Hence $\varrho/\bar\Xi = \varrho'/\bar\Xi' =: x^\ast$. Every other component on the left has $1
- x^\ast \Xi(\bm{\mu})/\varrho = 1 - \Xi(\bm{\mu})/\bar\Xi > 0$, so its term stays bounded as $x \downarrow -x^\ast$, and
likewise on the right. As $x \downarrow -x^\ast$,
\[
p(\bm{\mu}_\ast) \Bigl\{ \frac{(x + x^\ast) \bar\Xi}{\varrho} \Bigr\}^{-\varrho} + O(1)
= p'(\bm{\mu}'_\ast) \Bigl\{ \frac{(x + x^\ast) \bar\Xi'}{\varrho'} \Bigr\}^{-\varrho'} + O(1).
\]
Both leading terms tend to infinity, so their ratio tends to one. The ratio is a positive constant times $(x +
x^\ast)^{\varrho' - \varrho}$, which forces $\varrho = \varrho'$. Then $\bar\Xi = \bar\Xi'$, so $\bm{\mu}_\ast =
\bm{\mu}'_\ast$ by the choice of $\mathbf{v}$, and $p(\bm{\mu}_\ast) = p'(\bm{\mu}'_\ast)$.

\emph{The remaining components.} Remove the matched terms from both sides of \eqref{eq:line-identity}, and let
$\bar\Xi$ and $\bar\Xi'$ now denote the largest values of $\Xi$ on the remaining vectors of $\cV$ and $\cV'$, or zero if
none remain. Both are smaller than the value just matched, so the two remaining sums are finite and equal on $(-x^\ast,
x_0]$. Each $\Psi_{\varrho, \Xi}$ is real-analytic on $(-\varrho/\Xi, \infty)$, and on the whole line if $\Xi = 0$, so
both remaining sums are real-analytic on $(-\varrho/\max(\bar\Xi, \bar\Xi'), \infty)$, which contains $(-x^\ast, x_0]$.
By the identity theorem, they agree on that interval. If $\bar\Xi > \bar\Xi'$, then the left sum tends to infinity as $x
\downarrow -\varrho/\bar\Xi$ while the right sum stays bounded there, a contradiction, and likewise if $\bar\Xi' >
\bar\Xi$. Hence $\bar\Xi = \bar\Xi'$, and if this common value is positive, the argument of the previous step, now with
$\varrho = \varrho'$, matches the corresponding pair of components and their weights. Repeating the step removes every
component with a positive $\Xi$ from both sides. Both sides of \eqref{eq:line-identity} are then constant, each equal to
the weight of its zero mean vector, or to zero if it has none. The constants agree, so either both sides have a zero mean
vector, with equal weights, or neither has. Hence $\cV = \cV'$ and $p = p'$.
\end{proof}

For $\Xi > 0$, $\Psi_{\varrho, \Xi}$ is the Laplace transform of $\Xi \omega$, which has a gamma law, so the proof above
is the form of finite gamma mixture identifiability \citep{teicher1963identifiability} needed for the counts. Applied to
Lemma~\ref{lem:representation}(iii), after merging the profiles that share a mean vector, Lemma~\ref{lem:mixture} shows
that the law of a player's goal and miss counts determines the frailty shape $\varrho$, the distinct vectors among the
$\bm{\mu}(\mathbf{a})$, and for each of them the total probability of the profiles that share it.

\subsection{Distinct profiles and their labels}\label{sec:s-labels}

Write $\mathbf{a} = (S_1, \dots, S_5, F_1, F_2, F_3)$ in the order of Section~\SecModelAttributes: $S_z$ and $F_z$
are the shooting and finishing attributes of zone $z \in \{1, 2, 3\}$ (central, wide, outside), $S_4$ is aerial
threat, and $S_5$ two-footed shooting. An item $\ell = (r, b, H)$ is a strong-foot, weak-foot, or header item of zone
$z$ when its bin has that mode and its cell lies in zone $z$. For an item with $M_{rb}(H) > 0$, write
\[
\Lambda_\ell(\mathbf{a}) = \mu_{\ell 1}(\mathbf{a}) + \mu_{\ell 0}(\mathbf{a}) = \Lambda_{rb}(\Sb)\, M_{rb}(H),
\qquad \bar\theta_\ell(\mathbf{a}) = \mu_{\ell 1}(\mathbf{a}) / \Lambda_\ell(\mathbf{a})
\]
for the item's expected number of shots and the share of them that are goals. Both are functions of the mean
vector $\bm{\mu}(\mathbf{a})$, and every row--bin pair has an item with $M_{rb}(H) > 0$, because the sets of $\mathcal{H}$
partition $\Upsilon$.

\begin{lemma}[Distinct profiles and their labels]\label{lem:labels}
Assume \ref{m:counts}--\ref{m:latent}, \ref{a:positivity}, \ref{a:support}, \ref{a:exposure}, and \ref{a:marks},
and let $\mathbf{0}$ denote the profile without any attribute.
\begin{enumerate}[label=(\roman*)]
\item For a strong-foot item of zone $z$, $\Lambda_\ell(\mathbf{a}) = \Lambda_\ell(\mathbf{0})\, e^{\tau_z S_z}$. For a header item
of the central zone, $\Lambda_\ell(\mathbf{a}) = \Lambda_\ell(\mathbf{0})\, e^{\tau_1 S_1 + \tau_4 S_4}$, and for a weak-foot item
of zone $z$, $\Lambda_\ell(\mathbf{a}) = \Lambda_\ell(\mathbf{0})\, e^{\tau_z S_z + \tau_5 S_5}$.
\item For a strong-foot or weak-foot item of zone $z$, $\bar\theta_\ell(\mathbf{a})$ depends on $\mathbf{a}$ only through
$F_z$, and it is strictly larger when $F_z = 1$.
\item The map $\mathbf{a} \mapsto \bm{\mu}(\mathbf{a})$ is injective, and the profile of each element of the set
$\cV = \{\bm{\mu}(\mathbf{a}) : \mathbf{a} \in \{0,1\}^8\}$ is determined by the element and the set alone.
\end{enumerate}
Consequently, the law of a player's goal and miss counts determines $\varrho$, the weight $p(\mathbf{a})$ and mean vector
$\bm{\mu}(\mathbf{a})$ of every profile, and the style lifts $\tau_1, \dots, \tau_5$.
\end{lemma}

\begin{proof}
(i) By \EqIntensity, $\log \Lambda_{rb}(\Sb) - \log \Lambda_{rb}(\mathbf{0}) = \sum_{k} \tau_k\, q^S_k(z, u)\, S_k$ for
a bin $b = (c, u)$ with $c$ in zone $z$. A strong-foot shot from zone $z$ activates only $S_z$, a header from the
central zone activates $S_1$ and $S_4$, and a weak-foot shot from zone $z$ activates $S_z$ and $S_5$
(Table~\TabActivation). Multiplying by $M_{rb}(H)$ gives the three formulas.

(ii) For a footed shot from zone $z$, \EqConversion{} gives $\theta_{rb}(\upsilon; \Fb) = \sigma\{\chi_{rb}(\upsilon) + \beta_z
F_z\}$, where $\chi_{rb}(\upsilon)$ collects the terms that do not involve the attributes. The logistic function is
strictly increasing and $\beta_z > 0$ by \ref{a:positivity}, so $\theta_{rb}(\upsilon; \Fb)$ depends on $\Fb$ only through
$F_z$ and is strictly larger when $F_z = 1$, for every $\upsilon$. The same holds for $\bar\theta_\ell(\mathbf{a}) =
\int_{H} \theta_{rb}(\upsilon; \Fb)\, M_{rb}(\mathrm{d}\upsilon) / M_{rb}(H)$.

(iii) By \ref{a:support}, choose a strong-foot item $\ell_z$ of each zone $z$, a header item $\ell_4$ of the central
zone, and a weak-foot item $\ell_5$ of some zone $z_5$, each with $M_{rb}(H) > 0$. For $\bm{\mu} \in \cV$ define the
labels
\begin{itemize}
\item $S_z(\bm{\mu}) = 1$, for $z = 1, 2, 3$, if $\Lambda_{\ell_z}(\bm{\mu})$ is the larger of the two values that
$\Lambda_{\ell_z}$ takes on $\cV$;
\item $S_4(\bm{\mu}) = 1$ if $\Lambda_{\ell_4}(\bm{\mu})$ is the larger of the two values that $\Lambda_{\ell_4}$ takes on the
elements of $\cV$ with the same label $S_1$ as $\bm{\mu}$, and $S_5(\bm{\mu})$ likewise with $\ell_5$ and $S_{z_5}$;
\item $F_z(\bm{\mu}) = 1$ if $\bar\theta_{\ell_z}(\bm{\mu})$ is the larger of the two values that $\bar\theta_{\ell_z}$ takes on $\cV$;
\end{itemize}
and each label is $0$ otherwise. By (i), $\Lambda_{\ell_z}$ takes the value $\Lambda_{\ell_z}(\mathbf{0})$ on the profiles with
$S_z = 0$ and the larger value $\Lambda_{\ell_z}(\mathbf{0})\, e^{\tau_z}$ on those with $S_z = 1$, since $\tau_z > 0$, so
$S_z(\bm{\mu}(\mathbf{a})) = S_z$. On the profiles that share a value of $S_1$, $\Lambda_{\ell_4}$ takes the values
$\Lambda_{\ell_4}(\mathbf{0}) e^{\tau_1 S_1}$ and $\Lambda_{\ell_4}(\mathbf{0}) e^{\tau_1 S_1 + \tau_4}$, and the larger belongs to $S_4 = 1$; the same
argument applies to $S_5$, and by (ii) to $F_z$. Every attribute of $\mathbf{a}$ is therefore a function of
$\bm{\mu}(\mathbf{a})$ and $\cV$, so distinct profiles have distinct mean vectors and each element of $\cV$ carries
its own profile.

For the consequence, Lemma~\ref{lem:mixture} applied to Lemma~\ref{lem:representation}(iii) determines $\varrho$, the
set $\cV$, and the weight of each element; by (iii) no two profiles share an element, so the weight of
$\bm{\mu}(\mathbf{a})$ is $p(\mathbf{a})$. Finally, $\tau_z$ is the logarithm of the ratio of the two values of $\Lambda_{\ell_z}$, and
$\tau_4$ and $\tau_5$ are found in the same way within the groups of profiles with equal $S_1$ and equal $S_{z_5}$.
\end{proof}

Aerial threat and two-footed shooting are never active on their own: every shot that measures them also measures a
zone's shooting attribute. Part~(iii) handles them by comparing profiles that agree on that zone attribute, so the
activation matrix of the counts need not contain the identity matrix. The positive lifts in \ref{a:positivity}
fix the direction of every label, so no attribute can have its zero and one exchanged.

\subsection{Counts and conversion}\label{sec:s-design}

The parameters of the counts and of conversion are shared by all players, so this step combines the laws of
players with different positions, feet, and rows. By Lemma~\ref{lem:labels}, each of these laws determines the
mean vector of every profile, and in particular the expected shots $\Lambda_\ell(\mathbf{a})$ and goal shares
$\bar\theta_\ell(\mathbf{a})$ of every item.

For a shot with mark $\upsilon = (s, \xb)$ in a bin of mode $u$ and zone $z$, and in a row with opponent $o$ and
goalkeeper $h$, write the conversion log-odds \EqConversion{} with every finishing attribute off as
\[
\chi_{rb}(\upsilon) = B(s) + \varepsilon_{u,z} + \xb^\top \bgamma - \delta_o - \kappa_h, \qquad B(s) = \alpha_0 + \db(s)^\top
\bvartheta_0 + Z_0(s),
\]
where $\varepsilon_{u,z} = 0$ for strong-foot shots. Split the covariates as $\xb = (\xb_{\mathrm{W}}, \xb_{\mathrm{G}})$, and
$\bgamma = (\bgamma_{\mathrm{W}}, \bgamma_{\mathrm{G}})$ alike, where $\xb_{\mathrm{G}}$ holds late game and score
difference and $\xb_{\mathrm{W}}$ the other covariates. A row fixes its game state, so $\xb_{\mathrm{G}}$ takes one
value $\xb_{\mathrm{G},r}$ on all the shots of row $r$. The opponent--goalkeeper graph joins every opponent to the
goalkeepers who face shots for it.

\begin{lemma}[Counts and conversion]\label{lem:design}
Assume \ref{m:counts}--\ref{m:latent} and \ref{a:positivity}--\ref{a:marks}. Suppose the law of the goal and miss
counts is known for players of every position and foot, every position includes players whose preferred foot is known,
every two teams field players of a common position and foot, every game state is observed for a player who also plays
the reference state for the same team, and chains of rows that differ only in the opponent and goalkeeper connect any
two opponent--goalkeeper pairs that face shots.
\begin{enumerate}[label=(\roman*)]
\item The intensity $\Lambda_{rb}(\mathbf{0})$ of every row and bin is determined, and with it the team effects
$\psi_t$, the state effects $\xi_{g,z}$, the mode baselines $a_u(c)$, the position offsets $\rho_{P,z}$, and the side
effects $\nu_P$.
\item For every row and bin, $\chi_{rb}(\upsilon)$ is determined for $M_{rb}$-almost every mark $\upsilon$. So are the
finishing lifts $\beta_z$, the covariate coefficients $\bgamma$, and the mode offsets $\varepsilon_{u,z}$.
\item The location function $B$, on the support of the shot locations, and the pair sums $\delta_o + \kappa_h$ of
the pairs that face shots are determined up to one common constant. When the opponent--goalkeeper graph is
connected, the sum-to-zero constraints of \ref{a:covariates} fix that constant, and $\delta$ and $\kappa$ are
determined separately.
\end{enumerate}
\end{lemma}

\begin{proof}
(i) For the profile $\mathbf{0}$, summing the expected shots of the items of a row--bin pair gives $\sum_{H \in \mathcal{H}}
\Lambda_{(r,b,H)}(\mathbf{0}) = \Lambda_{rb}(\mathbf{0}) \sum_{H} M_{rb}(H) = \Lambda_{rb}(\mathbf{0})$. By \EqIntensity,
\[
\log \Lambda_{rb}(\mathbf{0}) - \log T_r = \psi_t + \xi_{g, z(c)} + a_u(c) + \rho_{P, z(c)} + \nu_P f \varsigma(c)
\]
for a player of position $P$ and foot $f$ in a row of team $t$ and state $g$, and a bin $b = (c, u)$.
\begin{itemize}
\item \emph{Side effects.} The count fields are symmetric, so the mirror cell $\bar c$ of $c$ lies in the same zone
and has $a_u(\bar c) = a_u(c)$. The difference between $c$ and $\bar c$ is therefore $2 \nu_P f \varsigma(c)$, which
determines $\nu_P$ from any player of position $P$ whose preferred foot is known.
\item \emph{State effects.} For a player who plays state $g$ and the reference state $g_0$ for the same team, the
difference between the two gives $\xi_{g,z} - \xi_{g_0,z} = \xi_{g,z}$, because the reference state has
$\xi_{g_0,z} = 0$.
\item \emph{Team effects.} Players of a position and foot that two teams have in common give $\psi_t - \psi_{t'}$ for
every pair of teams, and the team effects sum to zero.
\item \emph{Position offsets and mode baselines.} What remains is $a_u(c) + \rho_{P,z(c)}$, with $\rho = 0$ for the
reference position.
\end{itemize}

(ii) Fix a row--bin pair and a sequence of finite partitions of $\Upsilon$ that refine one another and together generate
its Borel sets. The goal share of the set of the partition that contains $\upsilon$ is the conditional expectation of
$\theta_{rb}(\cdot\,; \Fb)$ given that set under $M_{rb}$. By the martingale convergence theorem, it converges to
$\theta_{rb}(\upsilon; \Fb)$ for $M_{rb}$-almost every $\upsilon$ as the partitions are refined. Lemma~\ref{lem:labels} applies
to every partition, so $\theta_{rb}(\upsilon; \Fb)$ is determined for every finishing profile.
\begin{itemize}
\item \emph{Finishing lifts.} For a footed bin of zone $z$, $\beta_z$ is the difference of the log-odds with $F_z =
1$ and with $F_z = 0$, and $\chi_{rb}(\upsilon)$ is the log-odds with $F_z = 0$; a header's goal probability gives
$\chi_{rb}(\upsilon)$ directly.
\item \emph{Covariate coefficients within rows.} In the row and bin of \ref{a:covariates}(a),
$\xb_{\mathrm{G}}$ is constant, so $\chi_{rb}(s, \xb) - \mathbb{E}\{\chi_{rb}(s, \xb) \mid s\} = \{\xb_{\mathrm{W}} -
\mathbb{E}(\xb_{\mathrm{W}} \mid s)\}^\top \bgamma_{\mathrm{W}}$. Multiplying by $\xb_{\mathrm{W}} -
\mathbb{E}(\xb_{\mathrm{W}} \mid s)$ and taking expectations gives $\bgamma_{\mathrm{W}}$, because the averaged
conditional covariance of $\xb_{\mathrm{W}}$ is positive definite.
\item \emph{A function of the location.} For every row $r$ and every bin $b$ of mode $u$ in zone $z$,
\[
\chi_{rb}(s, \xb) - \xb_{\mathrm{W}}^\top \bgamma_{\mathrm{W}} = B(s) + \varepsilon_{u,z} + \xb_{\mathrm{G},r}^\top
\bgamma_{\mathrm{G}} - \delta_o - \kappa_h
\]
depends on the mark only through the location $s$, and it is determined for $M_{rb}$-almost every mark.
\item \emph{Mode offsets.} On the common part of the location supports in \ref{a:covariates}(b), this function for a
bin of mode $u$ minus the same function for the strong-foot bin of the same cell and row is $\varepsilon_{u,z}$.
\item \emph{Covariate coefficients across game states.} Once $\varepsilon_{u,z}$ is subtracted, the function for a row $r$ minus
the function for a row $r'$ that differs from $r$ only in the game state is $(\xb_{\mathrm{G},r} -
\xb_{\mathrm{G},r'})^\top \bgamma_{\mathrm{G}}$ on the common part of their location supports in
\ref{a:covariates}(b). By \ref{a:covariates}(a), these differences span the space of $\xb_{\mathrm{G}}$, so they
determine $\bgamma_{\mathrm{G}}$.
\end{itemize}

(iii) After (ii), subtracting $\varepsilon_{u,z}$ and $\xb_{\mathrm{G},r}^\top \bgamma_{\mathrm{G}}$ from the function of the
location leaves $B(s) - (\delta_o + \kappa_h)$, which is therefore known on the support of every row. By
\ref{a:covariates}(b), two rows that differ only in their opponent and goalkeeper give the difference of their pair
sums, and chains of such rows connect any two pairs that face shots. The pair sums are therefore known up to a common
constant, and $B$ up to the same constant.
\begin{itemize}
\item \emph{Freedom within a component.} Within a connected component of the opponent--goalkeeper graph, the
sums are unchanged when every opponent effect in the component moves up by a constant and every goalkeeper effect in it
moves down by the same constant.
\item \emph{Connected graph.} With one component, the two sum-to-zero constraints leave no freedom in that constant or
in the common constant. \qedhere
\end{itemize}
\end{proof}

In the data, each goalkeeper faces shots for one team, so the opponent--goalkeeper graph splits by team. Up to the
common constant of part~(iii), the outcomes then determine each team's combined defensive and goalkeeping effect and
the differences between goalkeepers of the same team, whereas the split between a team's defense and its goalkeepers
comes from the priors. The location function $B$, in turn, is determined only where shots are taken. Neither
limitation affects any quantity reported in Section~\mref{sec:application}, because the players' attribute
probabilities, the finishing lifts, and the decompositions are all identified.

\subsection{The deep layer}\label{sec:s-deep}

By Lemma~\ref{lem:labels}, the law of a player's counts determines the attribute law $p$ of \ref{m:latent}. That
law is a latent class model:
\begin{itemize}
\item the four patterns $\wb$ of the meta-attributes are the classes;
\item the eight fine attributes are independent given the pattern;
\item attribute $k$ depends on the pattern only through its parent. Its probability is $\varpi^{(0)}_k =
\sigma(\eta_{k0})$ when the parent is absent and $\varpi^{(1)}_k = \sigma(\eta_{k0} + \eta_{k1})$ when it is present.
\end{itemize}

\begin{lemma}[Deep layer]\label{lem:deep}
Assume \ref{m:latent}, \ref{a:positivity}, \ref{a:deep}, and \ref{a:exposure}. Then $p$ determines the pattern
probabilities $\pi_{\wb}$ and the parameters $\eta_{k0}$ and $\eta_{k1}$ of every fine attribute, and no pattern can
be relabeled.
\end{lemma}

\begin{proof}
For a fine attribute $k$, let $\Phi_k$ be the $2 \times 2$ matrix with rows $(1 - \varpi^{(0)}_k, \varpi^{(0)}_k)$ and
$(1 - \varpi^{(1)}_k, \varpi^{(1)}_k)$: the law of $A_k$ when its parent is absent and when it is present. Its
determinant is $\varpi^{(1)}_k - \varpi^{(0)}_k$, which is positive because $\eta_{k1} > 0$ by \ref{a:positivity}.

\emph{Three groups of attributes.} By \ref{a:deep}, attributes $k_1, k_2, k_3$ have the first meta-attribute as
parent and attributes $k'_1, k'_2, k'_3$ the second. Group the attributes into $V_1 = (A_{k_1}, A_{k'_1})$, $V_2 =
(A_{k_2}, A_{k'_2})$, and $V_3$, which holds $A_{k_3}$, $A_{k'_3}$, and the remaining attributes. Given the pattern,
the three groups are independent.
\begin{itemize}
\item \emph{$V_1$ and $V_2$.} With the patterns ordered as $(w_1, w_2)$, the matrices of conditional probabilities
of $V_1$ and $V_2$ are the Kronecker products $\Phi_{k_1} \otimes \Phi_{k'_1}$ and $\Phi_{k_2} \otimes \Phi_{k'_2}$,
which are invertible.
\item \emph{$V_3$.} Summing the columns of its matrix over the values of the remaining attributes gives the
invertible matrix $\Phi_{k_3} \otimes \Phi_{k'_3}$. Summing columns cannot raise the rank of a matrix with four rows, so
$V_3$'s matrix also has rank four.
\end{itemize}

\emph{Kruskal's theorem.} Each matrix has Kruskal rank four, the number of patterns, and every pattern probability is
positive by \ref{a:exposure}. The Kruskal ranks sum to $12 \ge 2 \cdot 4 + 2$, so Kruskal's theorem
\citep{kruskal1977three}, in the form of \citet[Theorem 1 and Corollary 2]{allman2009identifiability}, applies. The
law of $(V_1, V_2, V_3)$, which $p$ determines, therefore determines the pattern probabilities and the three
conditional matrices, up to one permutation of the patterns.

\emph{Labels.} The positive loadings fix the permutation.
\begin{itemize}
\item Over the four patterns, a child of the first meta-attribute has probability $\varpi^{(1)}_k$ on the two
patterns with $w_1 = 1$ and the smaller value $\varpi^{(0)}_k$ on the other two. The patterns with the larger value
therefore have $w_1 = 1$.
\item A child of the second meta-attribute identifies $w_2$ in the same way.
\end{itemize}
With the patterns labeled, the conditional matrices give $\varpi^{(0)}_k$ and $\varpi^{(1)}_k$ for every attribute,
and hence $\eta_{k0} = \logit \varpi^{(0)}_k$ and $\eta_{k1} = \logit \varpi^{(1)}_k - \logit \varpi^{(0)}_k$.
\end{proof}

In the model of Section~\SecModel, box threat is the parent of three fine attributes and perimeter threat of five,
so \ref{a:deep} holds; the argument above is the special case of \citet{gu2024deepcdm} that the model needs.

\subsection{Identifiability of the SDCDM}\label{sec:s-theorem}

\begin{theorem}[Identifiability of the SDCDM]\label{thm:identifiability}
Assume \ref{m:counts}--\ref{m:latent}, \ref{a:positivity}--\ref{a:marks}, and the conditions of
Lemma~\ref{lem:design} on positions, feet, teams, game states, and rows. Given each player's position, foot, and rows, the law of the
players' shots, marks, and outcomes determines the following, with no attribute or pattern relabeled:
\begin{enumerate}[label=(\roman*)]
\item the frailty shape $\varrho$, the pattern probabilities $\pi_{\wb}$, and the deep-layer parameters $\eta_{k0}$ and
$\eta_{k1}$;
\item the style lifts $\tau_k$ and the attribute-free count intensities, with the team, state, position, and side
effects and the mode baselines;
\item the finishing lifts $\beta_z$, the covariate coefficients $\bgamma$, the mode offsets $\varepsilon_{u,z}$, and the
conversion log-odds of every shot;
\item the location function $B$ and the opponent and goalkeeper effects, to the extent stated in
Lemma~\ref{lem:design}(iii).
\end{enumerate}
\end{theorem}

\begin{proof}
Fix a finite partition of the marks.
\begin{itemize}
\item Lemma~\ref{lem:representation} writes each player's goal and miss counts as a mixture of negative multinomial
laws over the 256 attribute profiles.
\item Lemma~\ref{lem:mixture} determines the mixture's shape $\varrho$, its distinct mean vectors, and their weights.
\item Lemma~\ref{lem:labels} shows that the profiles have distinct mean vectors and labels each one. This determines
$p(\mathbf{a})$ for every profile, and the style lifts.
\item Lemma~\ref{lem:design}, which refines the partition, determines the count intensities and the conversion
model.
\item Lemma~\ref{lem:deep} determines $\pi_{\wb}$, $\eta_{k0}$, and $\eta_{k1}$ from $p$.
\end{itemize}
\end{proof}

\subsection{Ignoring informative shot selection}\label{sec:s-selection}

The conversion-only comparison model keeps the finishing block and treats each player's shots, with their rows,
bins, and marks, as fixed. For a player whose shots $m = 1, \dots, n$ fall in rows $r_m$ and bins $b_m$, with marks
$\upsilon_m$ and outcomes $Y_m$, it models the outcomes as
\begin{equation}\label{eq:conversion-only}
\tilde\cL(\mathbf{Y}) = \sum_{\Fb \in \{0,1\}^3} \tilde p(\Fb) \prod_{m=1}^{n} \tilde\theta_m(\Fb)^{Y_m}
\{1 - \tilde\theta_m(\Fb)\}^{1 - Y_m}, \qquad \tilde\theta_m(\Fb) = \tilde\theta_{r_m b_m}(\upsilon_m; \Fb),
\end{equation}
where $\tilde p$ is a law on the finishing profiles and $\tilde\theta_{rb}(\upsilon; \Fb)$ is a goal probability of the
form \EqConversion{} with parameters of its own. The weights $\tilde p(\Fb)$ are the same for every player,
whatever the player's shots.

Under the joint model, write $\mathbf{N} = (N_{rb})_{r \in \mathcal{R}, b \in \cB}$ for a player's shot counts. By
\ref{m:counts} the counts depend on the attributes only through the style profile, by \ref{m:outcomes} the
outcomes depend on them only through the finishing profile, and by \ref{a:marks} the mark distributions depend on
neither. Given the shots, the outcomes therefore have the law
\begin{equation}\label{eq:outcomes-given-shots}
\Pr(\mathbf{Y} \mid \text{shots}) = \sum_{\Fb \in \{0,1\}^3} p(\Fb \mid \mathbf{N}) \prod_{m=1}^{n}
\theta_m(\Fb)^{Y_m} \{1 - \theta_m(\Fb)\}^{1 - Y_m},
\end{equation}
where $\theta_m(\Fb) = \theta_{r_m b_m}(\upsilon_m; \Fb)$ and $p(\Fb \mid \mathbf{N})$ is the posterior law of the finishing
profile given the counts. The two laws differ in their weights: the conversion-only weights do not depend on how often,
or from where, a player shoots.

\begin{proposition}[Ignoring informative shot selection]\label{prop:selection}
Assume \ref{m:counts}--\ref{m:latent}, \ref{a:positivity}, \ref{a:support}, \ref{a:exposure}, and \ref{a:marks},
and let the finishing attribute $F_z$ of zone $z$ share its parent with a style attribute $S_k$.
\begin{enumerate}[label=(\roman*)]
\item The conversion-only likelihood, which conditions on the observed shots, is misspecified: for every row $r$ and
every footed bin $b$ of zone $z$, the posterior probability $\Pr(F_z = 1 \mid \mathbf{N} = \mathbf{n})$ is not
constant on the count vectors $\mathbf{n}$ with $n_{rb} \ge 1$. Consequently, no law of the form
\eqref{eq:conversion-only}, whatever its weights and goal probabilities, is the law \eqref{eq:outcomes-given-shots} of
the outcomes given the shots.
\item Its estimates can be inconsistent: in the two-class model of Lemma~\ref{lem:two-class}, the joint model for one
row and one strong-foot bin, the conversion-only estimator of the finishing prevalence, baseline, and lift, on a
compact parameter set with the truth in its interior, converges to values other than the truth, and so does its
posterior when that limit is unique and the model is locally asymptotically normal there.
\end{enumerate}
\end{proposition}

In the model of Section~\SecModel, each zone's finishing attribute shares its parent with the zone's shooting
attribute: box threat in the central zone, perimeter threat in the wide and outside zones. Part~(i) therefore
applies to every zone.

\begin{proof}[Proof of Proposition~\ref{prop:selection}(i)]
\emph{The counts inform the finishing attribute.} For a style profile $\Sb \in \{0,1\}^5$, let $p(\cdot \mid \Sb)$ be
the law of $\mathbf{N}$ given that the player's style profile is $\Sb$. Given the style profile and $\omega$, the counts
are independent Poisson variables with means $\omega \Lambda_{rb}(\Sb)$, so $p(\cdot \mid \Sb) = \mathrm{NM}\{\varrho,
\bm{\Lambda}(\Sb)\}$ with $\bm{\Lambda}(\Sb) = (\Lambda_{rb}(\Sb))_{r, b}$, as in Lemma~\ref{lem:representation}(ii). By
Lemma~\ref{lem:labels}(i), $\bm{\Lambda}(\Sb)$ determines $\Sb$: the strong-foot bins of the three zones give $S_1, S_2,
S_3$, and given these a central header bin gives $S_4$ and a weak-foot bin gives $S_5$. Distinct style profiles therefore
have distinct vectors $\bm{\Lambda}(\Sb)$.

Suppose that $\Pr(F_z = 1 \mid \mathbf{N} = \mathbf{n}) = C$ for every $\mathbf{n}$ with $n_{rb} \ge 1$. Given the
style profile, the counts do not depend on the finishing profile, so
\[
\Pr(F_z = 1, \mathbf{N} = \mathbf{n}) = \sum_{\Sb} \Pr(F_z = 1, \Sb)\, p(\mathbf{n} \mid \Sb),
\]
and the supposition becomes $\sum_{\Sb} U_{\Sb}\, p(\mathbf{n} \mid \Sb) = 0$ for $n_{rb} \ge 1$, with $U_{\Sb} =
\Pr(\Sb) \{\Pr(F_z = 1 \mid \Sb) - C\}$. The negative multinomial probabilities satisfy
\[
p(\mathbf{n} + \mathbf{1}_{rb} \mid \Sb) = p(\mathbf{n} \mid \Sb)\, \frac{\varrho + |\mathbf{n}|}{n_{rb} + 1}\,
\frac{\Lambda_{rb}(\Sb)}{\varrho + |\bm{\Lambda}(\Sb)|},
\]
where $\mathbf{1}_{rb}$ is the indicator vector of $(r, b)$ and $|\cdot|$ sums the entries. The supposition at $\mathbf{n}
+ \mathbf{1}_{rb}$ therefore gives $\sum_{\Sb} U_{\Sb} \Lambda_{rb}(\Sb) \{\varrho + |\bm{\Lambda}(\Sb)|\}^{-1}
p(\mathbf{n} \mid \Sb) = 0$ for every $\mathbf{n}$.

The laws $p(\cdot \mid \Sb)$ are linearly independent. If a linear combination of them vanishes and some coefficient is
not zero, moving the negative terms to the other side equates two non-negative measures, whose total masses are then
equal and positive. Divided by that mass, they are mixtures of negative multinomial laws with the common shape $\varrho$
and disjoint sets of distinct mean vectors, which Lemma~\ref{lem:mixture} rules out. Hence $U_{\Sb} \Lambda_{rb}(\Sb) =
0$, and so $U_{\Sb} = 0$ because $\Lambda_{rb}(\Sb) > 0$, for every $\Sb$. Every style profile has positive probability
by Lemma~\ref{lem:representation}(iii), so $\Pr(F_z = 1 \mid \Sb) = C$ for every $\Sb$: $F_z$ is independent of $\Sb$.

That contradicts the deep layer. Let $w_{\mathrm{pa}(k)}$ be the common parent of $F_z$ and $S_k$. Given the meta-attributes,
$F_z$ and $S_k$ are independent, with probabilities $\varpi_{5+z}(\wb)$ and $\varpi_k(\wb)$ (in the order of
Section~\ref{sec:s-labels}, $F_z$ is fine attribute $5 + z$) that depend on $\wb$ only through $w_{\mathrm{pa}(k)}$, so
\[
\mathrm{Cov}(F_z, S_k) = \mathrm{Cov}\{\varpi_{5+z}(\wb), \varpi_k(\wb)\} = \mathrm{Var}(w_{\mathrm{pa}(k)})\,
\bigl\{\varpi^{(1)}_{5+z} - \varpi^{(0)}_{5+z}\bigr\} \bigl\{\varpi^{(1)}_k - \varpi^{(0)}_k\bigr\} > 0,
\]
because $w_{\mathrm{pa}(k)}$ is not degenerate by \ref{a:exposure} and both differences are positive by \ref{a:positivity}.

\emph{Misspecification.} Choose $\mathbf{n}$ and $\mathbf{n}'$ with $n_{rb}, n'_{rb} \ge 1$ and different
posterior probabilities of $F_z = 1$; every count vector has positive probability. For a footed shot of zone $z$,
the goal probability depends on $\Fb$ only through $F_z$ (Lemma~\ref{lem:labels}(ii)); write
$\theta^{(0)}_{rb}(\upsilon) < \theta^{(1)}_{rb}(\upsilon)$ for its two values. Under \eqref{eq:outcomes-given-shots}, a shot
in row $r$ and bin $b$ with mark $\upsilon$ is a goal, given the shots, with probability
\[
\theta^{(0)}_{rb}(\upsilon) + \Pr(F_z = 1 \mid \mathbf{N}) \bigl\{\theta^{(1)}_{rb}(\upsilon) - \theta^{(0)}_{rb}(\upsilon)\bigr\},
\]
and under \eqref{eq:conversion-only} with probability $\sum_{\Fb} \tilde p(\Fb)\, \tilde\theta_{rb}(\upsilon; \Fb)$,
which does not depend on $\mathbf{N}$. Given $\mathbf{N} = \mathbf{n}$ or $\mathbf{N} = \mathbf{n}'$, the mark of
such a shot has the same law $M_{rb}$ by \ref{m:counts}. If the two laws of the outcomes agreed for almost every
shot record, the two probabilities would agree for $M_{rb}$-almost every $\upsilon$ under both count vectors, which
forces the two posterior probabilities to be equal.
\end{proof}

The second part rests on the joint model for a player observed in one row and one strong-foot bin of zone $z$ whose
shots share one mark. That bin measures only the zone's shooting attribute $S = S_z$ and finishing attribute $F = F_z$
(Lemma~\ref{lem:labels}(i)--(ii)); the other attributes integrate out, and $S$ and $F$ share a parent $w$. In this
\emph{two-class model}:
\begin{itemize}
\item $w \sim \mathrm{Bernoulli}(\pi)$ with $0 < \pi < 1$; given $w$, $S$ and $F$ are independent with $\Pr(S = 1
\mid w) = \sigma(\eta_{S0} + \eta_{S1} w)$ and $\Pr(F = 1 \mid w) = \sigma(\eta_{F0} + \eta_{F1} w)$, where
$\eta_{S1}, \eta_{F1} > 0$;
\item given $(w, S, F)$ and a frailty $\omega \sim \GammaDist(\varrho, \varrho)$, the number of shots $N$ is Poisson with
mean $\omega \Lambda_S$, where $\Lambda_0 > 0$, $\Lambda_1 = \Lambda_0 e^{\tau}$, and $\tau > 0$;
\item given $N$ and $F$, the number of goals is $G \sim \mathrm{Binomial}(N, \theta_F)$, with $\theta_F = \sigma(\alpha_0 +
\beta F)$ and $\beta > 0$.
\end{itemize}
The conversion-only model of the goals given the shots is the two-component binomial mixture
\[
p_{\tilde\Theta}(n_1 \mid n) = \tilde\varpi\, \mathrm{Bin}\{n_1; n, \sigma(\tilde\alpha_0 + \tilde\beta)\} + (1 -
\tilde\varpi)\, \mathrm{Bin}\{n_1; n, \sigma(\tilde\alpha_0)\}, \qquad \tilde\Theta = (\tilde\varpi, \tilde\alpha_0,
\tilde\beta),
\]
with true value $\tilde\Theta^\star = (\varpi, \alpha_0, \beta)$, where $\varpi = \Pr(F = 1)$. Write $\mathcal{Q}(\tilde\Theta)
= \mathbb{E} \log p_{\tilde\Theta}(G \mid N)$ for its expected log-likelihood under the law of $(N, G)$.

\begin{lemma}[Two classes]\label{lem:two-class}
In the two-class model, $\partial \mathcal{Q} / \partial \tilde\varpi > 0$ at $\tilde\Theta^\star$.
\end{lemma}

\begin{proof}
Write $p_F(n_1 \mid n) = \mathrm{Bin}(n_1; n, \theta_F)$ for $F = 0, 1$, so that $p_{\tilde\Theta^\star} = \varpi p_1 + (1
- \varpi) p_0$, and $W(n) = \Pr(F = 1 \mid N = n)$. The goals depend on $(w, S, \omega)$ only through $F$ and $N$, so
\[
\Pr(G = n_1 \mid N = n) = W(n)\, p_1 + \{1 - W(n)\}\, p_0 = p_{\tilde\Theta^\star} + \{W(n) - \varpi\}(p_1 - p_0).
\]
The score $\partial_{\tilde\varpi} \log p_{\tilde\Theta} = (p_1 - p_0)/\{\tilde\varpi p_1 + (1 - \tilde\varpi) p_0\}$ is
bounded by $\max\{1/\tilde\varpi, 1/(1 - \tilde\varpi)\}$, uniformly for $\tilde\varpi$ near $\varpi$, so the derivative
passes under the expectation. Since $\sum_{n_1} (p_1 - p_0) = 0$,
\[
\frac{\partial \mathcal{Q}}{\partial \tilde\varpi}(\tilde\Theta^\star) = \sum_{n \ge 0} \Pr(N = n) \{W(n) - \varpi\}\,
\mathcal{I}(n), \qquad \mathcal{I}(n) = \sum_{n_1=0}^{n} \frac{\{p_1(n_1 \mid n) - p_0(n_1 \mid
n)\}^2}{p_{\tilde\Theta^\star}(n_1 \mid n)}.
\]
As $\mathbb{E}\, W(N) = \Pr(F = 1) = \varpi$, the right side is $\mathrm{Cov}\{W(N), \mathcal{I}(N)\} = \tfrac{1}{2}
\mathbb{E}[\{W(N) - W(N')\}\{\mathcal{I}(N) - \mathcal{I}(N')\}]$ for an independent copy $N'$ of $N$. Both functions
increase strictly.
\begin{itemize}
\item \emph{Frequent shooters are more often finishers.} Given $S$, $N$ is negative binomial with shape $\varrho$ and
mean $\Lambda_S$, so $\Pr(N = n \mid S = 1)/\Pr(N = n \mid S = 0)$ is a constant times the $n$th power of
$\{\Lambda_1/(\varrho + \Lambda_1)\}/\{\Lambda_0/(\varrho + \Lambda_0)\}$, which exceeds one because $\tau > 0$. Hence
$\Pr(S = 1 \mid N = n)$ increases strictly with $n$. As $F$ and $N$ are independent given $S$,
\begin{multline*}
W(n) = \Pr(F = 1 \mid S = 0) \\
+ \{\Pr(F = 1 \mid S = 1) - \Pr(F = 1 \mid S = 0)\} \Pr(S = 1 \mid N = n),
\end{multline*}
and the difference in braces, which equals $\mathrm{Cov}(F, S)/\mathrm{Var}(S)$, is positive as in part~(i).
\item \emph{Their goals say more about their finishing.} Let $F'$ be a class with $\Pr(F' = 1) = \varpi$; given $F'$, let
$Y'_1, Y'_2, \dots$ be independent outcomes with goal probability $\theta_{F'}$, and let $G_n = Y'_1 + \dots + Y'_n$ and
$\hat W_n = \Pr(F' = 1 \mid Y'_1, \dots, Y'_n) = \varpi p_1(G_n \mid n)/p_{\tilde\Theta^\star}(G_n \mid n)$. Then $(p_1 -
p_0)/p_{\tilde\Theta^\star} = (\hat W_n - \varpi)/\{\varpi(1 - \varpi)\}$ at $n_1 = G_n$, so $\mathcal{I}(n) =
\mathrm{Var}(\hat W_n)/\{\varpi(1 - \varpi)\}^2$. The posterior probabilities form a martingale, so $
\mathrm{Var}(\hat W_{n+1}) = \mathrm{Var}(\hat W_n) + \mathbb{E}(\hat W_{n+1} - \hat W_n)^2$, and the increment is not zero: given $Y'_1,
\dots, Y'_n$, $\hat W_{n+1}$ takes different values for $Y'_{n+1} = 0$ and $Y'_{n+1} = 1$, because $0 < \hat W_n < 1$ and
$\theta_0 \ne \theta_1$.
\end{itemize}
Every $n \ge 0$ has positive probability, so $N \ne N'$ with positive probability, and there the product $\{W(N) -
W(N')\}\{\mathcal{I}(N) - \mathcal{I}(N')\}$ is positive.
\end{proof}

\begin{proof}[Proof of Proposition~\ref{prop:selection}(ii)]
By Lemma~\ref{lem:two-class}, $\mathcal{Q}$ has a non-zero derivative at $\tilde\Theta^\star$, an interior point because $0
< \varpi < 1$, so $\tilde\Theta^\star$ does not maximize $\mathcal{Q}$. On a compact parameter set that contains
$\tilde\Theta^\star$ in its interior, the conversion-only maximum-likelihood estimator from independent players converges to
the set of maximizers of $\mathcal{Q}$ \citep{white1982maximum}. When the maximizer is unique and the model is locally
asymptotically normal there, the posterior concentrates around it \citep{kleijn2012bernstein}. In both cases the limit is
not $\tilde\Theta^\star$.
\end{proof}

\begin{figure}[tp]
\centering
\includegraphics[width=\linewidth]{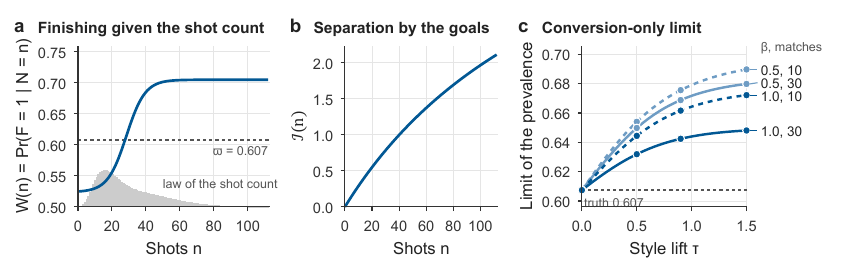}
\caption{The conversion-only estimator in the two-class model of Lemma~\ref{lem:two-class} (parameters in the text,
with a style lift of 0.9 and a finishing lift of 0.5 in panels (a) and (b)).
(a) The posterior probability $W(n)$ that a player with $n$ shots has the finishing attribute, against its
prevalence $\varpi = 0.607$, with the distribution of $n$ shaded. (b) $\mathcal{I}(n)$, measuring how well the goals from
$n$ shots
separate finishers from the rest. (c) The limit of the conversion-only estimator of the prevalence as the style lift
$\tau$ grows, for two finishing lifts and two exposures; without selection ($\tau = 0$), the limit equals the truth.}
\label{fig:s-selection}
\end{figure}

\emph{Direction and size.} With the conversion parameters at their true values, the expected log-likelihood increases
with $\tilde\varpi$ at $\tilde\varpi = \varpi$. Under the conversion-only likelihood, information about finishing comes
mainly from frequent shooters, whose goals are informative, and frequent shooters are more often finishers.
Figure~\ref{fig:s-selection} shows both functions and the limit in a two-class model whose parameters resemble the fitted
ones: 30 matches, 0.6 shots per match without the style attribute, a frailty shape of 7, a parent present for 40\% of
players, deep-layer intercepts of $-1.5$ for style and 0 for finishing with loadings of 3.5 and 1.2, and conversion of
0.12 without the finishing attribute. For style lifts of 0.5 to 1.5, finishing lifts of 0.5 and 1, and 10 or 30 matches,
the limit exceeds the true prevalence of 0.607 by 0.02 to 0.08, more so when selection is stronger and when each player's
goals are less informative (fewer matches, a smaller lift), while the baseline moves by at most 0.033 and the lift by at
most 0.014. The bias vanishes when $\tau = 0$ or a deep loading is zero, for then $W$ is constant, and when $\beta = 0$,
for then $\mathcal{I} \equiv 0$. The bias is a property of the limit and does not shrink as players are added.

\emph{The joint model.} The joint law of $(N, G)$ identifies $\varpi$, $\alpha_0$, and $\beta$ in the two-class model.
For $n \ge 3$, the law of $G$ given $N = n$ is a two-component binomial mixture, which determines its components
$\theta_0$ and $\theta_1$ and its weight $W(n)$ \citep{teicher1963identifiability}, and $\varpi = \mathbb{E}\, W(N)$.
Under \ref{a:marks}, modeling the shot generation process alongside conversion therefore removes the selection bias.
In missing-data terms, which shots are observed depends on the latent class, a mechanism that
\citet{sportisse2024model} call MNARz, under which the selection process must be modeled jointly with the outcomes.

\emph{Prevalence in a single season.} Identity~(\mref{eq:conv-identity}) also explains why the prevalence of a
finishing attribute is difficult to estimate from a single season, even under the SDCDM. For shots of given
difficulty, the goal rate depends on the prevalence and the finishing lift almost entirely through their product.
Consequently, a common attribute with a small lift and a rare attribute with a large lift yield nearly the same
expected number of goals. Distinguishing the two requires enough shots per player to detect the extra variation
between players that a mixture generates, and goals occur too rarely over one season to provide it. When a
conversion-only model is fitted to the 2015/16 men's leagues under an $\mathcal{N}(0, 1)$ prior, the prevalence log-odds keep
posterior standard deviations of 0.95 to 1.04, essentially the prior standard deviation
(Section~\ref{sec:s-comparison}). Under the SDCDM, each player's shot counts update the individual weight
$W_z(\mathbf{N})$ in (\mref{eq:conv-identity}), yet the population prevalence remains sensitive to the prior. For
example, widening the prior on the deep-layer intercepts from $\mathcal{N}(0, 1)$ to $\mathcal{N}(0, 2^2)$ lowers the estimated share of
regular players holding wide-angle finishing from 68\% to 56\% in 2015/16 and from 75\% to 61\% in 2021/22. For this
reason, the main analysis keeps the $\mathcal{N}(0, 1)$ prior (Section~\mref{sec:model-priors}) and evaluates finishing through
player-level contrasts rather than population prevalences (Section~\mref{sec:application}).

\section{Computation}\label{sec:s-computation}

Each player's marginal likelihood (\mref{eq:marginal}) sums over 256 attribute profiles. We evaluate the sum exactly by
factorizing it, reducing the gradient cost to roughly that of logistic regression. Besides the factorized likelihood
behind Section~\mref{sec:model-computation}, this section lists the model's quantities and priors, gives the sampler,
its starting values, and the convergence of every fit to real data, and shows how the attribute probabilities are
computed from the draws. It also shows where position enters the model, compares the cost with full enumeration, and
describes the software and the automated tests.

\subsection{Model quantities and priors}\label{sec:s-priors}

Table~\ref{tab:model} lists every quantity of the Spatial Deep Cognitive Diagnostic Model (SDCDM) together with its
prior distribution. We place half-normal priors on the positive loadings and lifts ($\eta_{k1}$, $\tau_k$, and
$\beta_z$) to fix what each attribute represents. Team, opponent, and goalkeeper effects are specified as centered
random effects, and the spatial fields share common priors for their amplitude and length-scale parameters. Because
most teams field one goalkeeper for most of a season, the split between a team's defensive effect $\delta_o$ and its
goalkeeper's effect $\kappa_h$ rests on these priors. None of the player-level quantities in the paper depends on that
split. The game-state terms $\xi_{g,z}$ are shared by all players, which treats the tactical response to the
scoreline as a team-level effect.

\begin{table}[tp]
\caption{Model quantities and their priors. $\mathcal{N}^+$ is the half-normal distribution and $\mathrm{LN}$ the
log-normal distribution, each written with the parameters of the normal distribution it transforms. Team, opponent, and
goalkeeper effects sum to zero.}
\label{tab:model}
\small
\begin{tabular}{@{}lp{5.4cm}p{4.6cm}@{}}
\toprule
Quantity & Meaning & Prior \\
\midrule
\multicolumn{3}{@{}l}{\emph{Deep layer}} \\
$\pi_{\wb}$ & Meta-attribute pattern probabilities & Logits $\mathcal{N}(0, 1.5^2)$ \\
$\eta_{k0}$ & Intercepts of the fine attributes & $\mathcal{N}(0, 1)$ \\
$\eta_{k1}$ & Loadings of the fine attributes on their parent & $\mathcal{N}^+(0, 2^2)$ \\
\addlinespace
\multicolumn{3}{@{}l}{\emph{Counts}} \\
$\alpha_u$ & Mode intercepts & $\mathcal{N}(\cdot, 2^2)$, centered at the mode's observed log rate \\
$\bvartheta_u$ & Geometry coefficients of mode $u$ & $\mathcal{N}(0, 1)$ \\
$Z_u$ & Symmetric fields, 30 by 16 basis functions & Amplitude $\mathcal{N}^+(0, 0.5^2)$; length-scale $\mathrm{LN}(\log 8\,\mathrm{m}, 0.5^2)$ \\
$\tau_k$ & Style lifts & $\mathcal{N}^+(0, 1)$ \\
$\psi_t$ & Team effects & Normal, SD $\mathcal{N}^+(0, 0.3^2)$ \\
$\xi_{g,z}$ & Game-state effects by zone & $\mathcal{N}(0, 0.5^2)$ \\
$\rho_{P,z}$ & Position offsets by zone & $\mathcal{N}(0, 1)$ \\
$\nu_P$ & Side-by-foot effects by position & $\mathcal{N}(0, 0.5^2)$ \\
$\varrho$ & Frailty shape & $\mathrm{LN}(\log 5, 1)$ \\
\addlinespace
\multicolumn{3}{@{}l}{\emph{Conversion}} \\
$\alpha_0$ & Intercept & $\mathcal{N}(-2.3, 1)$ \\
$\bvartheta_0$ & Geometry coefficients & $\mathcal{N}(0, 1)$ \\
$Z_0$ & Symmetric field, 32 by 18 basis functions & As for $Z_u$ \\
$\varepsilon_{u,z}$ & Weak-foot and header offsets by zone & $\mathcal{N}(0, 1)$ \\
$\bgamma$ & Covariate coefficients (standardized) & $\mathcal{N}(0, 0.5^2)$ \\
$\delta_o, \kappa_h$ & Opponent and goalkeeper effects & Normal, SDs $\mathcal{N}^+(0, 0.3^2)$ \\
$\beta_z$ & Finishing lifts & $\mathcal{N}^+(0, 0.5^2)$ \\
\addlinespace
\multicolumn{3}{@{}l}{\emph{Pooled providers}} \\
$\Delta_{z,u}$ & Offsets by zone and mode for each added provider, in counts and in conversion & $\mathcal{N}(0, 1)$ \\
\bottomrule
\end{tabular}
\end{table}

For the spatial fields, we selected the basis dimensions by leave-one-player-out cross-validation on the 2021/22
English Premier League data \citep{vehtari2017practical}. Between the two best-performing sizes, we adopted the smaller
configuration in Table~\ref{tab:model}. The larger configuration (34 by 18 basis functions for the count fields and 36
by 20 for conversion) improves expected log predictive density by only $2.0 \pm 2.7$, less than one standard error.
Section~\ref{sec:s-sensitivity} compares every basis size.

For the deep layer, placing an $\mathcal{N}(0, 1)$ prior on the intercepts keeps the share of players holding each attribute away
from zero and one. Near those boundaries, a rare finishing attribute with a large lift and a common attribute with a
small lift fit the observed goals equally well. A wider $\mathcal{N}(0, 2^2)$ prior raises leave-one-player-out predictive
density on single seasons, by $+2.1 \pm 1.0$ in 2015/16 and $+6.0 \pm 1.8$ in 2021/22. However, under that wider prior,
the sampler chains split between two explanations of wide-angle finishing in the pooled two-season fit. We therefore
keep $\mathcal{N}(0, 1)$ for the main analysis, and Section~\ref{sec:s-sensitivity} reports the wider prior as a sensitivity
analysis.

\subsection{The factorized likelihood}\label{sec:s-factorised}

The count and conversion blocks depend on separate subsets of fine attributes and connect only through the
meta-attributes. Using one identity per block, we accumulate shot-level quantities in one pass over the data and
combine profiles only at the player level.

For the count block, write $\Lambda_{itgcu}(\Sb) = \Lambda_{itgcu}(\mathbf{0}) \exp\{\sum_k \tau_k q^S_k(z(c), u)
S_k\}$, where $\Lambda_{itgcu}(\mathbf{0})$ is the intensity \EqIntensity{} for a player without style attributes.
Style lifts depend on a bin only through its zone and mode. Let $K_{ik}$ count player $i$'s shots in bins activating
attribute $k$, and let $\Lambda^{(z,u)}_i(\mathbf{0}) = \sum_{t,g} \sum_{c: z(c) = z} \Lambda_{itgcu}(\mathbf{0})$ be
the attribute-free expected shot count in zone $z$ and mode $u$. Then
\begin{align*}
\sum_{t,g,c,u} N_{itgcu} \log \Lambda_{itgcu}(\Sb) &= \sum_{t,g,c,u} N_{itgcu} \log \Lambda_{itgcu}(\mathbf{0}) +
\sum_{k=1}^{5} \tau_k S_k K_{ik}, \\
\Lambda_i(\Sb) &= \sum_{(z,u)} \Lambda^{(z,u)}_i(\mathbf{0})\, \exp\Bigl\{ \sum_{k=1}^{5} \tau_k q^S_k(z, u) S_k
\Bigr\}.
\end{align*}
The negative multinomial likelihood (\mref{eq:count-likelihood}) for each of the 32 style profiles therefore needs only
the player's total $N_i$, the eight zone--mode totals $\Lambda^{(z,u)}_i(\mathbf{0})$, and the five counts $K_{ik}$.

For conversion, each footed shot activates only its zone's finishing attribute, so
$\cL^{\mathrm{conv}}_i(\Fb) = \cL^{\mathrm{conv}}_i(\mathbf{0}) \prod_{z=1}^{3} e^{F_z D_{iz}}$, where
\[
D_{iz} = \sum_{m \in \cM_i:\, z(m) = z,\, u(m) \ne 3} \Bigl[ Y_m \beta_z - \log\bigl\{1 + e^{\chi_m + \beta_z}\bigr\}
+ \log\bigl\{1 + e^{\chi_m}\bigr\} \Bigr]
\]
is the log-likelihood gain on player $i$'s footed shots from zone $z$ when that attribute is held, and $\chi_m$ is
the log-odds of shot $m$ without finishing attributes. With $\varpi_{5+z}(\wb) = \Pr(F_z = 1 \mid \wb)$, the weights
are $\Pr(\Fb \mid \wb) = \prod_z \varpi_{5+z}(\wb)^{F_z} \{1 - \varpi_{5+z}(\wb)\}^{1 - F_z}$, and summing over $\Fb$ yields the
closed form (\mref{eq:finishing-closed}) of the main text.

A player's likelihood then sums the product of a 32-term style sum and (\mref{eq:finishing-closed}) over the four
meta-attribute patterns, evaluated on the log scale. Each gradient therefore needs one pass over the shots plus
$32 \times 4$ terms per player. Those same terms yield each player's posterior probabilities for every pattern and fine
attribute at each draw. In double precision, the factorized log density matches full 256-profile enumeration to
$1.8 \times 10^{-16}$.

\subsection{Sampler and convergence}\label{sec:s-sampler}

We sample from the posterior using the No-U-Turn sampler \citep{hoffman2014nouturn} in NumPyro
\citep{phan2019composable}. By default, each fit runs four vectorized double-precision chains on one NVIDIA L40S GPU,
with 1{,}000 warm-up iterations, target acceptance rate 0.85, and maximum tree depth 8. The mass matrix is dense in two
blocks and diagonal elsewhere. Because finishing lifts trade off against prevalences, the first block groups the
conversion intercept, geometry coefficients, mode offsets, and finishing lifts with the deep-layer intercepts,
loadings, and pattern logits. The second block holds the count intercepts, geometry coefficients, position and side
effects, style lifts, and frailty shape. Provider offsets join their layer's block. On data simulated under the 2015/16
Premier League design, one dense matrix over all parameters cannot be estimated from warm-up, and the chains fail to
mix (maximum $\widehat{R}$ of 2.03). In contrast, the two blocks reach 862 bulk effective draws per hour. A higher
depth cap only adds time because every trajectory turns back at depth 8 (255 leapfrog steps). A repeated fit to
simulated data reaches the same posterior in 10.0 minutes on the GPU and 90.1 minutes on four CPU cores. The main
2021/22 fit draws $4 \times 4{,}000$ samples in 92 minutes.

Each chain starts every parameter at the median of 15 draws from its prior, generated with the chain's own random key,
so the four chains begin at nearby but distinct points. The 1{,}000 warm-up iterations adapt the step size by dual
averaging toward the target acceptance rate and estimate the two dense blocks and the diagonal of the mass matrix. The
sampler operates on an unconstrained scale, with the lifts, loadings, standard deviations, amplitudes, length-scales,
and frailty shape sampled on the log scale. The team, opponent, and goalkeeper effects are sampled as standard normal
variables, centered to sum to zero and scaled by their standard deviations. Likewise, the field weights
$\zeta_{u, j_1, j_2}$ are standard normal variables scaled as in (\mref{eq:hsgp}). This non-centered form avoids the
funnel-shaped posterior that a centered form produces when an effect is only weakly determined by the data.

Every fit to real data in the paper meets rank-normalized $\widehat{R} \le 1.01$, bulk and tail effective sample sizes
of at least 400 \citep{vehtari2021rank}, and no divergent transitions. The only exceptions are the two specifications
in which position enters the distribution of the meta-attributes, which are not identified
(Section~\ref{sec:s-position}).
Table~\ref{tab:s-convergence} gives the convergence diagnostics of the SDCDM's fits. The main 2021/22 fit has E-BFMI of
at least 0.89, and the fit to the pooled men's seasons draws $4 \times 8{,}000$ samples in 17.3 hours. In addition, the
fits that start the WSL forward hold-outs (Section~\ref{sec:s-forward}) reach $\widehat{R}$ of at most 1.010 and bulk
effective sample sizes of at least 1{,}303.

\begin{table}[tp]
\caption{Convergence of the SDCDM's fits to real data: the largest rank-normalized $\widehat{R}$ and the smallest bulk
effective sample size (ESS) over all parameters, from four chains. No fit has a divergent transition.}
\label{tab:s-convergence}
\small
\begin{tabular}{@{}lrr@{}}
\toprule
Data set & Max $\widehat{R}$ & Min bulk ESS \\
\midrule
Premier League 2021/22 & 1.002 & 5{,}782 \\
Men's leagues 2015/16 & 1.009 & 618 \\
Men's leagues 2017/18 & 1.003 & 1{,}412 \\
Men's leagues 2015/16 and 2017/18, pooled & 1.003 & 1{,}267 \\
Women's leagues 2023/24 & 1.002 & 1{,}927 \\
FA WSL, four seasons pooled & 1.002 & 2{,}591 \\
Bundesliga 2023/24 (Impect) & 1.008 & 1{,}017 \\
Leverkusen 2023/24 (StatsBomb) & 1.002 & 3{,}126 \\
\bottomrule
\end{tabular}
\end{table}

\begin{figure}[tp]
\centering
\includegraphics[width=\linewidth]{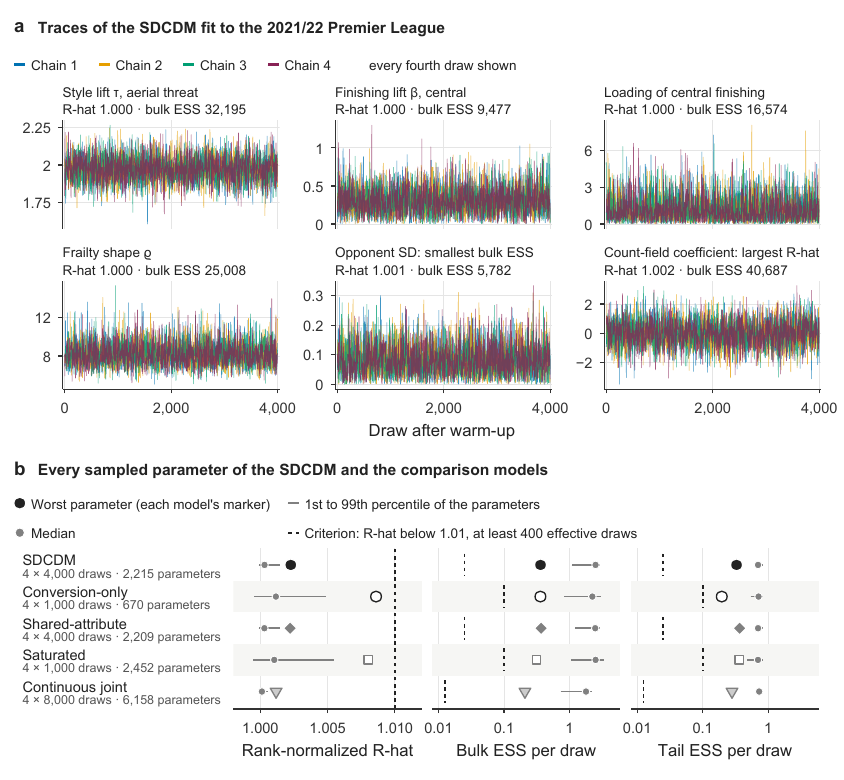}
\caption{Convergence of the 2021/22 fits. (a) Traces of six parameters of the SDCDM fit, plotting every fourth draw
from four chains (colors) of 4{,}000 draws after 1{,}000 warm-up iterations. These traces show the style lift of aerial
threat, the finishing lift of central finishing, the deep loading of central finishing, and the frailty shape. They
also include the two worst of the 2{,}215 sampled parameters, namely the standard deviation of the opponent effects
(smallest bulk ESS) and a coefficient of a count field (largest $\widehat{R}$). Each title gives the parameter's
$\widehat{R}$ and bulk ESS. (b) Convergence diagnostics over every sampled parameter of the SDCDM and its four
comparison models on the same data, reporting rank-normalized split $\widehat{R}$ alongside bulk and tail ESS per draw.
For each model, the plot gives the 1st to 99th percentile over the parameters (line), the median (dot), and the worst
parameter (each model's marker). Dashed lines mark the criteria of $\widehat{R}$ below 1.01 and 400 effective draws,
with the latter expressed as a share of each fit's draws. No fit has a divergent transition. Per draw, the SDCDM's
chains mix as well as those of the simpler discrete models, whereas the continuous joint model's slowest parameters mix
more slowly.}
\label{fig:s-convergence}
\end{figure}

To inspect mixing beyond these summary diagnostics, Figure~\ref{fig:s-convergence} shows the 2021/22 SDCDM chains and
compares convergence across the models on the same data. In panel (a), the four chains overlap from the first draw
after warm-up. This agreement holds for the style lift of aerial threat, the finishing lift of central finishing, the
deep loading of central finishing, and the frailty shape. It also appears for the two worst of the fit's 2{,}215
sampled parameters, namely the standard deviation of the opponent effects and a coefficient of a count field. The
opponent-effect standard deviation has the smallest bulk effective sample size (5{,}782 of 16{,}000 draws), whereas the
count-field coefficient has the largest $\widehat{R}$ (1.002).

In panel (b), over every sampled parameter, the SDCDM's slowest parameter reaches 0.36 effective draws per draw in bulk
and 0.33 in the tails. The other discrete models mix about as well per draw in bulk, with 0.36 for the conversion-only
model, 0.37 for the shared-attribute model, and 0.31 for the saturated model. However, the conversion-only model's finishing lifts have the smallest tail ESS of any fit,
0.20 per draw, even at a target acceptance rate of 0.99. The conversion-only and saturated fits use 1{,}000 draws per
chain and have the largest $\widehat{R}$, 1.009 and 1.008, still below 1.01. In contrast, the continuous joint model
samples 3{,}960 player effects (6{,}158 parameters in all) and mixes more slowly per draw. Its slowest parameters, the
scales of the finishing effects, reach 0.21 to 0.25 effective draws per draw. We run it with chains twice as long,
$4 \times 8{,}000$ draws, and every parameter meets the criteria ($\widehat{R}$ of at most 1.001). With its
attributes summed out exactly, the SDCDM mixes as well per draw as the simpler discrete models despite its richer
structure, whereas the continuous counterpart, which samples its player effects, mixes more slowly.

The comparison models meet the same criteria beyond the 2021/22 season, with a largest $\widehat{R}$ of 1.006 and a
smallest bulk effective sample size of 589 on the 2015/16 men's leagues. For the conversion-only model, we set the
target acceptance rate to 0.95 in 2015/16, and to 0.99 in 2021/22 and on the 2023/24 German Bundesliga. We run the
continuous joint model with longer chains of $4 \times 8{,}000$ draws in 2015/16 and 2021/22, and $4 \times 16{,}000$
draws on the women's leagues. The three-level extension of Section~\ref{sec:s-sensitivity} uses 2{,}000 warm-up
iterations and $4 \times 16{,}000$ draws on the pooled men's seasons, with $\widehat{R}$ of 1.0016. Across the
sensitivity paths and ablations, $\widehat{R}$ is at most 1.003. The five cross-validation folds of the shot-level
benchmark reach $\widehat{R}$ of at most 1.010, with bulk effective sample sizes of at least 1{,}141. All 25
count-model fits of Section~\ref{sec:s-benchmarks} also meet these criteria.

\subsection{Profile probabilities and Monte Carlo error}\label{sec:s-profiles}

Because the sampler sums out the latent profiles, we evaluate player-level attribute probabilities conditionally at each
draw $\Theta$. The conditional posterior of player $i$'s meta-attribute pattern $\wb$ and style profile $\Sb$ is
proportional to $\pi_{\wb} \Pr(\Sb \mid \wb)\, \cL^{\mathrm{count}}_i(\Sb)$ times the finishing sum
(\mref{eq:finishing-closed}) for $\wb$ across the $4 \times 32 = 128$ combinations. Given $\wb$, the finishing
attributes are conditionally independent, with $\Pr(F_{iz} = 1 \mid \wb, \Nb_i, \Yb_i, \Theta) = \varpi_{5+z}(\wb)\,
e^{D_{iz}} / \{1 - \varpi_{5+z}(\wb) + \varpi_{5+z}(\wb)\, e^{D_{iz}}\}$, and summing over the patterns gives
(\mref{eq:finishing-posterior}).

The attribute probabilities reported in the paper average these conditional probabilities over 200 evenly spaced draws.
Let $W^{(d)}$ denote the conditional probability at draw $d$, and let $W$ denote the posterior probability. By the
law of total variance, an attribute sampled at each draw has variance $W (1 - W) = \mathbb{E}\{W^{(d)}(1 - W^{(d)})\} +
\Var(W^{(d)})$. Averaging the $W^{(d)}$ has variance $\Var(W^{(d)})$ per draw, which is never larger.

For the 2021/22 Premier League fit, Table~\ref{tab:s-profiles} compares the two estimators over the 200 draws across
the 326 player-seasons with at least 900 minutes. Compared with one sampled profile per draw, averaging conditional
probabilities lowers the median standard error for the finishing attributes from 0.0345 to 0.0148. For the style
attributes, the median falls from 0.0196 to 0.0043. Successive retained draws are nearly uncorrelated, with median
lag-1 autocorrelations of the conditional probabilities between $-0.043$ and $-0.014$, so the standard errors that
treat them as independent are accurate.

\begin{table}[tp]
\caption{Monte Carlo standard errors of the posterior attribute probabilities of the 326 player-seasons with at least
900 minutes in the 2021/22 Premier League, over the 200 evenly spaced draws behind the reported probabilities. Medians
and maxima are taken over players and the attributes of each group; the ratio is the median, over the same pairs, of
the sampled profiles' standard error over that of the averaged conditional probabilities.}
\label{tab:s-profiles}
\small
\begin{tabular}{@{}lrrr@{}}
\toprule
 & Style & Finishing & Meta-attributes \\
\midrule
Player--attribute pairs & 1{,}630 & 978 & 652 \\
\addlinespace
\multicolumn{4}{@{}l}{\emph{Averaged conditional probabilities}} \\
\quad Median standard error & 0.0043 & 0.0148 & 0.0032 \\
\quad Largest standard error & 0.0213 & 0.0198 & 0.0169 \\
\addlinespace
\multicolumn{4}{@{}l}{\emph{One sampled profile per draw}} \\
\quad Median standard error & 0.0196 & 0.0345 & 0.0184 \\
\quad Largest standard error & 0.0354 & 0.0354 & 0.0354 \\
\addlinespace
Median ratio & 5.1 & 2.3 & 5.6 \\
\bottomrule
\end{tabular}
\end{table}

We compute expected counts and expected goals by averaging over the same conditional profile distribution at each draw,
with the frailty at its conditional mean $(\varrho + N_i)/\{\varrho + \Lambda_i(\Sb)\}$. For the posterior predictive
checks (Section~\ref{sec:s-checks}), we instead draw a style profile from its conditional distribution, a frailty from
$\GammaDist\{\varrho + N_i, \varrho + \Lambda_i(\Sb)\}$, and then Poisson counts in every bin.

\subsection{Where position enters the model}\label{sec:s-position}

Position can enter the model through the count offsets $\rho_{P,z}$ and the meta-attribute distribution
(Table~\ref{tab:s-position}). When pattern probabilities vary by position, a position's zone mix is explained equally
well by its count offsets or by placing most of its players in one pattern, so the chains split between the two. On the
2015/16 Premier League, two chains assigned perimeter threat to 93\% of wide players and the other two to 11\%, at the
same log-likelihood. With one offset per position across all zones, perimeter threat describes wide players and
forwards in one chain (loading 5.0 on wide-box shooting) and central midfielders in the other three (5.6 on long-range
shooting). Shared pattern probabilities, as in Section~\mref{sec:model-deep}, leave each position's typical shot
geography to the count offsets, and the attributes describe how a player departs from it.

\begin{table}[tp]
\caption{Where position enters the model, 2015/16 Premier League, four chains of 1{,}000 draws. The cross-chain gap
is the largest between-chain difference in a player's posterior meta-attribute probability. Within a chain, the
log-likelihood has a draw-to-draw standard deviation of about 13.}
\label{tab:s-position}
\small
\setlength{\tabcolsep}{4pt}
\resizebox{\textwidth}{!}{%
\begin{tabular}{@{}llrrrl@{}}
\toprule
Count offsets & Pattern probabilities & Max $\widehat{R}$ & Min bulk / tail ESS & Cross-chain gap & Mean log-likelihood by chain \\
\midrule
By position and zone & By position & 1.73 & 6 / 109 & 0.99 & $-108{,}343$, $-108{,}346$, $-108{,}346$, $-108{,}344$ \\
By position & By position & 1.53 & 7 / 27 & 0.99 & $-108{,}382$, $-108{,}400$, $-108{,}383$, $-108{,}383$ \\
By position and zone & Shared & 1.009 & 1{,}163 / 1{,}401 & 0.05 & $-108{,}410$ in all four \\
\bottomrule
\end{tabular}}
\end{table}

\subsection{Cost against full enumeration}\label{sec:s-scaling}

\begin{figure}[tp]
\centering
\includegraphics[width=\linewidth]{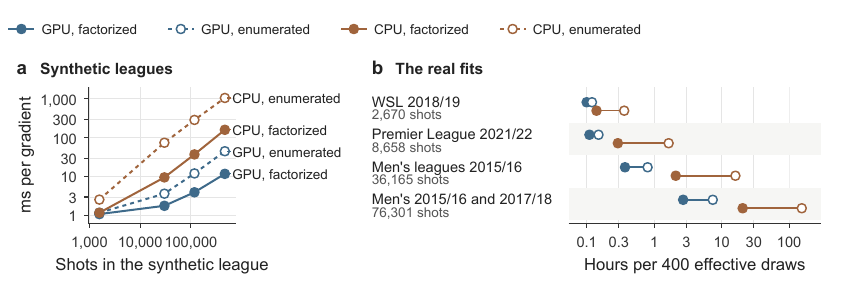}
\caption{Cost of the factorized likelihood against full 256-profile enumeration in double precision on one NVIDIA L40S
GPU and four CPU cores. (a) Median time for one gradient over 30 evaluations on synthetic leagues. (b) Hours per 400
effective draws for one chain on the real data, from each fit's leapfrog steps and effective sample size per draw.}
\label{fig:s-scaling}
\end{figure}

Simulation~4 times one gradient for the factorized likelihood against full 256-profile enumeration on synthetic leagues
of 88 to 22{,}528 players (Figure~\ref{fig:s-scaling}). Factorization divides gradient time by 1.1 to 3.8 on the GPU
and 2.2 to 7.8 on the CPU, where its time grows nearly linearly in shot count, with a log--log slope of 0.89 against
0.90 for the operation count. Enlarging the spatial basis from 40 to 2{,}304 functions raises factorized GPU time at
58{,}000 shots from 1.6 to 5.3~ms, whereas full enumeration barely changes because its 256-profile sum dominates. On
the real data, factorization and GPU gains compound, reducing runtime from 154 to 2.69 hours per 400 effective draws
for the pooled men's seasons.

\subsection{Software and tests}\label{sec:s-software}

The computations use Python 3.12 with JAX 0.12, NumPyro 0.22, NumPy 2.5, and SciPy 1.18, and Hydra 1.3 manages the
configurations. The figures are drawn in R 4.5 with ggplot2 4.0. Every run stores its configuration, including its
random seed, and every fit stores its posterior draws, from which every posterior summary in the paper is computed.

To guard against implementation errors, the code is checked by 258 automated tests. Likelihood tests verify that the
factorized log density and its gradient agree with direct enumeration of the 256 profiles under several model
structures, and that pooled seasons share one profile and one frailty per player. Attribute-map and spatial-basis tests
check the activation table, headers activating no finishing attribute, the structural condition of the deep layer, the
zone rule on cell edges, the left--right symmetry of the basis, its approximation of the symmetrized Mat\'ern-3/2
kernel, and a spectral density that integrates to the field's variance. Sampler and diagnostic tests confirm that every
mass-matrix option runs, and that the $\widehat{R}$ diagnostics accept independent chains while rejecting a shifted
chain and a wider one. Posterior summary and prediction tests verify that interval bounds are the 2.5\% and 97.5\%
quantiles, that averaged conditional probabilities never carry the larger Monte Carlo error, and that replicated
seasons reproduce the posterior mean and spread. A final test runs an end-to-end fit to simulated data that writes
every output. Together, these tests verify that the code computes the quantities the model defines, whereas the
posterior predictive checks of Section~\ref{sec:s-checks} assess how well the model fits the data.

\section{Simulation studies}\label{sec:s-simulation}

This section completes Section~\mref{sec:simulation} with the designs, full results, and convergence diagnostics of the
simulation studies. It presents Simulations~1 and~2 and the prevalence analysis with Figure~\ref{fig:s-simulation-full},
followed by Simulations~3 and~5 in full and an evaluation of accuracy by shot volume. Simulation~4, the timing study,
appears with the computation in Section~\ref{sec:s-scaling}.

\subsection{Designs}\label{sec:s-sim-designs}

Simulations~1, 2, 3, and~5 evaluate the finite-sample performance of the Spatial Deep Cognitive Diagnostic Model (SDCDM)
on the 2015/16 season design. Every study preserves the observed match schedules, player minutes, positions, and
game-state exposures, so that shot sparsity and exposure imbalance match those of real play. Both the data-generating
process and the fitted model use 10 by 6 basis functions for the count fields and 12 by 8 for the conversion field. All
fits use the priors of Table~\ref{tab:model}.

\paragraph{Simulation 1.} This study evaluates parameter and attribute recovery on the four-league 2015/16 design with
2{,}311 players. We simulate 50 independent replicates at each of three finishing-lift scales, $\beta = 0.15$, $0.27$,
and $0.50$, representing weak, empirical, and larger conversion effects, for 150 simulated data sets in total. Across
the three pitch zones, the true finishing lifts run from $0.8\beta$ to $1.2\beta$. The style parameters are calibrated
so that expected shot totals match the 2015/16 data by mode, and by position and zone, with style-lift scale $\tau =
0.7$ and frailty shape $\varrho = 5$. Each replicate is fitted using four NUTS chains of 1{,}000 warm-up and 4{,}000
sampling draws. The simulation seed of each replicate is 100 times its number and its sampler seed the number itself, so no two
replicates share a random stream. For each replicate, we compute a Bayes ceiling by evaluating every player's posterior attribute probabilities at
the true data-generating parameters. Comparing the area under the receiver operating characteristic curve (AUC) of the
fitted posteriors with this ceiling separates parameter estimation error from the irreducible sampling variation of
finite shot and goal counts.

\paragraph{Simulations 2 and 3.} Both studies use the 2015/16 Premier League design of 380 matches at $\beta = 0.27$,
with finishing lifts from $0.8\beta$ to $1.2\beta$, 50 replicates per cell, and the sampler of Simulation~1. Within each
replicate, all models are fitted to the same data set. The extra settings draw from a separate random stream, so that at
their default values the simulator reproduces the Simulation~1 data seed for seed.

Simulation~2 evaluates when modeling informative shot selection improves finishing classification across six cells. The
design crosses the deep-layer loading
of each finishing attribute on its parent (0, 1, or 2, where 0 makes finishing independent of shooting style) with the
style-lift scale $\tau \in \{0.35, 0.7\}$. Larger values of $\tau$ separate shot rates more sharply across zones and
modes. On every simulated data set, we fit four models, giving 1{,}200 runs in total, with each comparator dropping one
component of the SDCDM. The conversion-only model (\mref{eq:conversion-only}) drops the shot-count likelihood and treats
shot totals as fixed. The shared-attribute model drops the separate finishing attributes, so that each zone's style
attribute also governs that zone's finishing lift. The population logistic expected-goals model (logistic xG) ignores
who takes the shot and scores each player by the player's standardized goals above expectation. In the
latent-class models, each player is scored by the posterior probability of each finishing attribute, and classification
is the mean AUC over shooters, attributes, and replicates. Simulation~3 adds two models and five scenarios, which we
describe with its results in Section~\ref{sec:s-sim-misspecified}.

\subsection{Recovery, shot choice, and prevalence}\label{sec:s-sim-results}

\begin{figure}[tp]
\centering
\includegraphics[width=\textwidth]{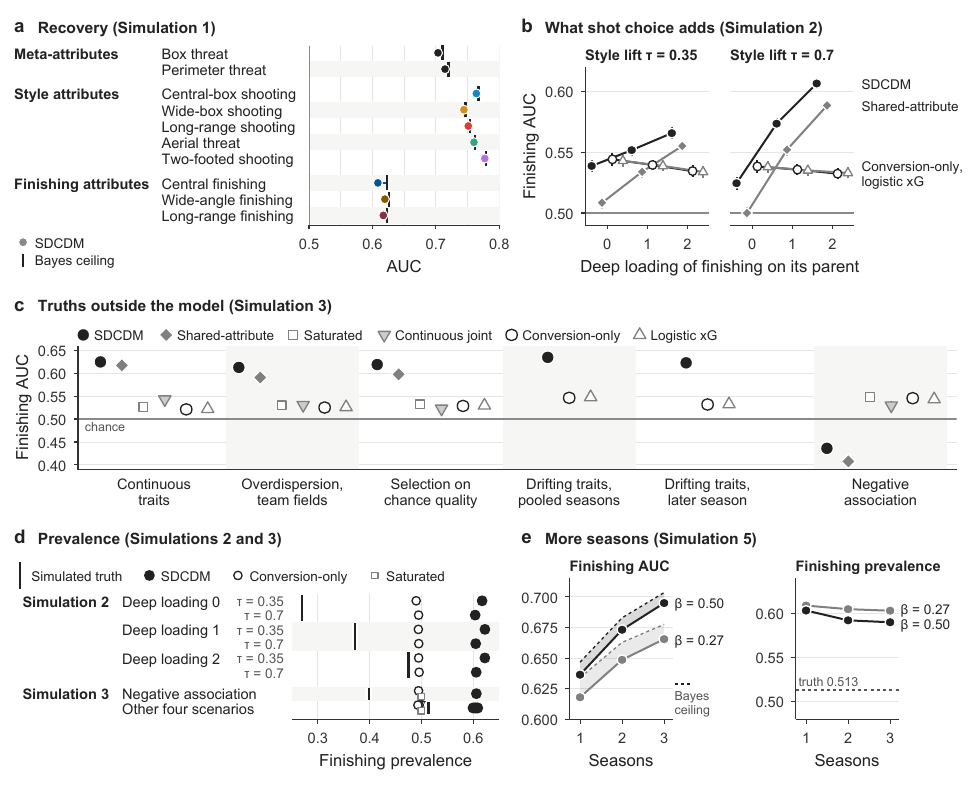}
\caption{Simulation results. (a) Simulation~1: posterior AUC of each attribute under the fitted SDCDM (dots, in the
attribute's color) and at the true parameters, giving the Bayes ceiling (ticks). Results pool the 150 replicates of the
design of the 2015/16 men's leagues across the finishing lifts $\beta = 0.15$, $0.27$, and $0.50$. (b) Simulation~2:
finishing AUC, averaged over the three finishing attributes and 50 replicates, by the deep loading of finishing on its
parent and the style-lift scale $\tau$. (c) Simulation~3: the same AUC under five departures from the model. Under
drifting traits, three models are fitted both to the pooled seasons and to the later season alone. (d) Finishing
prevalence estimated by the SDCDM, the conversion-only model, and the saturated model against the simulated prevalence
(ticks). Results are shown for each cell of Simulation~2 and, in Simulation~3, for negative association and for the
other four scenarios together. (e) Simulation~5: finishing AUC over one to three seasons of the same players at $\beta =
0.27$ and $0.50$, shaded up to the Bayes ceiling (dashed). Panel~(e) also shows the estimated finishing prevalence,
averaged over the three finishing attributes, against its true value of 0.513. Markers identify the models as keyed in
(c) and (d), and bars give 95\% intervals for the means over replicates, most of them narrower than the markers. The
SDCDM stays close to the Bayes ceiling and classifies finishers best wherever style and finishing are positively linked,
whereas no model's prevalence estimate moves with the truth.}
\label{fig:s-simulation-full}
\end{figure}

Figure~\ref{fig:s-simulation-full} shows the results of every study. Across the 150 replicates of Simulation~1, the
fitted SDCDM stays close to the Bayes ceiling on every group of attributes (Figure~\ref{fig:s-simulation-full}(a), which
pools the three effect sizes). On the five shooting-style attributes and two meta-attributes, posterior classification
attains AUCs of 0.70 to 0.78 across attributes and effect sizes, coming within 0.002 to 0.007 of the Bayes ceiling.
Because shot counts accumulate across every minute played, estimating the structural parameters introduces very little
error compared with an oracle evaluated at the true parameters. On the three finishing attributes, the fitted SDCDM
achieves AUCs of 0.595 to 0.630 across the three effect sizes, against Bayes ceilings of 0.615 to 0.634, staying within
0.004 to 0.020 of the ceiling. The ceiling itself is low, however, at only about 0.62 even under the true parameters.
Over a single season, the binomial variation of a few dozen shots per player leaves finishers and non-finishers
overlapping substantially, which limits how sharply any estimator can separate them. Nominal 95\% credible intervals
cover the truth in 93\% to 100\% of replicates for every tracked structural parameter at all three effect sizes, except
the conversion intercept at $\beta = 0.15$, where coverage is 86\%. The intervals cover the finishing lifts in 97\% to
99\% of replicates and the style lifts in 95\%.

In Simulation~2, modeling shot choice offers no advantage for classifying finishers when finishing is unrelated to
shooting style (Figure~\ref{fig:s-simulation-full}(b)). At a deep loading of 0, the SDCDM attains an AUC of 0.539
against 0.544 for the conversion-only model at $\tau = 0.35$, and 0.525 against 0.538 at $\tau = 0.7$. Without a shared
parent linking style and finishing, shot counts contain no information about conversion, and estimating the extra
deep-layer parameters incurs a small finite-sample loss. Once a link is present, however, the SDCDM outperforms the
conversion-only model, and its gain grows with both the deep-layer loading and the style-lift scale. At a deep loading
of 1, the SDCDM reaches an AUC of 0.552 against 0.540 for conversion-only when $\tau = 0.35$, and 0.574 against 0.536
when $\tau = 0.7$. At a deep loading of 2, the margin widens to 0.566 against 0.535 at $\tau = 0.35$, and to 0.607
against 0.532 at $\tau = 0.7$.

This progression follows directly from the mixture identity (\mref{eq:conv-identity}). Whenever a style attribute and a
finishing attribute share a parent meta-attribute, a player's shot counts shift the conditional weight $W_z(\mathbf{N})
= \Pr(F_z = 1 \mid \mathbf{N})$ before goals are evaluated. With larger style lifts ($\tau = 0.7$), shot counts separate
the style attributes and their parent meta-attributes more accurately, while a stronger deep loading links those
meta-attributes more closely to the finishing layer. Because the conversion-only model omits the count likelihood, it
assigns a common weight to all players, so its AUC remains between 0.532 and 0.544 across every cell. Across all six
cells, the logistic xG model tracks the conversion-only model closely, with AUCs between 0.533 and 0.543, confirming
that goals-above-expectation scores use only goal outcomes and cannot draw on informative shot selection. Once the
style--finishing link is nonzero, the shared-attribute model improves with it, attaining AUCs from 0.534 to 0.589 and
placing between conversion-only and the SDCDM in three of the four linked cells. In the fourth cell, at deep loading 1
with $\tau = 0.35$, its AUC of 0.534 falls below those of the conversion-only model (0.540) and the logistic xG model
(0.539). Tying shot counts and conversion to a single attribute allows shot volume to inform finishing classification,
yet forcing the two attributes to coincide reduces accuracy whenever a player holds one without the other.

Although modeling informative shot selection improves player-level classification, no model recovers the population
prevalence of finishing ability from a single season (Figure~\ref{fig:s-simulation-full}(d)). Measured by the root mean
squared bias of the estimated finishing prevalences, the SDCDM incurs larger errors than the simpler alternatives. In
Simulation~3, its root mean squared bias ranges from 0.100 to 0.108 across the four non-reversed scenarios and rises to
0.212 under negative association. Over the same scenarios, the root mean squared bias is 0.051 to 0.061 for the
conversion-only model and 0.014 for the saturated model. In Simulation~2, the corresponding values span 0.140 to 0.351
for the SDCDM and 0.049 to 0.229 for the conversion-only model, declining for every model as the deep-layer loading
strengthens.

Examining the estimated prevalences directly explains why the simpler models show smaller errors on this metric. The
simulated truths are 0.269, 0.372, and 0.475 in Simulation~2, and 0.398 under negative association and 0.513 otherwise
in Simulation~3. For every simulated truth, each model's estimate stays close to the prevalence implied by its own
prior. The conversion-only model produces estimates between 0.490 and 0.502, and the saturated model yields 0.500. In
contrast, the SDCDM yields estimates between 0.599 and 0.622. Combining $\mathcal{N}(0, 1)$ deep-layer intercepts with positive
loadings places its prior mean near 0.6, the same region as the real-data estimates of 0.57 to 0.73
(Section~\mref{sec:application}). Differences in prevalence error across models therefore reflect how close each model's
prior sits to the simulated truth, because none of the posteriors moves far from its prior.

This behavior matches the mixture identity (\mref{eq:conv-identity}) and the finite-sample argument of
Section~\mref{sec:ident-selection}, because the likelihood is nearly flat in population prevalence when players take
only a few dozen shots. Proposition~\ref{prop:selection} characterizes the limit of a conversion-only estimator as the
number of players grows, and its selection bias is present at single-season shot counts (Figure~\ref{fig:s-selection}).
With a few hundred players who take a few dozen shots each, however, the posterior of the prevalence stays near its
prior, so that bias does not appear in these simulations. Section~\ref{sec:s-sim-seasons} examines how far more seasons
move the estimates.

\subsection{Truths outside the model}\label{sec:s-sim-misspecified}

Simulation~3 tests the SDCDM and its competitors on data generated outside the model's assumptions, using the 2015/16
Premier League design (380 matches, $\beta = 0.27$, and 50 replicates per scenario). We fit six models across five
misspecified scenarios, for 1{,}500 runs in total. To the four models of Simulation~2, we add a saturated model with an
unrestricted distribution over all 256 attribute profiles. We also add a continuous joint model with coupled Gaussian
style and finishing effects in each zone, scoring players by their continuous finishing effects. All six models are
fitted on the four single-season scenarios. On the two-season drift scenario, the SDCDM, the conversion-only model, and
the logistic xG model are each fitted both to the pooled seasons, as if traits were static, and to the later season
alone. The first four scenarios retain a positive relationship between style and finishing, whereas the fifth reverses
it.

\begin{itemize}
\item \emph{Continuous traits.} Gaussian traits driven by the same two parents replace the binary attributes. Each
Gaussian trait loads 0.7 on its parent, so two children of one parent correlate at 0.49. The binary truth for scoring
marks the top share of players at each attribute's prevalence.
\item \emph{Overdispersion and team fields.} Log-normal frailties replace the gamma frailty, matching it in mean and
variance. Team-by-zone shifts in count log-rates, with standard deviation 0.25 and centered within each zone, alter shot
rates across teams.
\item \emph{Selection on chance quality.} Players choose among candidate shots using a shot quality that the covariates
do not record, so a shot's outcome no longer depends on the player only through the finishing attributes, violating
\ref{m:outcomes} directly. Candidate shots arrive at twice the rate, each with a standard
normal quality. A player keeps a candidate with probability $\sigma(\text{quality} + \text{threshold})$, with a threshold
drawn for each player from $\mathcal{N}(0, 0.5^2)$. For kept shots, half the quality, centered on its mean, is added to
the conversion log-odds.
\item \emph{Drifting traits.} A quarter of the players have their traits redrawn between two seasons, while frailties
persist across both seasons. Scores are evaluated against the later season's truth.
\item \emph{Negative association.} Finishing attributes have a deep intercept of 0.5 and a loading of $-2.5$, violating
the positivity in Assumption~\ref{a:positivity}. Under this reversed hierarchy, a finishing attribute is held by 12\% of
players with its parent meta-attribute and by 62\% of those without.
\end{itemize}

Across all four scenarios with a positive style--finishing relationship, the SDCDM attains the highest finishing
classification AUC, ranging from 0.612 to 0.634 (Figure~\ref{fig:s-simulation-full}(c)). The shared-attribute model
places second in the three single-season scenarios to which it is fitted, at 0.590 to 0.617. In contrast, every
comparator without a positive hierarchical coupling stays near the single-season conversion baseline. The
conversion-only model attains AUCs of 0.521 to 0.546, and the logistic xG model reaches 0.522 to 0.548. The saturated
model scores 0.527 to 0.532, and the continuous joint model reaches 0.523 to 0.543. The SDCDM therefore retains its
classification advantage when continuous traits are discretized or team-by-zone count shifts are omitted. The same holds
when unrecorded chance quality is absorbed into the finishing lifts or when two seasons are pooled despite partial trait
drift.

Under negative association, however, the SDCDM falls below chance with an AUC of 0.436, and the shared-attribute model
drops further to 0.408. Models that place no positivity constraint on the style--finishing relationship are unaffected,
attaining AUCs of 0.545 for the conversion-only model, 0.547 for the saturated model, and 0.529 for the continuous joint
model. This reversal is the direct cost of restricting the deep-layer loadings to be positive under
Assumption~\ref{a:positivity}. Because positive loadings raise a player's posterior finishing probability whenever shot
counts support the corresponding meta-attribute, a truth in which frequent shooters convert at lower rates moves the
posterior probabilities in the wrong direction. We therefore check the SDCDM against an unconstrained saturated model on
three real data sets in Section~\ref{sec:s-sensitivity}, and in none of them does a negative association appear.

\subsection{Shot volume and more seasons}\label{sec:s-sim-seasons}

Simulation~5 evaluates how much a player's shooting record must grow before finishers separate reliably. We follow the
same players, with fixed traits, over one, two, or three seasons of the 2015/16 Premier League design at finishing lifts
$\beta = 0.27$ and $0.50$. With 50 replicates per cell and one pooled fit of the SDCDM per data set, the study comprises
300 fits in total.

\begin{figure}[tp]
\centering
\includegraphics[width=\linewidth]{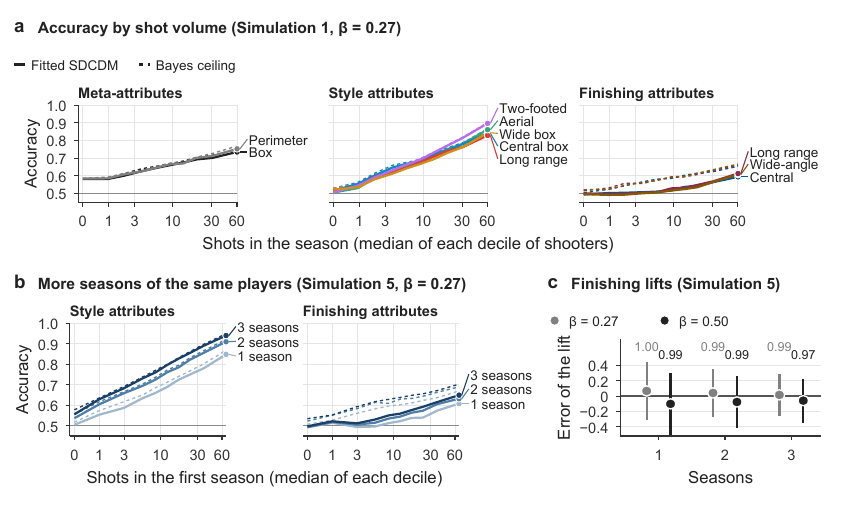}
\caption{Classification by shot volume and recovery of the finishing lifts. (a) Simulation~1, $\beta = 0.27$: posterior
classification accuracy of each attribute against the median shots in each decile of shooters, with the Bayes ceiling
dashed. (b) Simulation~5, $\beta = 0.27$: mean accuracy of the shooting-style and finishing attributes after one, two,
and three seasons, by first-season shots. (c) Simulation~5: bias of the finishing lifts, with bars showing half the mean
width of their 95\% intervals and numbers giving empirical coverage. Classification improves with shot volume and with
each added season, and the bias and interval width of the finishing lifts shrink as seasons are added.}
\label{fig:s-sim-volume}
\end{figure}

Following the same players across additional seasons sharpens the classification of finishing
(Figure~\ref{fig:s-simulation-full}(e); Figure~\ref{fig:s-sim-volume}(b, c)). At $\beta = 0.27$, the finishing AUC rises
from 0.618 with one season to 0.665 with three, and at $\beta = 0.50$ it rises from 0.636 to 0.695. The Bayes ceiling
rises with the number of seasons as well, and in every cell the fitted SDCDM stays within 0.008 to 0.016 of it.
Shooting-style accuracy improves similarly, rising from 0.674 with one season to 0.767 with three at $\beta = 0.27$ and
to 0.768 at $\beta = 0.50$. The finishing lifts are overestimated at $\beta = 0.27$ and underestimated at $\beta =
0.50$, and both biases shrink with each added season. From one season to three, the 95\% credible intervals for the
finishing lifts narrow by about a quarter, with empirical coverage of at least 0.97 in every cell.

The estimated prevalence of finishing, in contrast, barely changes with additional seasons. For every finishing
attribute and in every cell, it lies between 0.570 and 0.616 against a true value of 0.513, with no trend in the number
of seasons. With three seasons of the same players, as with one season in Simulations~2 and~3, the posterior prevalence
stays near 0.6, the value implied by the deep layer's prior. Additional seasons therefore sharpen the classification of
which players hold a finishing attribute without moving the estimated prevalence appreciably away from its prior. For
this reason, the real-data analysis in Section~\mref{sec:application} evaluates finishing through player-level contrasts
and conditional shot swaps rather than population finishing shares.

Within a single season, classification accuracy also varies strongly with player shot volume
(Figure~\ref{fig:s-sim-volume}(a)). In Simulation~1, style-attribute classification improves steadily with shot volume,
reaching 0.83 to 0.90 in the top tenth of players, and the fitted SDCDM stays close to the Bayes ceiling throughout.
Finishing attributes remain near chance for most players and reach 0.60 to 0.61 only in the top tenth, below a Bayes
ceiling of 0.65 to 0.67.

\subsection{Convergence}\label{sec:s-sim-convergence}

A replicate converges when $\widehat{R} < 1.01$ and its bulk effective sample size is at least 400
\citep{vehtari2021rank}. In Simulation~1, the sampler achieves $\widehat{R} < 1.01$ in 90\%, 94\%, and 86\% of
replicates at $\beta = 0.15$, $0.27$, and $0.50$, respectively. Across all three effect sizes, bulk effective sample
sizes reach at least 400 in 98\% to 100\% of replicates, with no divergent transitions, and the median fit takes 3.4 to
3.6 hours. In Simulation~2, the SDCDM converges in 92\% to 100\% of each cell's replicates, the conversion-only model in
82\% to 100\%, and the shared-attribute model in all of them. In Simulation~3, the SDCDM converges in 90\% to 98\% of
replicates, the conversion-only model in 84\% to 96\%, and the shared-attribute, saturated, and continuous joint models
in all of them. Across Simulations~2 and~3, the conversion-only model is the only one with a divergent transition in
more than 4\% of a cell's replicates, up to 14\%. The worst $\widehat{R}$ in any cell is 1.02.

In Simulation~5, fifteen data sets, including 13 with three seasons, need chains of 16{,}000 draws to satisfy the
convergence criteria, whereas the others use 4{,}000 draws. With those chain lengths, all 300 fits meet the criteria,
attaining $\widehat{R} \le 1.01$, bulk and tail effective sample sizes of at least 400, and no divergent transitions.
Median fit times are 0.4, 0.5, and 0.6 hours for one, two, and three seasons, respectively.

\section{The 2021/22 Premier League fit}\label{sec:s-application}

This section reports the details of the Spatial Deep Cognitive Diagnostic Model (SDCDM) fit to the 2021/22 English
Premier League analyzed in Section~\mref{sec:application}. We first present the fitted parameters, posterior predictive
checks, predictive benchmarks, and comparison models. We then detail the player decompositions and shot swaps, the
values of individual attributes and game states, and the sensitivity analyses.

\subsection{Parameters}\label{sec:s-parameters}

\begin{figure}[tp]
\centering
\includegraphics[width=\linewidth]{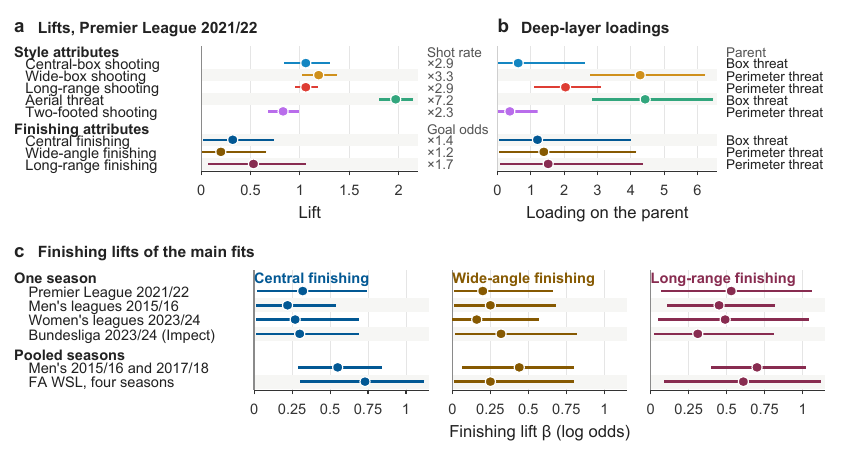}
\caption{Lifts and loadings (posterior means with 95\% intervals). (a) The 2021/22 Premier League fit, where a style
lift $\tau$ multiplies the shot rate by $e^{\tau}$ in bins that its attribute activates, and a finishing lift $\beta$
multiplies goal odds by $e^{\beta}$ on footed shots from its zone. (b) Each fine attribute's deep-layer loading on its
parent meta-attribute. (c) Finishing lifts across all main fits.}
\label{fig:s-parameters}
\end{figure}

Alongside the spatial fields in Figure~\mref{fig:fields}, Figure~\ref{fig:s-parameters} shows the lifts and deep-layer
loadings of the fit in Section~\mref{sec:app-fit} and the finishing lifts of every main fit. The frailty shape is
$\varrho = 8.24$ $[6.06, 11.20]$. Team effects have standard deviation 0.23 $[0.15, 0.34]$, compared with 0.085 for
opponents and 0.074 for goalkeepers. The finishing deep-layer intercepts retain posterior standard deviations of 0.95 to
1.08, matching the scale of their $\mathcal{N}(0, 1)$ prior.

\subsection{Posterior predictive checks}\label{sec:s-checks}

Posterior expected goals from the SDCDM stay within 6.6 goals of the observed totals in every zone and shooting mode.
The largest gap occurs on wide strong-foot shots, with 96 goals observed against 102.6 expected. The distribution of
shots per player also matches the observed counts, with 55 players taking no shots compared with 52.7 expected. In
sample, the fitted goal probabilities are well calibrated, yielding an expected calibration error of 0.0051.

\begin{figure}[tp]
\centering
\includegraphics[width=\linewidth]{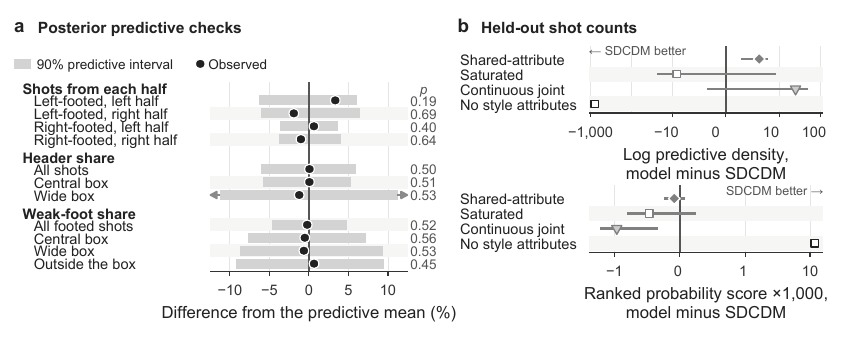}
\caption{Count-layer checks for the 2021/22 Premier League. (a) Posterior predictive checks over 1{,}000 replicated
seasons, showing the 90\% predictive interval (bar) and observed value (dot) as percentage differences from the
predictive mean alongside posterior predictive $p$-values. (b) Held-out shot counts under match-grouped five-fold
cross-validation, showing each count model's log predictive density and mean ranked probability score minus the SDCDM
values ($-46{,}196.5$ and 0.41907), $\pm 1$ standard error.}
\label{fig:s-checks}
\end{figure}

To check whether the fitted model reproduces the geometry of league shooting, we replicate the 2021/22 season once for
each of 1{,}000 posterior draws. In each replicate, every player keeps their observed position, preferred foot, and
minutes by team and game state. We draw each player's style profile and frailty from the posterior and simulate Poisson
shot counts placed at cell centers in every bin. We evaluate 31 summaries covering the deciles of shot distance and
goal-mouth angle, shots from each half of the pitch by the shooter's foot, and the shares of headers and weak-foot
shots. All 31 observed values fall inside their 90\% predictive intervals, with posterior predictive $p$-values (the probability that a replicated summary exceeds the observed one,
plus half the probability that the two are equal) between 0.11 and 0.74 (Figure~\ref{fig:s-checks}(a)). Among the
ten shot-distance deciles, the largest gap lies 13.0 to 14.5 meters from goal, with an observed share of 0.0903 against
0.0856 predicted.

\subsection{Predictive benchmarks}\label{sec:s-benchmarks}

\begin{figure}[tp]
\centering
\includegraphics[width=\linewidth]{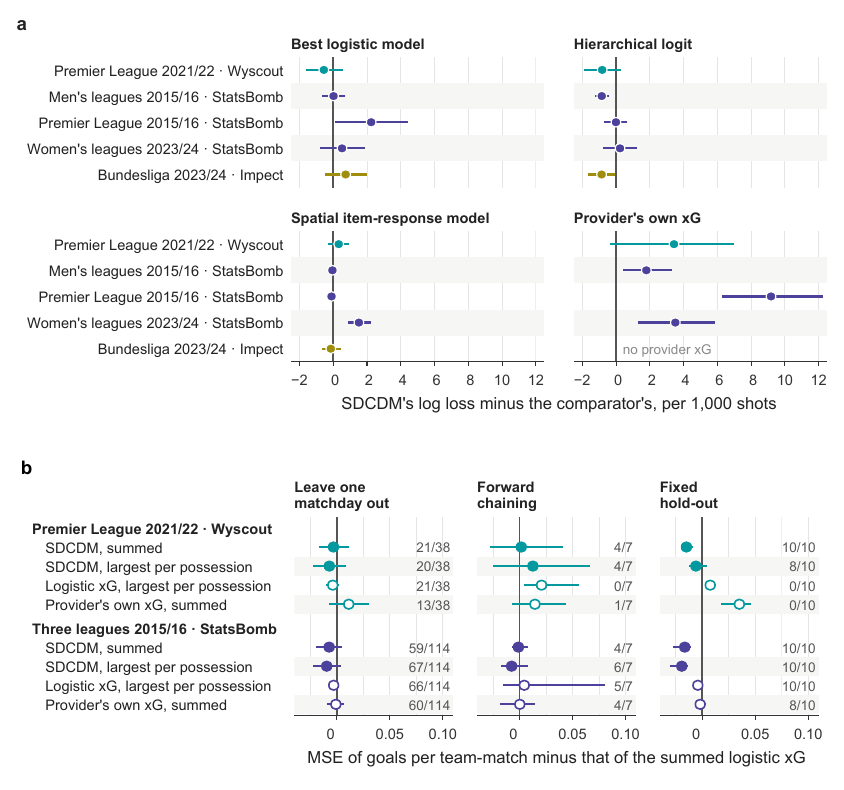}
\caption{Held-out predictive comparisons. (a) The SDCDM's log loss per 1{,}000 shots minus that of each comparator on
the shots scored by every model under match-grouped five-fold cross-validation, with 95\% intervals from resampling
matches. Values below zero favor the SDCDM. (b) Mean squared error of goals per team-match minus that of summed logistic
expected goals, with 95\% intervals from resampling matchdays (leave one matchday out) or the range over folds (forward
chaining and fixed hold-out). The numbers count the folds in which a method beats summed expected goals, and ``largest
per possession'' counts only the best chance of each possession.}
\label{fig:benchmarks}
\end{figure}

Modeling informative shot selection does not degrade held-out conversion predictions at the shot level
(Figure~\ref{fig:benchmarks}(a) and Table~\mref{tab:predictive}). Our comparators include the best of several logistic
regressions, XGBoost \citep{chen2016xgboost}, two Bayesian conversion models that take the shots as given, and the
providers' own expected goals. On all 8{,}694 open-play shots of 2021/22, held-out logistic log loss falls from 0.3034
with distance only to 0.2904 with all features, compared with 0.2916 for XGBoost. The first Bayesian comparator is a
hierarchical logit with player intercepts and player slopes on distance. The second is a spatial item-response model
with the SDCDM's conversion field and one continuous trait per player, a single-stage analogue of the three-stage model
of \citet{das2026spatial}. Figure~\ref{fig:benchmarks}(a) and Table~\mref{tab:predictive} score the 8{,}658 of these
shots that enter the SDCDM. On these shots, the SDCDM's log loss is 0.2911, between 0.2907 for the spatial item-response
model and 0.2916 for the best logistic regression, with the hierarchical logit at 0.2919. Under match-grouped five-fold
cross-validation, the SDCDM matches the best logistic regression on four of the five data sets, including the 2021/22
Premier League at $-0.0006$ $[-0.0016, +0.0006]$. It trails the best logistic regression only on the 2015/16 Premier
League fitted on its own, by 0.9\%, or $+0.0022$ $[+0.0001, +0.0044]$. Relying on additional features and training data
unavailable to us, the providers' own models achieve the lowest log loss on three data sets. On the 2021/22 Premier
League, however, they tie the SDCDM, with a difference of $+0.0034$ $[-0.0003, +0.0070]$.

We next aggregate shot predictions to team-match goals by evaluating each shot's goal probability under the shooter's
finishing posterior (Figure~\ref{fig:benchmarks}(b)). Across three 2015/16 leagues (Premier League, La~Liga, and
Serie~A), summing the SDCDM's player-adjusted expected goals over the shots yields lower mean squared error than summed
logistic expected goals under every validation scheme. Under leave-one-matchday-out validation, the SDCDM lowers the
error from 1.3010 to 1.2938 and beats the logistic baseline on 59 of the 114 matchdays, although the matchday-resampled
interval $[-0.0194, +0.0047]$ covers zero. On a fixed hold-out split, the error drops from 1.4380 to 1.4216, and the
SDCDM outperforms the baseline in all ten splits. In the single 2021/22 Premier League season, the fixed hold-out again
favors the SDCDM in all ten splits, by $-0.0149$ on average, whereas leave-one-matchday-out differences stay within
sampling variation. Counting only the largest chance per possession under leave-one-matchday-out validation helps both
methods similarly, lowering the 2015/16 error from 1.2938 to 1.2915 for the SDCDM and from 1.3010 to 1.2980 for logistic
expected goals. Across the 8{,}237 possessions of 2021/22, the same rule lowers the error from 1.3628 to 1.3589 for the
SDCDM and from 1.3660 to 1.3621 for logistic expected goals. Within-season forward chaining cannot separate the two
methods because its first two folds train on only 10 and 14 matchdays. Under every scheme, Wyscout's own expected goals
predict team goals less accurately than the summed expected goals of either the SDCDM or the logistic model.

To test the count layer on the 2021/22 Premier League, we fit each count model on four of the five folds and predict
every player's held-out shot counts by cell and mode given minutes played. We score the 2{,}160 player-folds by log
predictive density and by the ranked probability score of counts across 100 random cell rectangles. Removing the style
attributes lowers held-out log predictive density by $789 \pm 83$, and the model with attributes achieves lower ranked
probability scores in every fold. In contrast, the three comparison models with a count layer (the shared-attribute,
saturated, and continuous joint models) stay within one and a half standard errors of the SDCDM
(Figure~\ref{fig:s-checks}(b)).

These benchmarks also clarify where standard summaries perform adequately. At the shot level, logistic expected goals
match the SDCDM, and over a single season their aggregated team-level predictions differ only within sampling variation
when matchdays are left out in turn. Raw goals above expectation also place the same three over-performers, Son, De
Bruyne, and Vardy, at the head of the finishing rankings. However, raw totals do not separate temporary scoring runs
from repeatable finishing skill. The SDCDM shrinks most of that excess toward zero, in line with the weak persistence of
finishing (Section~\ref{sec:s-persistence}) and the forward forecasts (Section~\ref{sec:s-forward}).

\subsection{Comparison models}\label{sec:s-comparison}

Four alternative models share the SDCDM's data, likelihood layers, and covariates, with each alternative changing one
component of the specification. The conversion-only model, which corresponds to the setting of
Proposition~\ref{prop:selection}, estimates finishing lifts of similar size to the SDCDM's but leaves the finishing
prevalences at their prior (Section~\mref{sec:ident-selection}). In the shared-attribute model, where each style
attribute also governs conversion in its zone, the 2015/16 central finishing lift falls from 0.22 to 0.07 $[0.00,
0.20]$. Because shot counts hold far more information per player than goal outcomes do, the shared attribute acts mainly
as a shot-location indicator and obscures conversion differences. The SDCDM therefore keeps the style and finishing
blocks distinct. A saturated model places an unrestricted distribution over all 256 profiles and yields similar lifts,
but the intervals of all its style--finishing associations cover zero, and its finishing prevalences remain near the
center of the uniform prior. Finally, a continuous joint model replaces the binary attributes with Gaussian style and
finishing effects coupled within each zone on the log-odds scale. Its finishing standard deviations are small, and all
its couplings have 95\% intervals covering zero; the largest 2015/16 coupling, between long-range shooting and
long-range finishing, is positive, in line with the link through perimeter threat in the deep layer.

The central, wide-angle, and long-range finishing estimates of the four models follow, for the 2015/16 men's leagues,
the 2023/24 women's leagues, and Impect's 2023/24 German Bundesliga in turn.
\begin{itemize}
\item \emph{Conversion-only:} lifts of 0.22, 0.23, and 0.35; 0.34, 0.23, and 0.58; and 0.33, 0.34, and 0.35. Prevalence
log-odds retain posterior standard deviations of 0.95 to 1.04 under an $\mathcal{N}(0, 1)$ prior.
\item \emph{Shared attributes:} lifts of 0.07, 0.18, and 0.42; 0.13, 0.07, and 0.15; and 0.21, 0.28, and 0.18.
\item \emph{Saturated:} lifts of 0.24, 0.20, and 0.38; 0.40, 0.20, and 0.59; and 0.36, 0.34, and 0.36. All 15
style--finishing log odds ratios have 95\% intervals covering zero across all three data sets, and finishing prevalences
stay at 0.50 to 0.51, the center of the uniform prior.
\item \emph{Continuous joint:} finishing standard deviations of 0.07, 0.19, and 0.21; 0.11, 0.19, and 0.28; and 0.16,
0.28, and 0.24. All couplings have 95\% intervals covering zero, including the 2015/16 long-range coupling, 0.58
$[-0.10, 0.98]$.
\end{itemize}

The residualized goals above expectation of \citet{bajons2026rethinking} use no latent classes and barely reorder raw
values, with rank correlations of 0.994 to 0.998. Among 578 players in the 2015/16 men's leagues, only 12 attain
one-sided $p < 0.05$, compared with 29 expected by chance. In the 2021/22 Premier League, 9 of 155 players reach
one-sided $p < 0.05$, compared with 7.8 expected by chance. After applying the correction of
\citet{benjamini1995controlling}, no player's excess remains significant in any data set. In 2021/22, Son (22 goals from
11.3 cross-fitted expected goals), De Bruyne (15 from 5.4), and Vardy (15 from 7.9) lead this ranking, the same three
players who head the SDCDM's finishing ranking.

\subsection{Decompositions and shot swaps}\label{sec:s-decomposition}

\begin{figure}[tp]
\centering
\includegraphics[width=\linewidth]{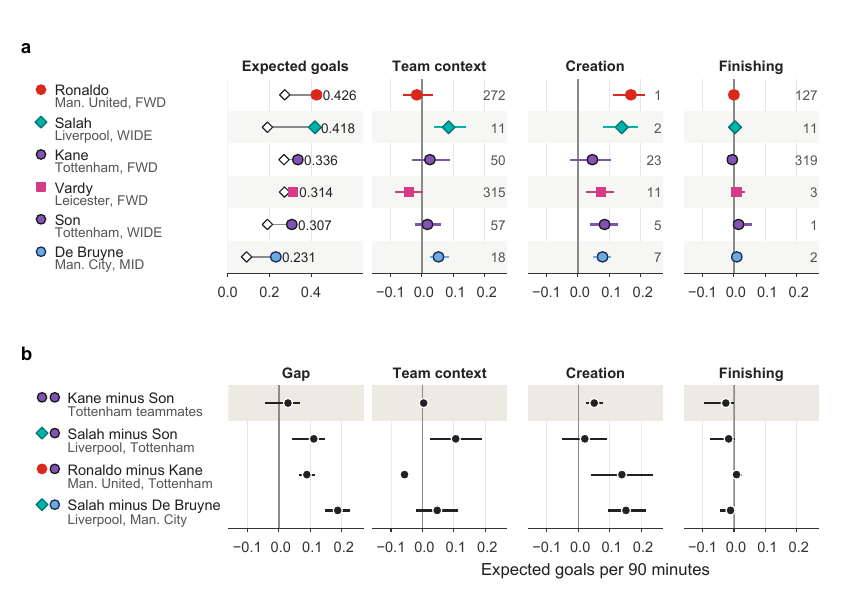}
\caption{Team context, creation, and finishing behind expected goals per 90 minutes in 2021/22 (posterior means with
95\% intervals). (a) Each player's expected goals (marked in club colors) against a reference player with the same
position, game states, minutes, and population attribute probabilities in a team of league-average strength (diamond),
alongside the three terms that make up the gap and their ranks among the 326 regular players. (b) The corresponding
pairwise split between two players, where creation is compared in a league-average team and therefore includes any
difference between their position baselines. Kane's edge over his teammate Son comes from creation, partly offset by
Son's finishing.}
\label{fig:decomposition}
\end{figure}

We compute a player's expected goals per 90 minutes from their expected shot counts by zone and mode, converting each at
its cell's average chance quality under the player's finishing posterior. Each player is compared with two reference
players who share the same position, game-state exposure, and minutes, and who hold the population's attribute
probabilities and a frailty of one. One reference plays for a team of league-average strength and the other plays for
the player's own team, and their difference defines the player's \emph{team context}. We then split the difference
between the player and the same-team reference using symmetric Kitagawa--Oaxaca weights \citep{kitagawa1955components,
oaxaca1973male} into \emph{creation}, from the player's shot choices, and \emph{finishing}, from the player's
conversion. Together, the three components sum to the player's gap relative to the league-average reference
(Figure~\ref{fig:decomposition}).

A pairwise contrast splits the gap between two players' expected goals per 90 minutes into team context (expected shots
added by each team), creation (expected shots in a league-average team), and finishing (goal probabilities). The first
two terms value shots at the players' average goal probabilities, and the third values goal probabilities at their
average expected shots, so the three sum to the gap. Because league-average expected shots retain each player's
positional baseline, the creation component for two players in different positions includes the difference between those
position baselines.

Kane and Son illustrate how this pairwise split separates shooting opportunity from conversion (Table~\ref{tab:pairs}).
Although Son outscored Kane over the 2021/22 season by 22 goals to 13, Kane ranks ahead in expected goals per 90
minutes. Kane averages 0.336 (8th in the league) compared with 0.307 for Son (15th), a gap of $+0.029$ $[-0.045,
+0.068]$. As teammates, they have nearly identical team context, differing by $+0.004$ $[-0.008, +0.014]$. Kane's
advantage comes instead from chance creation, where he leads Son by $+0.051$ $[+0.026, +0.079]$, a margin that includes
the difference between forward and wide-player baselines. When each player is measured against a reference player in his
own position, however, Son's creation ($+0.085$) exceeds Kane's ($+0.046$, Figure~\ref{fig:decomposition}(a)). Son's
stronger finishing offsets part of Kane's edge, contributing $-0.026$ $[-0.096, +0.001]$ when comparing Kane with Son.

\begin{table}[tp]
\caption{Pairwise contrasts in expected goals per 90 minutes in the 2021/22 Premier League, reported as second player
minus first with 95\% intervals below. Creation includes the gap between the players' position baselines.}
\label{tab:pairs}
\small
\begin{tabular}{@{}lcccc@{}}
\toprule
 & Son $\to$ Kane & Son $\to$ Salah & Kane $\to$ Ronaldo & De Bruyne $\to$ Salah \\
\midrule
Gap & $+0.029$ & $+0.111$ & $+0.089$ & $+0.187$ \\
 & \footnotesize $[-0.045, +0.068]$ & \footnotesize $[+0.043, +0.147]$ & \footnotesize $[+0.064, +0.116]$ & \footnotesize $[+0.146, +0.227]$ \\
Team context & $+0.004$ & $+0.106$ & $-0.057$ & $+0.047$ \\
 & \footnotesize $[-0.008, +0.014]$ & \footnotesize $[+0.025, +0.191]$ & \footnotesize $[-0.170, +0.048]$ & \footnotesize $[-0.021, +0.113]$ \\
Creation & $+0.051$ & $+0.021$ & $+0.139$ & $+0.152$ \\
 & \footnotesize $[+0.026, +0.079]$ & \footnotesize $[-0.053, +0.091]$ & \footnotesize $[+0.040, +0.238]$ & \footnotesize $[+0.096, +0.215]$ \\
Finishing & $-0.026$ & $-0.017$ & $+0.008$ & $-0.011$ \\
 & \footnotesize $[-0.096, +0.001]$ & \footnotesize $[-0.077, +0.003]$ & \footnotesize $[-0.003, +0.027]$ & \footnotesize $[-0.045, -0.001]$ \\
\bottomrule
\end{tabular}
\end{table}

Other contrasts in Table~\ref{tab:pairs} separate team context from individual creation in opposite directions.
Liverpool's Salah leads Son by $+0.111$ $[+0.043, +0.147]$ expected goals per 90 minutes. Almost all of that difference
reflects Liverpool's team context, which adds $+0.106$ $[+0.025, +0.191]$. Ronaldo at Manchester United illustrates the
opposite case. His 0.426 expected goals per 90 minutes rank second in the league even though his team context is
effectively zero at $-0.016$ $[-0.060, +0.037]$ (272nd). His output comes instead from chance creation, where his
$+0.168$ $[+0.112, +0.214]$ is the highest in the league. Similarly, Vardy offsets Leicester's negative team context
($-0.041$, 315th) through strong chance creation (11th), whereas De Bruyne combines Manchester City's team context
(18th) with high creation for a midfielder (7th).

Setting every team effect to zero lowers expected goals per 90 minutes by 0.08 to 0.14 for leading attackers at dominant
teams, reducing Salah's from 0.418 to 0.291. For attackers at weaker teams, the same adjustment raises expected output,
lifting Vardy's from 0.314 to 0.373. However, team context and creation are difficult to separate for the focal striker
of a team that shoots often, such as Kane at Tottenham in 2015/16, whose own shots help estimate the team effect.

\phantomsection\label{sec:s-swaps}Both the conditional shot swaps in Table~\mref{tab:shot-swap} and the additional
comparisons below hold each shot's location, mode, covariates, opponent, and goalkeeper fixed. For every pair, all shots
lie inside the overlap set at an intensity ratio of 0.1. In 2021/22, applying Kane's finishing to Ronaldo's shots
changes Ronaldo's model goals by $-0.17$ $[-0.68, +0.17]$. Similarly, applying De Bruyne's finishing to Salah's shots
changes Salah's model goals by $+0.58$ $[+0.04, +2.27]$. In 2015/16, Messi's finishing on Su\'arez's 132 shots yields
26.80 model goals compared with 27.29 under Su\'arez's own finishing, although Su\'arez scored 37. Across Messi,
Ronaldo, Su\'arez, and Vardy, the largest swap alters a season total by $-0.53$ $[-2.37, +0.17]$ goals.

\subsection{What attributes and game state are worth}\label{sec:s-contrasts}

\begin{figure}[tp]
\centering
\includegraphics[width=\linewidth]{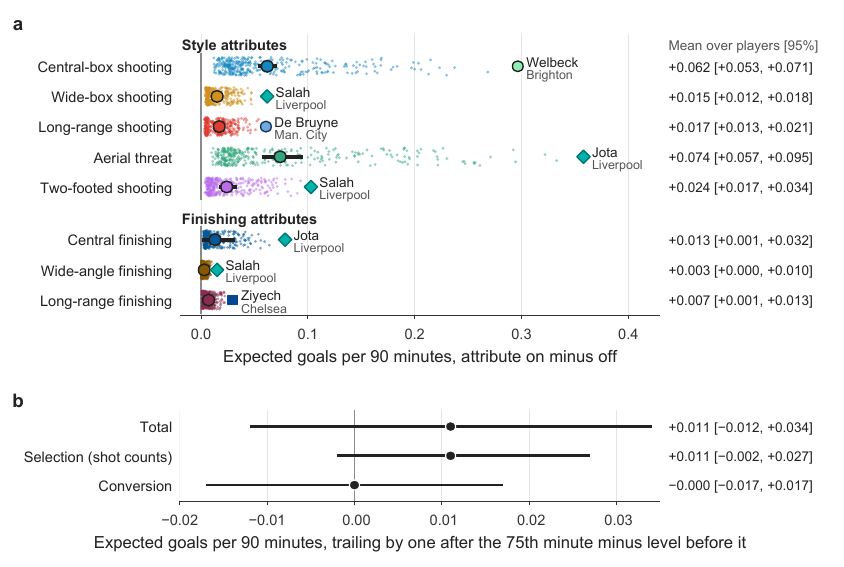}
\caption{What attributes and game state are worth in expected goals per 90 minutes in 2021/22. (a) Each attribute
switched on versus off for each of the 326 regular players (dots), showing the mean across players, its 95\% interval,
and the player with the largest contrast in club colors. No finishing attribute averages more than 0.013. (b) Trailing
by one goal after the 75th minute compared with being level before it, split into the shots taken (selection) and their
conversion.}
\label{fig:contrasts}
\end{figure}

Figure~\ref{fig:contrasts}(a) summarizes each attribute's contrast, defined as the change in expected goals per 90
minutes when that attribute is switched on while the player's position, team, minutes, and other attributes remain
fixed. This quantity describes an implied comparison under the fitted model rather than the effect of an intervention.
Across the 326 regular players, style attributes outweigh finishing attributes, with aerial threat adding $+0.074$
$[+0.057, +0.095]$ expected goals per 90 minutes on average. Central-box shooting follows closely at $+0.062$ $[+0.053,
+0.071]$ expected goals per 90 minutes. The remaining style attributes average $+0.024$ for two-footed shooting,
$+0.017$ for long-range shooting, and $+0.015$ for wide-box shooting, whereas no finishing attribute averages more than
$+0.013$. Because each lift multiplies the baseline shot rate of a player's position in that zone, the contrasts scale
with that baseline. Aerial threat, for example, adds the most for forwards, reaching $+0.358$ $[+0.266, +0.472]$ for
Jota. Only 6 of the 71 players who hold aerial threat are forwards, however, so such large values extrapolate beyond the
group of players who typically hold the attribute.

Time spent trailing by one goal after the 75th minute, rather than level before it, is estimated to raise a regular
player's expected goals by $+0.011$ $[-0.012, +0.034]$ per 90 minutes, although the interval includes zero
(Figure~\ref{fig:contrasts}(b)). This estimated increase comes entirely through shot selection, at $+0.011$ $[-0.002,
+0.027]$, whose interval also includes zero. In contrast, conversion contributes $-0.000$ $[-0.017, +0.017]$. When a
team falls behind late in a match, its players shoot more often, but their chances are converted at the usual rate.
Because regular players spend only 3.7\% of their minutes trailing by one goal late in matches, compared with 41.3\%
level before the 75th minute, the overall effect across a season is small.

\subsection{Sensitivity}\label{sec:s-sensitivity}

\begin{figure}[tp]
\centering
\includegraphics[width=\linewidth]{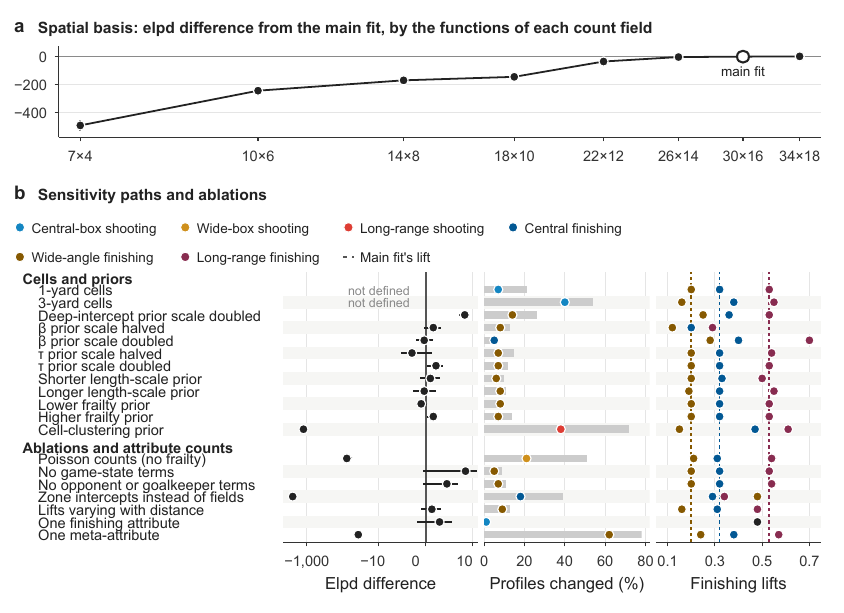}
\caption{Sensitivity of the 2021/22 Premier League fit. (a) Leave-one-player-out expected log predictive density (elpd)
of alternative spatial bases minus the main fit's, $\pm 1$ standard error, by the count field's functions in depth and
across (the conversion field has one more function each way in the smallest basis and two in the others). (b) For each
sensitivity path and ablation, the elpd difference, the share of the 326 regular players whose profile changes (bar) and
the largest single-attribute change (dot), and the finishing lifts against the main fit's (dashed).}
\label{fig:s-sensitivity}
\end{figure}

We checked sensitivity to the priors, the cell size, the spatial basis, the positivity constraints on the loadings, and
the number of finishing levels. We then removed parts of the model one at a time, and Figure~\ref{fig:s-sensitivity}
compares every sensitivity path and ablation with the main fit. Every fit achieves $\widehat{R} \le 1.003$ and produces
no divergences. We record a profile change whenever any attribute crosses posterior probability one half, and the
leave-one-player-out difference \citep{vehtari2017practical} is undefined when the cells change.

Halving or doubling the prior scales of the style and finishing lifts, or altering the length-scale and frailty priors,
changes the profiles of 7\% to 15\% of regular players. These shifts occur mostly through wide-angle finishing, and the
leave-one-player-out fit remains unchanged to within about one standard error. The cell size matters more. Finer 1-yard
cells change 21\% of the profiles, whereas coarser 3-yard cells change more than half, 54\%, mostly through central-box
shooting. With 3-yard cells, no cell edge lies on the lateral boundaries of the goal area and the penalty area. Cells
along those boundaries therefore mix shots from two zones and blur the central zone that central-box shooting describes.

Leave-one-player-out predictive fit improves as the spatial basis grows from 7 by 4 up to 26 by 14 count-field functions
and stays flat beyond that point (Figure~\ref{fig:s-sensitivity}(a)). Relative to the main fit, which uses 30 by 16
functions for the count fields and 32 by 18 for the conversion field, the 26 by 14 basis differs by $-2.8 \pm 3.3$.
Expanding further to 34 by 18 count-field functions changes expected log predictive density by $+2.0 \pm 2.7$, so we
selected the smaller of the two best-fitting bases (Section~\ref{sec:s-priors}).

In 2015/16, widening the deep-layer intercept prior to $\mathcal{N}(0, 2^2)$ moves the finishing lifts by at most 0.09 and leaves
forward-forecast accuracy for 2017/18 unchanged to within 0.001. In 2021/22, this wider prior shifts the finishing lifts
by at most 0.05 and changes 26\% of the profiles, mostly through wide-angle finishing (14\%), as expected when one
season determines finishing prevalences only weakly (Section~\mref{sec:ident-selection}). Checking the sign of the
style--finishing associations also matters because a negative association reverses the SDCDM's classification
(Section~\ref{sec:s-sim-misspecified}). In the saturated model, which places no sign constraint on those associations,
no interval excludes zero in 2015/16, the women's leagues, or the Bundesliga, so the positive loadings do not hide a
negative association.

A binary finishing attribute caps a player's finishing credit at $\beta_z(1 - \varpi_{5+z})$, where $\varpi_{5+z}$ is the share of
players holding that attribute. Extending each finishing attribute to three levels, with lifts $0$, $\beta_z$, and $\beta_z +
\beta^{\mathrm{top}}_z$ and cumulative logits sharing the parent loading, does not change the leave-one-player-out fit
in any of the five data sets. The expected log predictive density differences range from $-0.6 \pm 0.5$ to $+0.7 \pm
0.8$. However, the three-level extension spreads credit at the top of the 2021/22 ranking, raising Son's credit from
0.062 to 0.172 and De Bruyne's from 0.073 to 0.149, whereas Kane's stays near zero.

The ablations show which parts of the SDCDM matter for predictive fit. Removing the gamma frailty worsens
leave-one-player-out fit by $78 \pm 23$ and changes 51\% of the profiles, and replacing the two meta-attributes with one
worsens fit by $37 \pm 8$ while changing 78\% of the profiles. Replacing the smooth fields with an intercept for each
zone and mode, with the geometric terms kept, worsens the fit by $2{,}468 \pm 135$ and changes 39\% of the profiles,
most often through central finishing. Replacing them with a clustering prior on the cells worsens fit by $1{,}239 \pm
80$ and changes 72\% of the profiles. In contrast, dropping game-state or opponent and goalkeeper terms, letting each
finishing lift vary with distance within its zone, or using one finishing attribute instead of three leaves fit within
one standard error. Across these four variants, only 2\% to 13\% of the profiles change. We retain the game-state terms
because they provide the contrasts in Figure~\ref{fig:contrasts}(b), and the opponent and goalkeeper terms because they
adjust each shot's scoring probability for the opposing team and goalkeeper. Although one finishing attribute describes
these data as well as three, we keep three so that the shot swaps and contrasts can compare finishing zone by zone.

\section{Other data sets and forecasts}\label{sec:s-other}

This section collects the multi-season and multi-competition analyses of the Spatial Deep Cognitive Diagnostic Model
(SDCDM) on which Section~\mref{sec:application} draws. We examine cross-season attribute persistence, next-season
forecasts, and fits to the other men's leagues, women's soccer, and the 2023/24 German Bundesliga recorded by Impect.
Every fit shows the separation found in the 2021/22 English Premier League, with large, precise style lifts and small,
uncertain finishing lifts.

\subsection{Persistence across seasons}\label{sec:s-persistence}

\begin{figure}[tp]
\centering
\includegraphics[width=\linewidth]{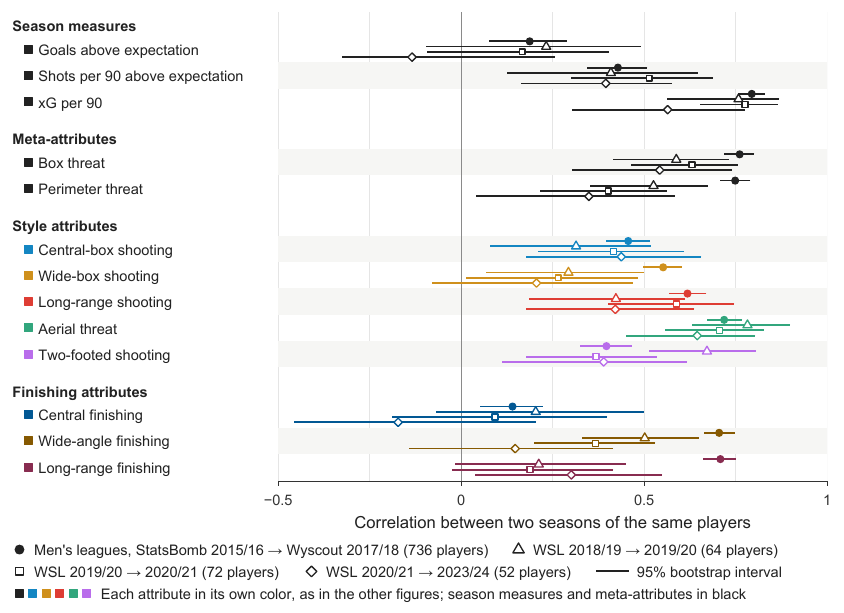}
\caption{Persistence from one season to the next in the men's leagues and the FA Women's Super League. As in
Figure~\mref{fig:motivation}, each row gives Pearson correlations, with 95\% bootstrap intervals, between two seasons of
the same players with at least five shots and ten matches in both: the men's leagues from StatsBomb 2015/16 to Wyscout
2017/18 (filled circles; 736 players) and three pairs of WSL seasons (open markers): 2018/19 to 2019/20 (triangles; 64
players), 2019/20 to 2020/21 (squares; 72 players), and 2020/21 to 2023/24 (diamonds; 52 players), the last two seasons
not consecutive. Colors identify the attributes as in the other figures. In every pair, expected goals per 90 minutes
(0.56 to 0.79) and shots above expectation (0.40 to 0.51) repeat far more than goals above expectation ($-0.13$ to
0.23).}
\label{fig:s-persistence}
\end{figure}

Figure~\ref{fig:s-persistence} gives the cross-season Pearson correlation, with a 95\% bootstrap interval, for the men's
pair of seasons in Figure~\mref{fig:motivation} and three pairs of FA Women's Super League (WSL) seasons. Each
comparison includes players with at least five shots and ten matches in both seasons. Among the 736 men in the 2015/16
StatsBomb data and the 2017/18 Wyscout data, expected goals per 90 minutes correlate at 0.79 $[0.76, 0.83]$. Shots per
90 minutes above what position, team, and game state predict also repeat, with a correlation of 0.43 $[0.34, 0.51]$.
Goals above expectation, in contrast, correlate at only 0.19 $[0.08, 0.29]$. We observe the same gap across the three
WSL pairs, where correlations range from 0.56 to 0.78 for expected goals per 90 minutes and from 0.40 to 0.51 for shots
above expectation. Over those same pairs, goals above expectation correlate at only $-0.13$ to 0.23.

The posterior attribute probabilities show the same separation between shot choices and finishing. In the men's pair,
box threat correlates across seasons at 0.76 and perimeter threat at 0.75, nearly as high as expected goals per 90
minutes (0.79). For the five individual style attributes, correlations range from 0.40 for two-footed shooting to 0.72
for aerial threat. Central finishing, however, has a cross-season correlation of only 0.14, close to the 0.19 observed
for goals above expectation. Although wide-angle and long-range finishing reach 0.70 and 0.71, they do so mainly through
their link to perimeter threat in the deep layer. Across the WSL pairs, aerial threat correlates at 0.65 to 0.78 and box
threat at 0.54 to 0.63, compared with $-0.17$ to 0.20 for central finishing. The persistence gap between shot volume and
conversion reported by \citet{mchale2014identifying} therefore extends to where and how players shoot, even after
adjusting for position and team.

\subsection{Forecasting the next season}\label{sec:s-forward}

Turning from correlation to prediction, we use the 2015/16 fit to predict the 2017/18 season for all 1{,}329 linked
players, with provider offsets estimated from the 2018 World Cup (Table~\ref{tab:forward}). Given the 2015/16 fit and a
player's 2015/16 record, the forward predictive density of 2017/18 shots and goals exceeds a population density from
position and minutes alone by 0.38 nats per player. Under this forecast, 67\% of linked players achieve higher
predictive density. Across deciles of predicted scoring rate, forecast goals per 90 minutes track observed scoring
closely, rising from 0.024 predicted against 0.019 observed in the bottom decile to 0.360 against 0.384 in the top
decile. Linked players retain their 2015/16 position in this hold-out, whereas using each provider's own position label
lowers the information gain from 0.38 to 0.20 nats per player.

\begin{table}[tp]
\caption{Forecasting 2017/18 from 2015/16 per 90 minutes for the 699 regular players of both seasons, evaluated by
Pearson correlation, Spearman's rank correlation, and root mean squared error (RMSE). Gain is the forward log density per linked
player above the population density, in nats. With club context, each club's 2015/16 team effect is kept for the same
club in 2017/18. Carry-forward scales each player's 2015/16 shots by zone and mode with the provider offsets. With club
context, the SDCDM improves on carry-forward for goals by every measure.}
\label{tab:forward}
\small
\begin{tabular}{@{}llccc@{}}
\toprule
 & & SDCDM & With club context & Carry-forward \\
\midrule
Gain & & 0.38 & 0.40 & --- \\
Shots & Pearson & 0.855 & 0.874 & 0.880 \\
 & RMSE & 0.456 & 0.433 & 0.429 \\
Goals & Pearson & 0.717 & 0.764 & 0.739 \\
 & Spearman & 0.695 & 0.717 & 0.646 \\
 & RMSE & 0.108 & 0.100 & 0.110 \\
Expected goals & Pearson & 0.820 & 0.839 & 0.853 \\
 & RMSE & 0.082 & 0.077 & 0.074 \\
\bottomrule
\end{tabular}
\end{table}

Retaining each club's 2015/16 team effect for the same club in 2017/18 raises the gain to 0.40 nats per player. With
that club context included, the SDCDM improves on carrying each player's 2015/16 rates forward for goals by every
measure in Table~\ref{tab:forward} and for shot volume in every zone. On goals, for example, its Pearson correlation is
0.764 against 0.739, and its Spearman rank correlation is 0.717 against 0.646. Carry-forward remains marginally better
on total shots, however, and the SDCDM trails slightly on expected goals (0.839 against 0.853).

\begin{figure}[tp]
\centering
\includegraphics[width=\linewidth]{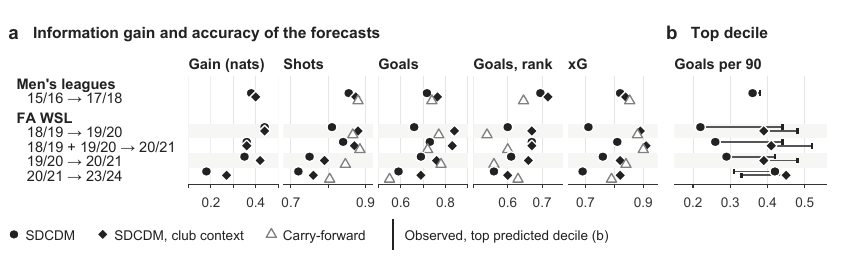}
\caption{Forecasts for players with at least 900 minutes in both seasons, covering StatsBomb's 2015/16 to Wyscout's
2017/18 men's leagues (699 players) and four FA Women's Super League hold-outs (58, 87, 66, and 45 players). Panel (a)
shows the forward log density per linked player above the population density (gain, in nats) and the correlations per 90
minutes for shots, goals, and expected goals (Pearson, and for goals also Spearman's rank correlation). Panel (b) compares predicted goals per 90 minutes
(markers) against observed goals (ticks) in each model's top predicted tenth. The SDCDM improves on the population
density in every pair and ranks goals better than carry-forward in consecutive seasons, whereas context-free forecasts
under-predict the WSL's top tenth.}
\label{fig:s-forward}
\end{figure}

In the WSL, a single provider records every season, and the forward predictive density gains 0.18 to 0.44 nats per
player across the four hold-outs. The forecasts rank goals better than carried-forward rates in all three consecutive
season pairs, although carry-forward ranks goals better over the three-year gap from 2020/21 to 2023/24
(Figure~\ref{fig:s-forward}). Without club context, however, the forecasts under-predict the top predicted tenth in
consecutive seasons, mainly players at Arsenal, Chelsea, and Manchester City, who score 1.82 to 2.62 times their
predicted totals. This shortfall occurs because the context-free forecasts set every team effect to zero, whereas the
WSL's team effects on shot counts spread about twice as widely as the men's (0.28 to 0.36 against 0.16). Keeping the
known club, opponent, and goalkeeper effects together with each player's shrunk chance quality removes about two-thirds
of the shortfall. The remainder lies in conversion, which is capped by a binary finishing attribute held by 66\% to 72\%
of players.

\subsection{Men's leagues over one and two seasons}\label{sec:s-pooled}

Fitting the SDCDM to the four men's leagues of 2015/16 reproduces the same separation between shooting style and
finishing found in the Premier League. Posterior expected goals stay within 7.0 of observed goals in every zone and
mode, and the finishing lifts are 0.22, 0.25, and 0.45 for central, wide-angle, and long-range finishing. In addition,
the deep-layer intercepts of the finishing attributes retain the spread of their prior. Across the leading attackers,
the finishing terms stay below 0.01 expected goals per 90 minutes. Although Su\'arez scored 37 goals from 23.7 expected
under StatsBomb's model, his finishing term is only $+0.009$ $[-0.000, +0.034]$, the third-largest among 1{,}282 regular
players.

In the 2015/16 men's leagues, the playing roles associated with the two meta-attributes stand out clearly. Players with
the highest posterior probabilities of box threat include aerial center-backs (Dann, God\'{\i}n, Huth, Koscielny, Thiago
Silva, and Piqu\'e) and target forwards (Giroud and Kie{\ss}ling). Midfielders who arrive in the box (N'Doye, Fellaini,
Kouyat\'e, and Iborra) also have high posterior probabilities of box threat. Perimeter threat, on the other hand, is
concentrated among forwards who shoot from distance far more often than others in their position (Higua\'{\i}n,
Ibrahimovi\'c, Ag\"uero, Kane, Quagliarella, and Immobile). Wide attackers who regularly shoot from wide angles and
outside the box (Insigne, Mertens, Carrasco, and Keita) also hold high probabilities of perimeter threat.

Pooling the 2015/16 and 2017/18 seasons sharpens the finishing block by doubling the shots available per linked player.
Among the 4{,}679 player-seasons, the 1{,}329 linked players each keep one attribute profile and frailty across both
seasons, while team, opponent, and goalkeeper effects stay season-specific. Wyscout's records take provider offsets by
zone and mode (Figure~\ref{fig:s-providers}(b)). The pooled finishing lifts rise to 0.55 $[0.29, 0.84]$ for central
finishing, 0.44 for wide-angle finishing, and 0.70 for long-range finishing. From one season to two, the log-odds
finishing spread $\beta_z \{\varpi_{5+z}(1 - \varpi_{5+z})\}^{1/2}$ rises from 0.10 to 0.21 in the central zone, 0.13 to 0.22 for
wide-angle, and 0.21 to 0.32 for long-range finishing. Central finishing is held by 82\% $[52\%, 96\%]$ of
player-seasons. In addition, long-range finishing loads clearly on perimeter threat, at 3.24 $[1.37, 5.67]$.

\subsection{Women's soccer}\label{sec:s-women}

In the five women's leagues of 2023/24, each league takes its own count and conversion offsets by zone and mode, as the
providers do in the pooled men's seasons. This structure keeps differences in league-wide shot volume and conversion out
of the player attributes. The resulting fit shows the same separation between shooting style and finishing, with style
lifts ranging from 0.91 to 1.70 against finishing lifts of 0.16 to 0.49 whose credible intervals remain wide.

One season of shots leaves finishing estimates heavily shrunk toward the population average. Among the 23 players in the
2023/24 WSL with at least 30 footed shots, raw conversion above expectation has a spread of 0.55 on the log-odds scale.
In contrast, the players' finishing estimates have a spread of only 0.015 under the SDCDM and 0.039 under a continuous
joint model. Chelsea's Lauren James, for example, scored 13 goals from 5.5 expected, a raw log-odds excess of $+0.96$.
Her posterior finishing estimate, however, is $+0.04$ under the SDCDM and $+0.06$ under the continuous joint model. This
strong shrinkage arises from binomial sampling variation, which dominates with roughly 50 shots per player, rather than
from the binary representation of finishing.

Pooling four WSL seasons sharpens the central finishing lift to 0.73 $[0.30, 1.12]$, while also illustrating a limit of
a binary attribute. Because 84\% of players hold central finishing in that fit, holding the attribute can raise a
player's estimate by at most about 0.11 log-odds above the population average. Among the 42 players with at least 60
footed shots across those seasons, posterior finishing credit has rank correlation 0.71 with their raw excess. Lucy Hope
($+0.113$), Georgia Stanway ($+0.101$), and Arsenal's Vivianne Miedema ($+0.098$) receive the largest credit, sitting
near that upper bound. Across the pooled seasons, Miedema scored 53 goals from 40.6 expected on 248 footed shots. A
common binary attribute therefore separates weaker finishers from the rest of the league, whereas it leaves little room
to distinguish among the very best finishers. Under the three-level extension of Section~\ref{sec:s-sensitivity},
Miedema's credit rises from $+0.098$ to $+0.150$.

\subsection{A third provider and a later era}\label{sec:s-era}

Fitting the SDCDM to Impect's 2023/24 Bundesliga data yields the same separation of style and finishing, with style
lifts of 0.85 to 1.61 and finishing lifts of 0.30 to 0.32. Comparing those raw records directly with Wyscout's 2017/18
Bundesliga data might initially suggest that shots moved closer to goal. Without adjustment, the share of shots from
outside the box drops from 0.397 to 0.346, and the mean shot distance falls from 18.5 to 16.4 meters. However, each
provider's difference from StatsBomb on shared matches (Section~\ref{sec:s-data-calibration}) accounts for almost all of
this shift. Net of both provider gaps, the share of shots from outside the box changes by $+0.002 \pm 0.030$. Under the
same adjustment, the mean shot distance changes by $-0.25 \pm 0.49$ meters. Shot conversion likewise changes by $+0.004
\pm 0.019$ after accounting for both providers. Over these six seasons, we therefore find no evidence of a shift in shot
locations.

\stopcontents[appendix]

\end{document}